\documentclass[aps,prx,a4paper,reprint,twocolumn,floatfix,superscriptaddress,notitlepage,dvipsnames,svgnames,x11names,table,nofootinbib,longbibliography]{revtex4-2}
\pdfoutput=1
\usepackage[utf8]{inputenc}
\usepackage[T1]{fontenc}
\usepackage{graphicx}
\usepackage{grffile}
\usepackage{wrapfig}
\usepackage{rotating}
\usepackage[normalem]{ulem}
\usepackage{amsmath}
\usepackage[full]{textcomp}
\usepackage{amssymb}
\usepackage{physics}
\usepackage{stix}
\usepackage{pifont}

\usepackage{capt-of}
\usepackage{verbatim}

\usepackage{parskip}
\usepackage[margin= 0.75in]{geometry}
\usepackage{qcircuit}
\usepackage[english]{babel}
\usepackage{letltxmacro}
\LetLtxMacro{\ORIGselectlanguage}{\selectlanguage}
\makeatletter
\DeclareRobustCommand{\selectlanguage}[1]{%
  \@ifundefined{alias@\string#1}
    {\ORIGselectlanguage{#1}}
    {\begingroup\edef\x{\endgroup
      \noexpand\ORIGselectlanguage{\@nameuse{alias@#1}}}\x}%
}
\newcommand{\definelanguagealias}[2]{%
  \@namedef{alias@#1}{#2}%
}
\makeatother
\definelanguagealias{en}{english}

\usepackage[autostyle,english=american]{csquotes}
\MakeOuterQuote{"}

\usepackage{times}
\usepackage{bbm}
\usepackage{etoolbox}


\usepackage{tcolorbox} 
\tcolorboxenvironment{definition}{colback=RoyalBlue!5!white,colframe=RoyalBlue!75!black}
\tcolorboxenvironment{theorem}{colback=pink!25!white,colframe=pink!100!black}
\tcolorboxenvironment{lemma}{colback=yellow!5!white,colframe=yellow!75!black}
\tcolorboxenvironment{corollary}{colback=Dandelion!5!white,colframe=Dandelion!75!black}
\tcolorboxenvironment{proposition}{colback=Emerald!5!white,colframe=Emerald!75!black}
\tcolorboxenvironment{claim}{colback=RoyalBlue!5!white,colframe=RoyalBlue!75!black}
\tcolorboxenvironment{conjecture}{colback=red!5!white,colframe=red!75!black}
\tcolorboxenvironment{example}{colback=white,colframe=lightgray}
\tcolorboxenvironment{remark}{colback=white,colframe=lightgray}
\tcolorboxenvironment{question}{colback=lightgray!5!white,colframe=lightgray!75!black}

\usepackage{tikz}
\usepackage{amsthm}
\usepackage{amssymb}
\usetikzlibrary{arrows.meta}
\usepackage{mathtools}
\usepackage{tabularray}

\newcommand{\otoc}{\textrm{OTOC}}
\newcommand{\otocs}{\textrm{OTOCs}}
\newcommand{\kotoc}{k\textrm{-OTOC}}
\newcommand{\kotocs}{k\textrm{-OTOCs}}

\usepackage{bm}
\usepackage{dsfont}
\usepackage{color}
\usepackage{soul}
\usepackage{thmtools}
\usepackage{thm-restate}

\usepackage[pdfusetitle,bookmarks=false]{hyperref}
\hypersetup{pdflang={English},colorlinks=true,linkcolor=Gray,citecolor=Gray,urlcolor=Gray,breaklinks=true}

\usepackage[nameinlink,capitalize,capitalise]{cleveref}
\usepackage{orcidlink}

\graphicspath{{figures/}}

\newcommand{\PRLrefsep}{%
  \par\vspace{0.75\baselineskip}%
  \noindent\makebox[\linewidth][c]{%
    \rule[0.5ex]{0.08\linewidth}{0.25pt}%
    \rule[0.5ex]{0.09\linewidth}{0.45pt}%
    \rule[0.5ex]{0.10\linewidth}{0.70pt}%
    \rule[0.5ex]{0.18\linewidth}{1.00pt}%
    \rule[0.5ex]{0.10\linewidth}{0.70pt}%
    \rule[0.5ex]{0.09\linewidth}{0.45pt}%
    \rule[0.5ex]{0.08\linewidth}{0.25pt}%
  }%
  \par\vspace{0.75\baselineskip}%
}

\begin{document}

\title{Learning from the classical part of quantum echoes}

\author{Namit Anand}
\thanks{These authors contributed equally}
\email{namit.anand@hpe.com}
\affiliation{HPE Quantum, Emergent Machine Intelligence, Hewlett Packard Labs, CA, USA}

\author{Ahmed A. Akhtar}
\thanks{These authors contributed equally}
\email{akhtar.ahmed.ali@gmail.com}
\affiliation{HPE Quantum, Emergent Machine Intelligence, Hewlett Packard Labs, CA, USA}

\author{Gaurav Gyawali}
\affiliation{HPE Quantum, Emergent Machine Intelligence, Hewlett Packard Labs, CA, USA}

\author{Masoud Mohseni}
\email{masoud.mohseni@hpe.com}
\affiliation{HPE Quantum, Emergent Machine Intelligence, Hewlett Packard Labs, CA, USA}

\date{December 7, 2026}
\begin{abstract}

Quantum experiments with access to time-reversal can efficiently measure properties such as out-of-time-ordered correlators (OTOCs) and operator space entanglement, even when ordinary correlators have decayed to zero. This has motivated recent quantum advantage proposals to employ instance-wise higher-order OTOCs as a viable path for practical tasks such as Hamiltonian learning. However, it remains unclear whether one cannot already learn useful Hamiltonian properties from quantum echoes that are efficiently simulable classically. Here, we show that averaged four-point OTOCs in \textit{locally-scrambled} quantum circuits, which are known to be efficiently simulable, suffice for the specific gate-learning task demonstrated in recent state-of-the-art quantum echo experiments. We generalize this approach to approximate higher-order quantum echoes leading to full learning of two-qubit gate invariants, that are otherwise inaccessible to averaged four-point echoes. Specifically, we simulate the dynamics of locally-scrambled higher-order OTOCs in a subspace where the operators diffuse classically. Our algorithm is exact for averaged four-point echoes in any dimension and geometry. It is also exact on the lightcone edge for eight-point echoes of any circuit composed of two-qubit locally-scrambled gates and to all orders for dual-unitary circuits. As our framework goes beyond Haar-random circuits, it could enable novel verification and validation protocols within quantum-HPC testbeds by simulating useful aspects of information scrambling at scale.

\end{abstract} 

\maketitle

\section{Introduction}

\begin{figure*}
    \centering
\includegraphics[width=0.99\linewidth]{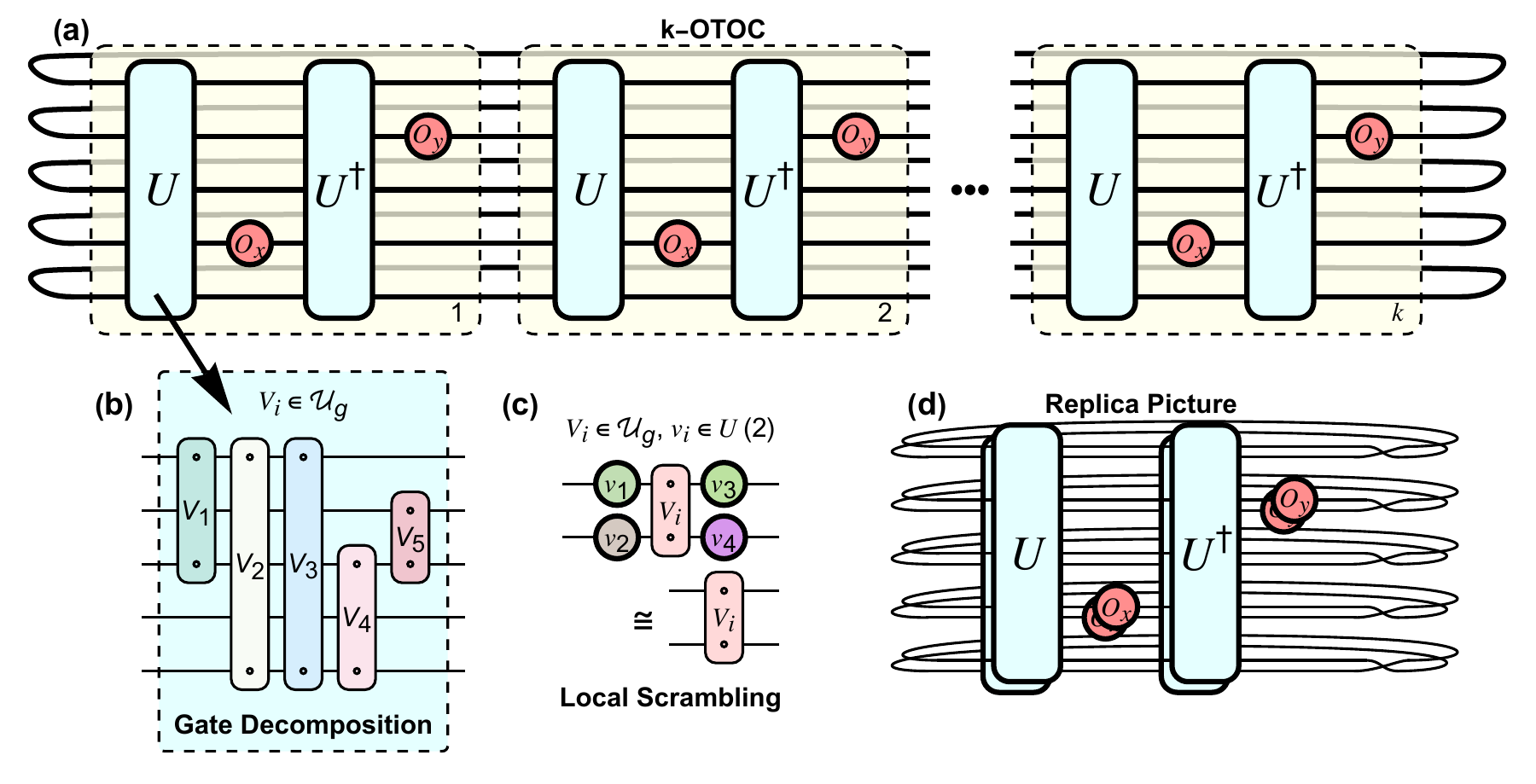}
    \caption{Tensor diagrammatic depictions of the $\kotoc$. (a). We depict the $\kotoc$ defined in \cref{eq:kotoc-def}. Each factor of $U\mathcal{O}_iU^\dagger \mathcal{O}_j$ is highlighted by an opaque, yellowish rectangle with dotted edges, with a label running from $1$ to $k$. The boundary conditions are traced over because we focus on the state independent, infinite-temperature $\kotoc$. The internal structure of $U$ is described in the sub-figures, and the source and probe operators $\mathcal{O}_i,\mathcal{O}_j$ are assumed to be local.
    (b). We depict the structure of the unitary $U$ defined by \cref{eq:circ_def}. The full unitary $U$ is composed of gates $V_i$, each sampled according to a fixed, random gate ensemble $\mathcal{U}_g$. 
    (c). We depict the meaning of local basis invariance, defined in \cref{eq:lbi-def}. If the gate ensemble $\mathcal{U}_g$ is locally-scrambled, then the probability of sampling $V_i$ and $v_1\otimes v_2 V_i v_3 \otimes v_4$ is equal. That means in any circuit expression containing $V_i$, local scramblers $v_i\in U(2)$ can be inserted for free without changing the overall expectation value. 
    (d). We depict the $\kotoc$ in the replica space given by \cref{eq:otoc_def_replica_pic}. The replica picture if formed by folding the tensor network in the first sub-figure so that each copy sits on top of the other. To retain the same output, a cycle permutation (equal to a swap in $k=2$) must be added to the end.
    }
    \label{fig:otoc_def}
\end{figure*}

In quantum mechanics, every physical property that can be measured is also expressible as a correlation function. In fact, one can express entanglement and other nonlinear functions of quantum states as a correlation function, albeit over multiple copies of the Hilbert space. Historically, in quantum many-body systems, the focus has been on studying time-ordered correlators, where one is restricted to only forward time evolution. However, in recent years, the idea of measuring out-of-time-order correlators ($\otocs$) has emerged, where one has access to time-reversal as well~\cite{ovchinnikov_quasiclassical_nodate,kitaev_simple_2015,maldacena_bound_2016,lashkari_towards_2013,roberts_diagnosing_2015,polchinski_spectrum_2016,mezei_entanglement_2017,roberts_chaos_2017,hayden_black_2007,shenker_black_2014,swingle_unscrambling_2018,xu_swingle_tutorial_2022}. This is particularly useful in strongly-interacting systems where usual time-ordered correlators can decay to zero quickly, making it hard to probe dynamical features. $\otocs$ on the other hand retain a nonzero value due to constructive interference between forward and backward evolutions even at relatively late times and large distances. In this sense, $\otocs$ can be thought of as \textit{quantum echoes} that can infer the nature of operator spreading~\cite{Google2025OTOCs}. $\otocs$ have found use in characterizing quantum chaos, operator spreading, thermalization, and even black holes~\cite{maldacena_bound_2016}. Time-reversal could enable the measurement of quantum properties that are inaccessible to systems with only forward evolution. In quantum algorithms, it has been recently demonstrated that time reversal enables optimal scaling in Hamiltonian learning~\cite{PhysRevResearch.5.043284,PhysRevA.108.062608,allen2026powertimereversalhamiltonian} as well as in amplitude amplification and estimation~\cite{tang2026amplitudeamplificationestimationrequire}.

The infinite temperature, $k$-th order $\otoc$, denoted $\kotoc$, is 
\begin{align}\label{eq:kotoc-def}
    \kotoc = 2^{-n}\mathbb{E}_{U\in \mathcal{U}} \Tr( (U^\dagger \mathcal{O}_x U \mathcal{O}_y)^k),
\end{align}
where $\mathcal{U}$ is some unitary ensemble whose dynamics we seek to characterize, and $k\in 2\mathbb{N}.$ See \cref{fig:otoc_def}(a) for a tensorial representation of \cref{eq:kotoc-def}. The usual $\otoc$ is given by the smallest allowed value $k=2$, and its higher-order generalizations are given by $k\geq 4$. The specific choice for the \textit{source operator} $\mathcal{O}_x$ and \textit{probe operator} $\mathcal{O}_y$ is less pertinent than their locations $x,y$, which are used to characterize the spacetime profile of the $\kotoc$ \footnote{It is worth clarifying that the convention used in some recent works~\cite{Google2025OTOCs,Google2025NMR,king2025simplified,hrlquantumteam2026benchmarkingexchangeonlycontrol48spin} is different from the historical convention. Their OTOC1 is the usual four-point OTOC (2-OTOC in our notation~\cref{eq:kotoc-def}) and their OTOC2 is the eight-point OTOC (4-OTOC in our notation~\cref{eq:kotoc-def}). In this work, we will retain the original convention as used in the scrambling literature~\cite{xu_swingle_tutorial_2022}.}. 

A number of works have revealed deep connections between OTOCs and prominent quantum information-theoretic concepts, such as operator space entanglement \cite{hosur2016chaos,styliaris_information_2021,zanardi_information_2021,anand_brotocs_2021}, quantum coherence \cite{anand_quantum_2021}, Loschmidt echo \cite{yan_information_2020}, quasiprobabilities \cite{PhysRevA.97.042105}, multiple-quantum coherences \cite{PhysRevLett.120.040402}, among others \cite{PhysRevE.99.052143,yoshida_disentangling_2019,touil_information_2021,PhysRevB.108.134305,PhysRevA.107.042217}. More recently, the $\otoc$ has found a different identity as a novel technique to learn quantum systems ~\cite{PhysRevResearch.5.043284,PhysRevA.108.062608} or as a verifiable signature of quantum advantage which has been pursued in a number of quantum experiments~\cite{mi_information_2021,braumuller_probing_2022,wei_exploring_2018,li_measuring_2017,nie_detecting_2019,nie_experimental_2020,garttner_measuring_2017,joshi_quantum_2020,meier_exploring_2019,chen_detecting_2020,landsman_verified_2019,Google2025OTOCs}. Namely, one popular test of the capabilities of a quantum device is to evaluate an $\otoc$ in a many-body chaotic system. The choice is justified because computing a highly non-linear function which depends on the interference between repeated forward and backward evolutions deep in the circuit is challenging. Such observables are expected to be classically hard in the worst-case~\cite{roymoulik2024dqc1}.

The ability to simulate a $\kotoc$ is not simply a display of quantum computational advantage, it carries many practical implications as well. The constructive interference of these quantum echoes ensures that the $\kotoc$ carries a strong, slowly-decaying signal at the boundaries of the source operator's evolution, from which information can be extracted for Hamiltonian learning. In Ref.~\cite{Google2025OTOCs}, the authors show that a 4-$\otoc$ can be utilized in this way to learn a Hamiltonian parameter.

Despite its utility, little is understood about the $\kotoc$ or its phenomenology~\cite{leone2021quantum,fava2025designs,Chen2025freeDU,vardhan2026fmi}. What does its spacetime profile look like? What are the limiting values? Is there a notion of a butterfly velocity, like in the case of the standard $\otoc$? Can the phenomenology of the $\kotoc$ generally be understood in terms of classical diffusion, as it is in the locally-scrambled averaged 2-$\otoc$ case~\cite{Nahum2018,PhysRevX.11.031019,PhysRevResearch.4.013228,mi_information_2021}? If so, how does this picture arise? What are its implications for practical quantum advantage? The primary insight in this work comes from exploring a \textit{physical} understanding of higher order $\kotocs$. By building a deeper physical understanding, we arrive at a simple simulation scheme that works by isolating the diffusive dynamics for the $\kotoc$. 

Classically simulating average $\otocs$ bodes many advantages. First, while there are some limited examples of average $\otoc$ simulation, there is no unified understanding of the simulation complexity of $\otocs$, let alone $\kotocs$ for $k>2$. For e.g., averaged 2-OTOCs in Haar-random circuits admit classical descriptions in terms of stochastic operator spreading~\cite{Nahum2018,vonKeyserlingk2018operator}. Similarly, quantum dynamics in the presence of Pauli twirling can be well-described via a transfer matrix picture~\cite{PhysRevX.11.031019,PhysRevResearch.4.013228,mi_information_2021}. Many of these techniques were originally developed in the entanglement features formalism~\cite{You2018Entanglement,Kuo2020Markovian} for efficiently characterizing many-body entanglement and have since been extended to the study of scrambling and OTOCs~\cite{PhysRevX.11.031019,PhysRevResearch.4.013228,mi_information_2021}. However, little is known about their dynamics for higher-order OTOCs, with the exception of dual-unitaries in one-dimension~\cite{yx73-dk86,Chen2025freeDU}. For a fixed two-qubit gate dressed by random single-qubit unitaries, this transfer matrix was obtained in terms of the canonical gate parameters in Refs.~\cite{PhysRevX.11.031019,PhysRevResearch.4.013228}, and the corresponding population dynamics for iSWAP-like circuits was used in Ref.~\cite{mi_information_2021}. Our contribution here is to use the transfer matrix as a sampling algorithm on arbitrary gate graphs with an explicit $O(M/\varepsilon^2)$ cost for the averaged locally-scrambled 2-OTOC, its link to operator purities and gate invariants, and how to use it for Hamiltonian learning. A tool for simulating standard OTOCs in a broad class of circuits is therefore valuable for characterizing information propagation in complex quantum systems as well as Hamiltonian learning.

Second, our work both clarifies and sharpens our understanding of $\kotocs$ and their simulation complexity, which is important for assessing the practical advantages of using a quantum computer. Understanding what we can simulate classically, and what we can't, enables those working in the frontiers of quantum computation to narrow the location of the precise features of the practical quantum advantage. It is also useful for comparison and benchmarking of quantum simulations of $\kotocs$, which due to their inherent hardness, currently have nothing to be compared to.

Third, we show that our classical simulation provides an efficient method for learning features of quantum dynamics from $\otoc$ data. In previous works, it was shown that in certain cases $\otocs$ can be exponentially more powerful than measuring time-ordered correlators for learning Hamiltonian properties, including strength of interactions and connectivity of a quantum circuit~\cite{PhysRevResearch.5.043284,PhysRevA.108.062608}. It was also demonstrated that a 4-$\otoc$ can be utilized in order to learn Hamiltonian parameters. In this work, we show that the same parameter can be learned via the average of the 2-$\otoc$ which demonstrates a more feasible method for Hamiltonian learning, with our classical simulator as the forward model. Throughout, by Hamiltonian learning we mean learning the nonlocal part of the two-qubit gates of a circuit, i.e. their three interaction parameters up to single-qubit unitaries [see \cref{eq:ols_ham}], rather than learning a Hamiltonian from its continuous time evolution. It is worth clarifying that while some recent studies have focused on the instance-wise complexity of classically simulating 1d $\kotocs$ in Haar-random circuits, such as Refs.~\cite{liu2026efficientclassicalalgorithmotocs,lewis2026provablyefficientclassicalalgorithm}, these tools are limited in their application to Hamiltonian learning. For e.g., in ensemble-averaged random circuits there is no fixed unknown gate parameter to learn, which does not apply to locally-scrambled quantum circuits as the two-qubit gates can be a fixed gate or any fixed set of gates. Moreover, the hardness of the average case of Haar-random circuits does not say much about the hardness of learning structured quantum circuits, which is the focus of Hamiltonian learning proposals. The mechanisms developed in these works are tied to Haar-random circuits, unlike our focus on locally-scrambled dynamics, which are more general since one can consider arbitrary two-qubit gates, including weakly interacting gates such as the Ising gates considered in the numerical simulations here.

In this paper, we focus on classically simulating the average behavior of the $\kotoc$ in circuits with \textit{local basis invariance}, equivalently, circuits that are \textit{locally scrambled}~\cite{Akhtar2020MultiRegion,akhtar2023reject,Bu2024PauliInvariant,Angrisani2025Noiseless}. By local basis invariance, we mean the unitary ensemble $\mathcal{U}$ governing the quantum evolution is composed of gate ensembles with no preferred local basis. This simplifying assumption is present in a wide range of random quantum dynamics, including random Haar/Clifford and quantum Brownian circuits. Moreover, such randomization is the key insight behind a number of quantum information primitives such as dynamical decoupling~\cite{Zanardi1999,PhysRevLett.82.2417}, randomized benchmarking~\cite{Emerson2005,PhysRevA.75.022314,PhysRevA.77.012307}, and classical shadow tomography~\cite{Aaronson2018,Huang2020}.

Random unitary circuits, i.e. random Haar and random Brownian brickwall circuits, have been the focus of numerous studies on quantum dynamics, but these circuits have limited practical relevance. In particular, outside of quantum supremacy type experiments~\cite{Arute2019}, it is unclear how descriptive these models are for physically motivated quantum dynamics. While local-scrambling dynamics encompass these models, it is a strictly weaker condition than imposed by random quantum circuits.

Indeed, one can have local-basis invariant ensembles without any two-local randomness. For example, we consider evolution by arbitrary gates interspersed with layers of one-local random unitaries. We call this class of circuits \textit{one-local scrambling} (OLS) circuits\footnote{One can also think of these systems as \textit{ultralocal}~\cite{Bertini2020} scrambling since we coarse-grain over the minimal local subsystem in the problem. Pauli-invariant ensembles obey a weaker, discrete form of local basis invariance. Note that this is  different from the usual scrambling assumptions in models of random quantum circuits.}. These circuits encompass much more diverse phenomenology, even when they are homogeneous and two-local. The reason for this is that unlike random unitary and GUE ensembles which involve harsh averaging, OLS circuits coarse-grain much more softly and retain many quantum metrology-like features. In these systems, one only coarse-grains over the single site basis information, which, in some sense, is the most \textit{minimal} coarse-graining available in a quantum many-body system. For example, as we discuss in the main text, Haar-random brick-wall circuits are very special since they have exactly diffusive dynamics, whereas OLS circuits can have anomalous transport and generally richer operator weight dynamics.

OLS circuits are natural in state-of-the-art quantum devices. Recent experiments that propose a viable path to practical quantum advantage simulate $\otocs$ in circuits with (approximate) one-local randomness~\cite{Google2025OTOCs}. This choice not only allows richer phenomenology for the quantum computer to explore as well as useful applications in Hamiltonian learning, but it is also natural from an error-mitigation standpoint. Quantum devices suffer from unwarranted interactions with the environment that corrupts quantum data. In fact, single-qubit randomization is already routine on quantum hardware: dynamical decoupling~\cite{Zanardi1999,PhysRevLett.82.2417} and randomized compiling~\cite{PhysRevA.94.052325,PhysRevX.11.041039} apply single-qubit Pauli gates on idle qubits and around entangling gates, which averages the noise over the Pauli group and leaves the logical circuit unchanged. In contrast, local scrambling uses the same primitive, but the single-qubit gates are drawn from a unitary design and are \textit{not} undone, so the circuit itself is averaged. Our focus on computing average $\kotocs$ in local-basis invariant models is therefore not only practical in the choice of structured quantum circuits, but also mirrors the scrambling of local data that is omnipresent in quantum computers today~\cite{PhysRevLett.121.220502}. It is worth emphasizing that this minimal coarse-graining naturally unravels entanglement features from the quantum many-body description~\cite{akhtar2023reject}. Moreover, this coarse-grained description turns out to be useful for practical tasks such as Hamiltonian learning~\cite{Google2025OTOCs} as we will discuss.

\section{Background}

In the interest of pedagogy, we review the theoretical framework in which our work resides. We consider a $n$-qubit system that is evolved by a sequence of $M$ two-qubit gates $V_{i}$ on a graph with arbitrary connectivity. Our arguments generalize to gates of higher locality, but for simplicity in exposition we will fix the gate locality to be two. Each two-qubit gate $V_{i}$ is chosen from a fixed unitary gate ensemble $\mathcal{U}_g\subset SU(4)$. Let the probability of sampling $V_i\in\mathcal{U}_g$ be $\text{p}(V_i)$. Then we say that the dynamics are \textit{local-basis invariant} or \textit{locally-scrambled} if for any $v_1,v_2\in SU(2)$, 

\begin{align}\label{eq:lbi-def}
    \text{p}(V_i \cdot v_1\otimes v_2)=\text{p}(v_1\otimes v_2\cdot V_i)=\text{p}(V_i).
\end{align}

The overall circuit is then given by a series of $M$ gates, with the $i$-th gate acting on an arbitrary pair of sites,

\begin{align}\label{eq:circ_def}
    U=\prod_{i=1}^M V_i,\quad V_i\in\mathcal{U}_g,
\end{align}

with each gate chosen at random according to the gate ensemble $\mathcal{U}_g$. It is in this context that we wish to compute the average $\otoc.$ The generalized circuit structure and the locally scrambled assumption are depicted in \cref{fig:otoc_def}(b) and (c), respectively.

The key insight to $\otoc$ dynamics in the locally-scrambled case is that it reduces operator dynamics to average weight dynamics. The core idea is that the $\kotoc$ can be thought of as a \textit{time-ordered} correlator in a replicated Hilbert space $\mathcal{H}_{\text{rep}}$, with

\begin{align}
\mathcal{H}_{\text{rep}}=\bigotimes_{i=1}^n \mathcal{H}_2^{\otimes k}.
\end{align}

For a system of $n$ qubits, the physical Hilbert space $\mathcal{H}_{\text{phys}}$ consists of a tensor product of $n$ qubit Hilbert spaces $\mathcal{H}_2$ i.e. $\mathcal{H}_{\text{phys}}=\bigotimes_{i=1}^n \mathcal{H}_2$. For the $\kotoc$, the $k$-th power of $U^\dagger \mathcal{O}_x U \mathcal{O}_y$ can be reformulated as $k$ independent tensor copies of $U^\dagger \mathcal{O}_x U \mathcal{O}_y$, which are then patched together through a global, cyclic permutation $\hat\Omega$ at the end of the evolution. Then, \cref{eq:kotoc-def} can be recast as an expectation value in the replicated Hilbert Space $\mathcal{H}_{\text{rep}}$ as follows:
\begin{multline}\label{eq:kotoc_def_replica_pic}
    \kotoc = \\2^{-n}\mathbb{E}_{U\in \mathcal{U}} \Tr ((U^\dagger)^{\otimes k} (\mathcal{O}_x)^{\otimes k} U^{\otimes k} (\mathcal{O}_y)^{\otimes k} \hat\Omega^\dagger).
\end{multline}
It is in this replicated Hilbert space that we are considering the operator dynamics of the (replicated) source operator $\mathcal{O}_x^{\otimes k}$, under unitary evolution by $U^{\otimes k}$ where $U$ is sampled from a local-basis invariant ensemble.

\begin{figure}[t]
    \centering
    \includegraphics[width=0.8\linewidth]{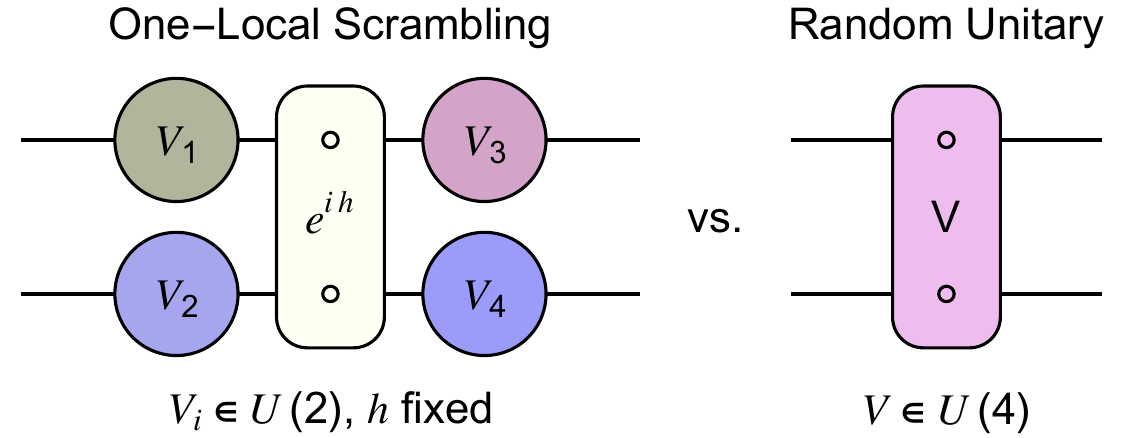}
    \caption{A depiction of the one-local scrambling (OLS) gate ensemble. Compared to traditional random circuit models, there is a much greater degree of versatility from the choice of gate parameters for $h$ given in \cref{eq:ols_ham}. In contrast, the typical random unitary gate ensemble has no parameters to tune the type or strength of scrambling.}
    \label{fig:ols}
\end{figure}

Consider the two-local, OLS gate ensemble $\mathcal{U}_{OLS}$, which is referred to throughout this text and depicted in \cref{fig:ols}. This is a three parameter gate ensemble, with elements of the form $U=(V_1\otimes V_2) \exp(i h_{OLS}(t_x,t_y,t_z))(V_3\otimes V_4)$, where 
\begin{align}\label{eq:ols_ham}
    h_{OLS}=t_x XX + t_y YY + t_z ZZ,
\end{align}
and $X,Y,Z$ are the three Pauli matrices, and $V_i$ are sampled independently and at random from the Haar distribution on $U(2)$. It suffices to consider only two local interaction terms of the form above since the KAK decomposition for $SU(4)$ implies that any fixed two-qubit unitary can be written in this form up to local basis rotations. By restricting the parameters to the Weyl chamber, this decomposition can be made unique. Because of the periodicity in the Hamiltonian, the parameters can be assumed to take the range,
\begin{align}
    0\leq t_x,t_y,t_z\leq \pi/4,
\end{align}

without loss of generality (up to the mirror image, which the quantities computed in this work do not distinguish as discussed later). Note that all the randomness in this gate ensemble is one local, so that it coarse-grains less harshly compared to the random unitary gate ensemble, $\mathcal{U}_{Haar}$, where each gate $U\in U(4)$ is sampled according to Haar measure on two-local unitaries. 

We briefly comment on the role of the $\otoc$ order, $k$, in the expressions above. On a purely mathematical level, the order $k$ characterizes the $k-$th moment of the underlying gate ensemble. Using Schur-Weyl duality, these moments can be expressed in terms of permutation groups elements $\sigma\in S_k$ acting on the $k$ replica spaces. For $k>2$, $S_k$ is non-abelian, resulting in a sign-problem encountered in past attempts to simulate replicated operator dynamics \cite{Google2025OTOCs,mi_information_2021}. In our work, we circumvent this sign problem by projecting onto commuting subalgebras, at the price of introducing an approximation. Nonetheless, we argue that this approximation can capture relevant physics in a number of scenarios relevant for Hamiltonian learning, as we will see in~\cref{sec:higher_point_otocs}.

The paper is outlined as follows: In Section III, we focus on the simulation complexity of the 2-$\otoc$. We construct an exact mapping of $\otoc$ dynamics onto a classical diffusion process. Remarkably, we show that this classical process, and therefore the full, average $\otoc$, can be simulated to arbitrary precision $\varepsilon$ in time $O(M/\varepsilon^2)$ where $M$ is the number of gates applied in the circuit. This works on any graph. As an example, a 1D brickwork circuit acting on \(n\) qubits with depth \(n\) contains \(O(n^2)\) gates, so our scheme is efficient with a scaling proportional to the spacetime volume of the quantum circuit. We then leverage our simulation scheme for a novel application to Hamiltonian learning. In Section IV, we explore the complexity of the $\kotoc$. First, we build an understanding of the $\kotoc$ in various limits. Next, we generalize our mapping and simulation scheme for the diffusive dynamics of the $\kotoc$. We introduce an extension of the cyclic scalar basis (called the extended cyclic scalar basis) which we evaluate with matrix-product states and compare with the exact average in one dimension. Section V uses our classical simulation of locally scrambled OTOC data to learn Hamiltonian parameters via a forward model. In Section VI we close with a discussion of the implications of classically simulable quantum echoes for Hamiltonian learning.

\section{Theory and Simulation of 2-$\otocs$}

\begin{figure*}[ht!]
    \centering
    \includegraphics[width=0.75\linewidth]{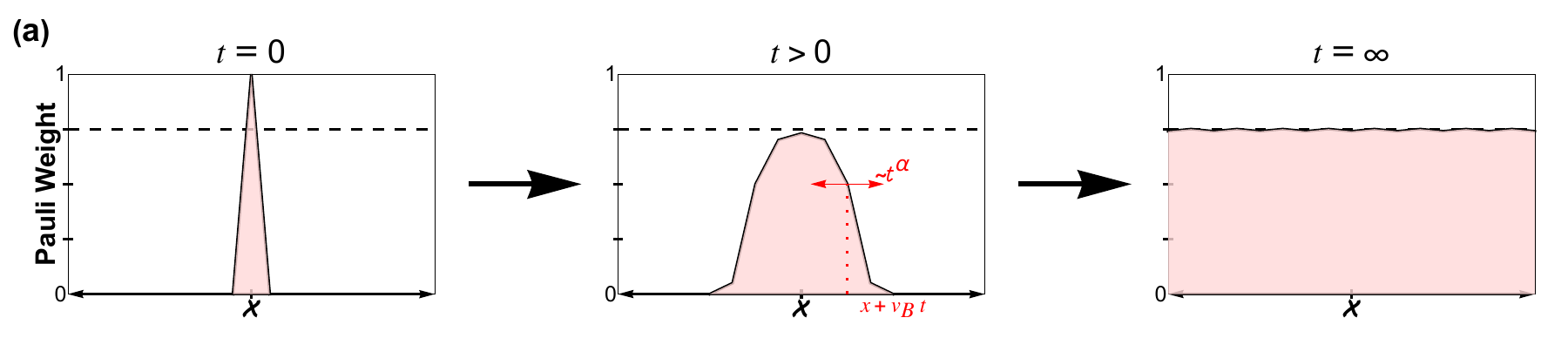}
    \includegraphics[width=0.49\linewidth]{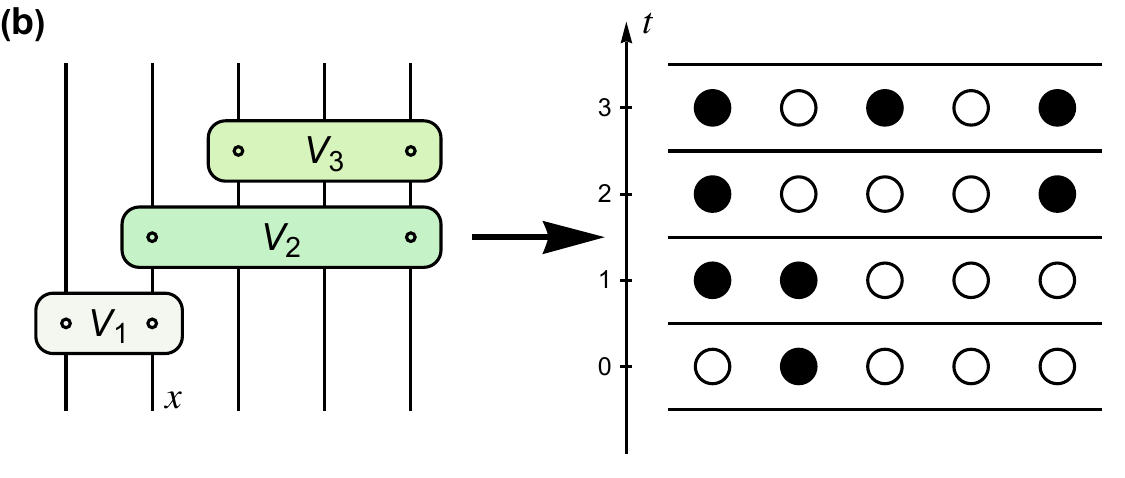}
    \includegraphics[width=0.49\linewidth]{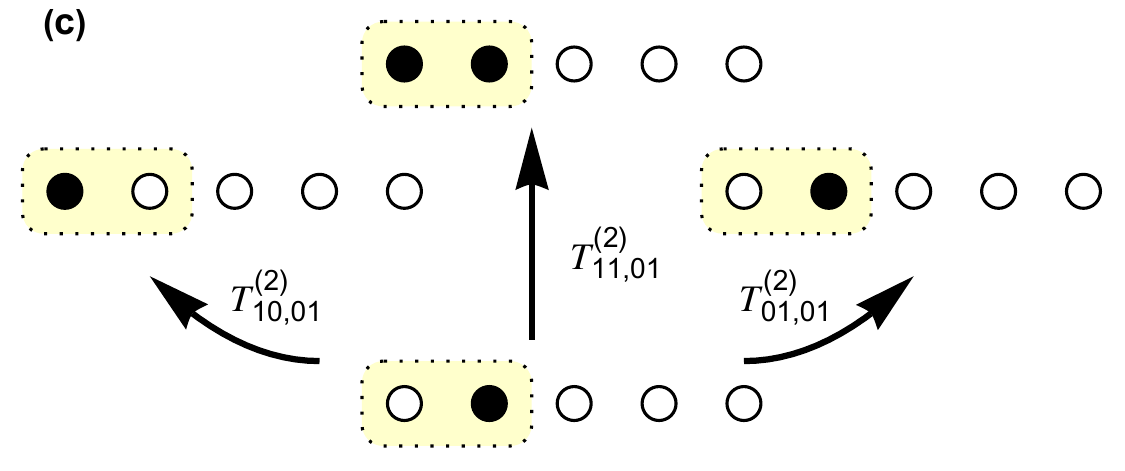}
    \caption{The classical diffusion picture and its dynamics. (a). An illustration of how the average weight diffuses in one dimension. Initially, at $t=0$, the weight is localized entirely at the source $x$. Eventually ($t>0$) it begins to diffuse through the system. As it spreads, it scrambles in the bulk, where it approaches its equilibrium value. Finally, at $t=\infty$, the weight everywhere saturates to its equilibrium value. For $k=2$, this value is 3/4, depicted by the dashed line. The exponent $\alpha$, $0<\alpha<1$, characterizes the rate of spreading for the front. In random unitary circuits, $\alpha=1/2$, whereas OLS circuits can exhibit a broader range of super ($\alpha>1/2$) and sub ($\alpha<1/2$) diffusion at finite depth. (b) On the left, we see an instance of the unitary $U$ governing the $\otoc$ dynamics. This is mapped to a diffusion process where the support moves through the system through the average action of the replicated gates in $U$. Initially, the operator only has support at the source $x$, and eventually spreads through the system. (c). The update rules for the first row. Since the gate is applied on the first two sites (highlighted in yellow), that is where the weight configuration can change. The initial configuration is the bottom one. It can update to any of the configurations above it with probabilities given by the corresponding transfer matrix for the gate ensemble. }
    \label{fig:diffusion}
\end{figure*}

The simplest, non-trivial $\kotoc$ is the $k=2$ case. This is because the permutation group for two replicas, $S_2$, is abelian, and so its weight dynamics and Haar averages are simpler. As $k$ becomes larger, the permutation group becomes more complicated, producing more complex weight dynamics. Nevertheless, we will tackle the $k=2$ first because it is well-studied, prone to more rigorous analytical treatment, experimentally feasible, and can be used to gain some insight into the approximate dynamics of the higher order $\kotocs$. The $\otoc$, or $k=2$ $\kotoc$, is given by 
\begin{multline}\label{eq:otoc_def_replica_pic}
    \otoc = \\2^{-n}\mathbb{E}_{U\in \mathcal{U}} \Tr ((U^\dagger)^{\otimes 2} (\mathcal{O}_x)^{\otimes 2} U^{\otimes 2} (\mathcal{O}_y)^{\otimes 2} \hat\Omega^\dagger),
\end{multline}
where $\Omega$ is simply the swap operator, and $\hat\Omega$ is its representation on the replica copies of the full $2^n$ dimensional Hilbert space. On average, twirling by a local unitary erases any local basis information. Since locally-scrambled dynamics must be twirl invariant, this means that only combinations of operators that don't transform under local twirling can survive the operator evolution.

By discarding local-basis data, we greatly simplify the evolution without changing the structure of the entanglement: correlations between sites can still persist even if on every individual site, local observable outcomes are trivial. Indeed, locally-scrambled circuits can be product law, area law or volume law entangled. They are highly non-Clifford. Such circuits are thermalizing, for any non-zero entangling power will inevitably tend towards the maximal-entropy Page state. Consequently, for OTOCs of individual circuits, stabilizer, tensor network, and Pauli Propagation methods have so far failed at the sizes of Ref.~\cite{Google2025OTOCs} (see its Supplemental Material for a comparison of various techniques and their expected runtimes and limitations), although Pauli propagation does estimate ordinary expectation values on most circuits of this class~\cite{Angrisani2025Noiseless}. In this work, we take a different approach.

At each time step, local scrambling integrates out all of the on-site information about the local orientation of an operator. What information is left? As it turns out, such local scrambling naturally brings out the entanglement data that is central to the study of quantum many-body systems. This data can formally be organized into a feature vector called the \textit{entanglement feature} of a quantum many-body system~\cite{akhtar2023reject,You2018Entanglement}. It's important to remember that local scrambling does not affect each replica layer independently, but rather, can create entanglement between them. In $k=2$, any local-basis invariant operator must match between the two replica layers and cannot be polarized in any particular direction. Therefore, only two operators span the space of local-basis invariant operators: namely one which has no support ($II$) and one which has support ($XX+YY+ZZ$). See \cref{sec:A_Basis} for details. Thus, in $k=2$, the only information left after local scrambling is the operator support. By truncating the space of allowed operators on each site, the operator dynamics are greatly reduced. Because the whole circuit is made up of locally-scrambled gates, this simplified picture remains throughout the entire evolution. The dynamics is then reduced to the likelihood that the non-trivial operator has a support at any given time or location.

The application of each gate updates the configuration of weights on the support of the gate. As we apply each gate, the weight will tend to spread across greater and greater regions of support. This is known as operator spreading. Moreover, as the system evolves, the likelihood of finding the operator on a given site will also increase and eventually relax in the bulk. This is akin to scrambling, whereby the operator will locally begin to look like an equal mixture of $I$, $X$, $Y$ and $Z$. This process is depicted in one dimension in \cref{fig:diffusion}(a). Since the $\otoc$ probes the non-commutativity of operators and local scrambling simplifies their local structure, the average weight turns out to be equivalent, up to a linear transformation, to the $\otoc$ (see \cref{sec:A_OTOCWeights}). Therefore, we now expound on the physics of the operator spreading in locally-scrambled circuits.

\subsection{Classical diffusion of Pauli Weight and the $\otoc$}
How exactly the weight evolves determines how easy or difficult it would be to simulate e.g. the weight configurations could have complex coefficients leading to strong fluctuations in the evaluation of the $\kotoc$. As is known and we review in \cref{sec:A_Classicality}, all locally-scrambled evolution necessarily updates the weight configurations in a \textit{classical, diffusive fashion} for $k=2$. This means that a hydrodynamical picture of operator spreading always wins out in locally-scrambled evolution, meaning that regardless of detailed interactions, dimensionality, etc., such dynamics is classically simulable. In the next section, we will explore why and generalize our methods here to simulate it.

The idea is that the average evolution of the weight behaves similarly to a random walker. Namely, there is a well defined probability with which the weight moves around. Moreover, since this probability corresponds to the amplitude of the same process, the overall process by which the weight updates is Markovian. There are no pesky quantum interference effects. The update rules for a single gate are depicted in \cref{fig:diffusion} (c), and the trajectory of the weight configuration is depicted in (b). 

\begin{figure*}[t]
    \centering
    \includegraphics[width=0.8\linewidth]{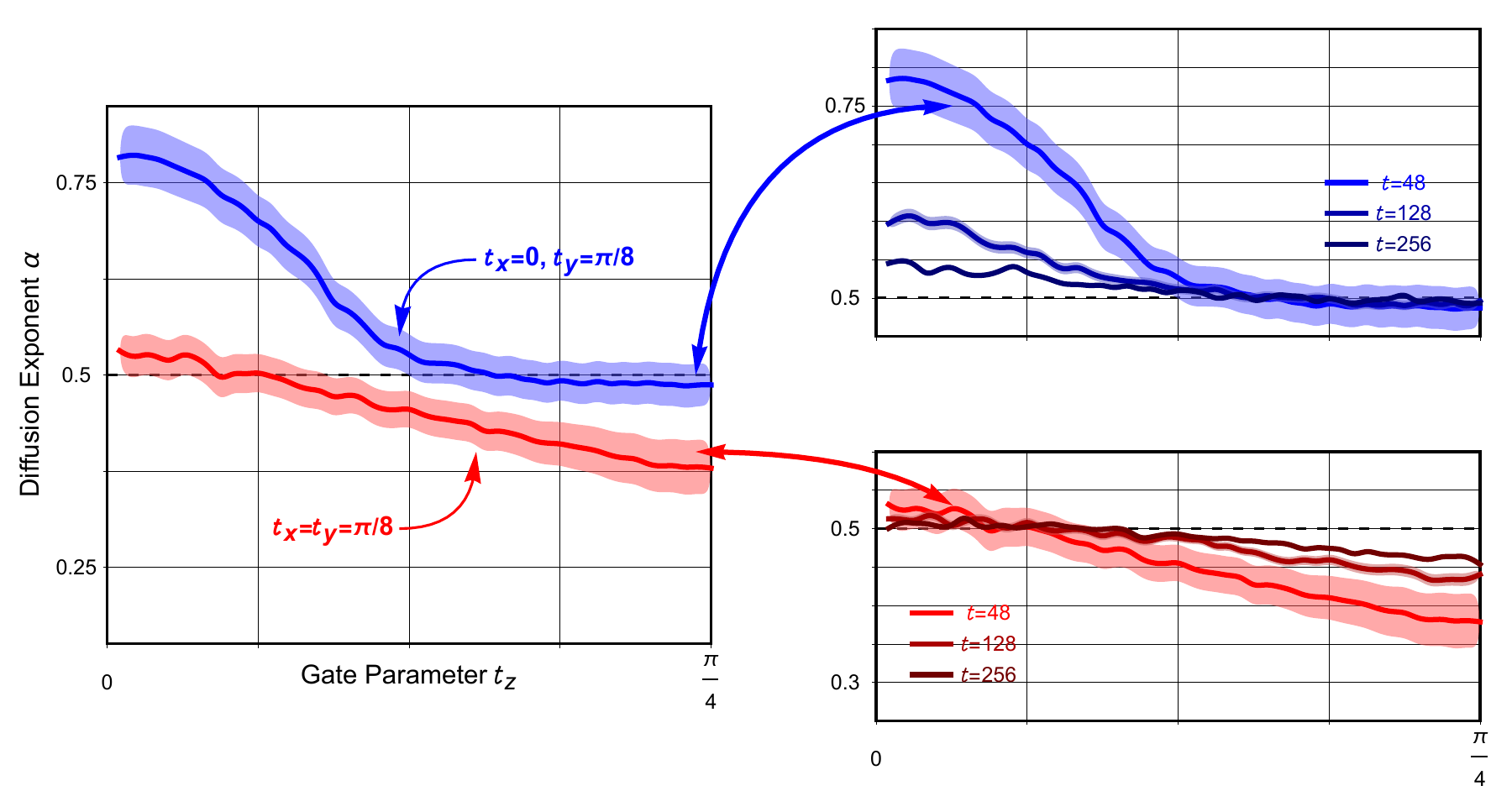}
    \caption{We plot the predicted value (solid color) and confidence intervals (shaded region) of the diffusion exponent $\alpha$ for two different choices of one-local scrambling gate ensemble as a function of the two-qubit gate parameter $t_z$. We fit exact average $\otoc$ simulation data, generated using the algorithm outlined in this section, with the function $f(x,t)=1-\Phi(\frac{v_B t-x}{at^{\alpha}})$, where $\Phi$ is the cumulative density function of the normal distribution. In the left figure, we fix the system size $n$ and max circuit depth $t$ at $n=t=48$ in a one-dimensional, OLS, brick-wall model. See \cref{fig:ols} for the origin of the gate parameters. In red, $t_x=t_y=\pi/8$, which is the middle of the parameter range, we see the model exhibits sub-diffusive transport exponents. This is indicated by the red line going below the black dashed line at $\alpha=1/2$. In contrast, in blue, when $t_x=0,t_y=\pi/8$, we see the model exhibits super-diffusive behavior for small values of $t_z$. In the right figures, we increase the system size and depth to $n=t=128$ and $n=t=256$ for both curves. We find that the fitted exponent approaches $\alpha=1/2$ uniformly throughout the whole $t_z$ parameter range, but still maintains a distinct value with a tighter confidence interval.}
    \label{fig:anom_diff}
\end{figure*}

Generically, in the typical, brickwall arrangement of the gates, an initial operator will spread as the system evolves. The ``front'' of the spreading weight will propagate with average velocity $v_B$. However, because of the inherent randomness in the position of the front, the front will continue to spread over a larger region. This is depicted in \cref{fig:diffusion} (a). The exact phenomenology is governed by the choice of gate ensemble. For the random unitary gate ensemble, any initial (nontrivial) weight distribution gets mapped to the same final weight distribution. For this reason, for random unitary gates, the weight dynamics map to an exactly diffusive process, studied extensively in \cite{Nahum2018,vonKeyserlingk2018operator}, and the front expands with $\sqrt{t}$ dependence. This is a unique feature of random unitary circuits. For example, for many finite-depth quantum circuits, OLS gates can have effective exponents above or below $1/2$, depending on the choice of gate parameters. Many near-term experiments may be limited to shallow-depths of $10-20$ where this anomalous exponent is prominent. Note that this anomalous diffusive behavior is not always a shallow-circuit effect, but can persist to super-linear depths. Using the algorithm developed in the next section, we can fit the parameters $\alpha,v_B$ using large system size simulation data. This is depicted in \cref{fig:anom_diff}. 

We emphasize that the diffusion exponents $\alpha$ in \cref{fig:anom_diff} for different choices of OLS gates are \textit{depth-dependent} and should be extrapolated for asymptotic behavior. However, this does not mean that the exponents are an ``artifact'' resulting from insufficient sampling or depth, either. In generic OLS circuits, the motion of the front will depend on the previous weight configuration, resulting in the front behaving like a persistent random walk with \textit{some} short-term memory. At large enough time-scales, the effect of the short-term memory is irrelevant (in the RG sense) for the asymptotic behavior of the front, and the fitted diffusion exponent $\alpha$ will settle towards the classical diffusion (Gaussian) fixed point. The cross-over time is gate-dependent and expected to diverge as the OLS gate ensemble approaches the non-entangling limit, where no diffusion occurs. Nevertheless, for many ``weakly'' interacting circuits, such as those with small values of $t_x,t_y,t_z$ depicted in \cref{fig:anom_diff}, we find significant deviations from classical diffusion $\alpha=1/2$ up to depths $t \lesssim 10^4$ (not shown here). Therefore, anomalous diffusion is not necessarily anomalous in the class of two-qubit gates. Moreover, in higher dimensions, even Haar-random circuits can display genuinely non-diffusive broadening: for example, it is well-known that in two dimensions the front in Haar-random circuits is in the KPZ class and its width grows as $t^{1/3}$~\cite{Nahum2018,vonKeyserlingk2018operator}.

\subsection{Exact simulation algorithm for 2-OTOCs}

\begin{figure*}
    \centering
    \textbf{Average $\otocs$ in two spatial dimensions for different locally-scrambled dynamics at time $t=10$.} \\ \vspace{20pt}   
    \includegraphics[width=0.99\linewidth]{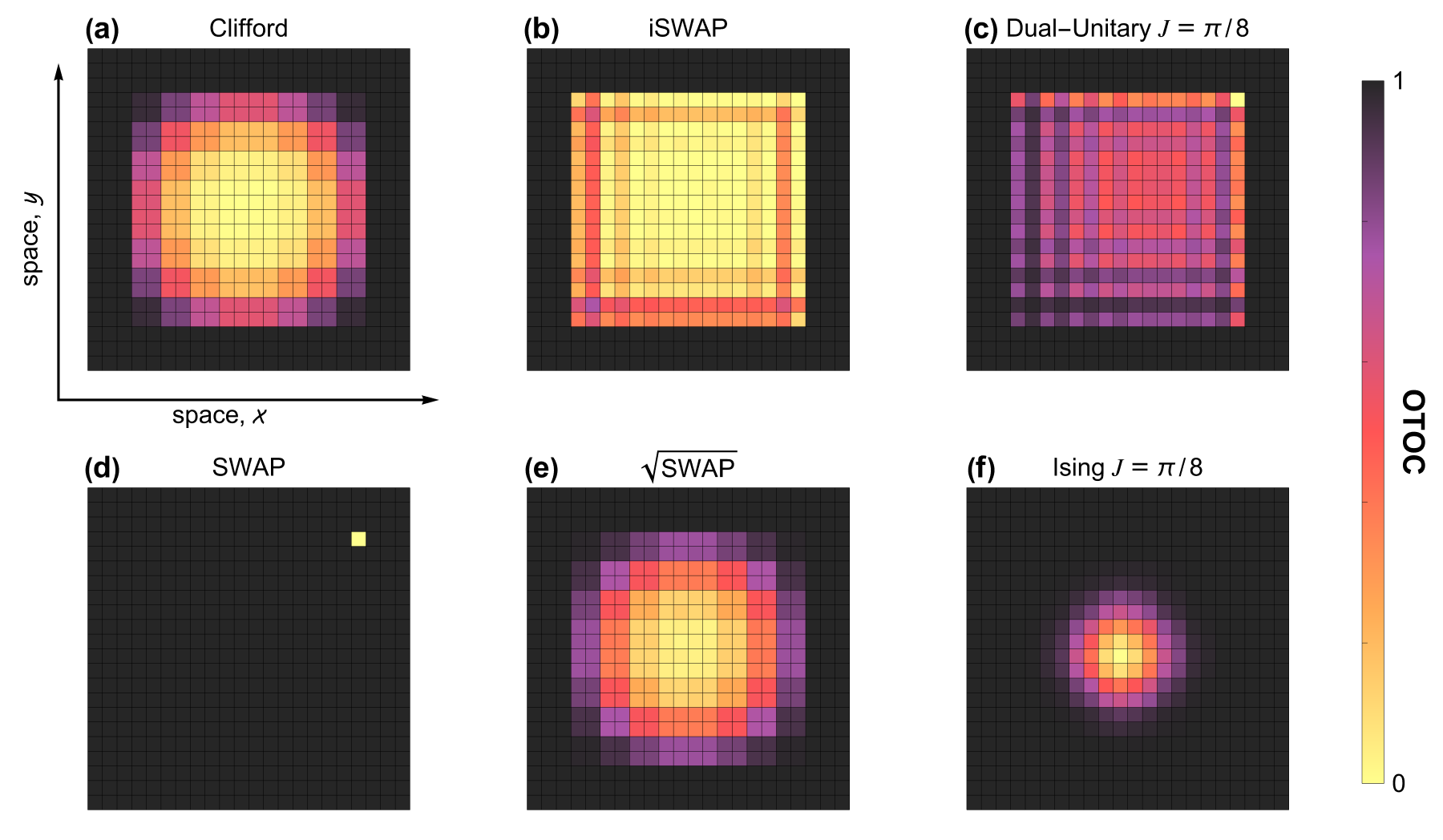}
    \caption{$\otoc$ simulations in a 24x24 qubit grid using 10000 samples for different choices for gate ensemble. The circuit architecture is as follows: each plaquette is updated by a series of four gates, two horizontal followed by two vertical. Each time step consists of updating the even parity plaquettes first, then the odd parity. Each simulation shows a snapshot of the average $\otoc$ at the same circuit depth 10. (a). The first average $\otoc$ uses a random unitary (Clifford) gate. Here, we clearly see bulk region with a very small value diffusing into the environment. The butterfly velocity is large but not maximal, also as expected from theory. The remaining average $\otocs$ are all generated using various OLS gate ensembles, and as we can see they can exhibit a diverse range of features. (b-d). We see OLS Dual unitary gate ensembles, with parameter $J=t_z$ varied from $0$ to $\pi/4$ and $t_x=t_y=\pi/4$. The first plot, $J=0$, corresponds to the maximally scrambling dual unitary iSWAP gate. It has the lowest bulk value, indicating a greater rate of thermalization in the bulk compared to other choices of gate. The sharp boundary is also a signature of dual unitarity, since for dual unitary gates, the weight propagates with maximal velocity along the lightcone. In (c), the scrambling rate is reduced to $J=\pi/8$ which is the middle of the parameter range. We still see the sharp boundaries, but a lower level of thermalization in the bulk, indicated by the higher bulk $\otoc$ value. For (d), we consider the zero scrambling limit, exemplified by a $\mathrm{SWAP}$ gate. In this circuit, the initial operator is simply shifted along the lightcone, and the $\otoc$ remains trivial outside of the location of the evolved operator. In (e), we consider the square root of the swap gate, which corresponds to a Heisenberg Hamiltonian with parameter strength $t_x=t_y=t_z=\pi/8$. This is not dual-unitary, so we have no sharp edges. We see a similar diffusive pattern as the Clifford case, albeit with different $v_B,\alpha$. In (f), we consider the Ising Hamiltonian with no external magnetic field, with $t_z=J=\pi/8$ and $t_x=t_y=0$. Since this is a relatively weakly scrambling model, the $\otoc$ is a small butterfly velocity and most of the weight remains confined to the initial point.}
    \label{fig:otoc_demos}
\end{figure*}

The effect of local-scrambling is to reduce the dimension of operators that can live on a ($k$-replicated) site. This reduction is greatly advantageous when $k=2$, since it reduces the effective local dimension from 16 to $d_{\text{eff}}=2$. We can visualize the basis states as an unfilled circle and a filled circle corresponding to the weightless and weighted operators, respectively. The following are all equivalent ways of denoting the same objects:

\begin{equation}
\label{eq:2basis}
\begin{aligned}
    &\mathcal{O}_0 \iff \lgwhtcircle \iff II \\ &\mathcal{O}_1 \iff \lgblkcircle \iff \frac{1}{3}(XX+YY+ZZ).
\end{aligned}
\end{equation}

All local-basis invariant operators on $n$ sites can then be formed as tensor products of these two states. Note that these basis states are not necessarily orthonormal under the Hilbert-Schmidt trace norm, but nevertheless span the space of locally-scrambled operators. The overall dimension of this space is clearly $2^n$ which is significantly smaller than $16^n$ for the purposes of simulation. An example of how a weight configuration basis state might evolve through the circuit is given in \cref{fig:diffusion}. 

As we prove in \cref{sec:A_Classicality}, these configurations evolve via a classical diffusion process. In the case $k=2$, this is true exactly as a consequence of local-basis invariance, whereas for $k>2$, this seemingly only holds as an approximation. The classicality of the replicated operator dynamics follows from the structure of the $SU(2)$ rotation invariant operators for $k=2$, which forces the operator on each site and its replica to match exactly. Let $U\in\mathcal{U}$ be a gate belonging to a local basis-invariant ensemble. Then we can restrict the action of $U$ to the symmetric operator space. Let $T^{(2)}$ represent the basis coefficients of the average action of this gate i.e.
\begin{multline}\label{eq:tmat2}
    \int_{\mathcal{U}}dU (U^\dagger)^{\otimes 2} (\mathcal{O}_i\otimes \mathcal{O}_j) U^{\otimes 2} = \\ \sum_{k,l=0}^1T_{kl,ij}^{(2)}(\mathcal{O}_k\otimes \mathcal{O}_l),
\end{multline}
Several properties of the transfer matrix $T^{(2)}$ can then be deduced: 1) that it contains only non-negative elements, and 2) that its columns sum to one. The matrix elements describe a classical probabilistic process whereby a given weight configuration evolves via the application of a gate. The matrix elements themselves are described in \cref{sec:C_TMATs} and can be related to the average operator entanglements of the random channel described by $\mathcal{U}$. Their action in the weight configuration basis is depicted in \cref{fig:diffusion}.

In the symmetric, replicated operator space, the OTOC can be treated as the usual correlation function. By local basis invariance, our specific choice of local operator should not matter, so let us take the operators in the definition of the OTOC as Paulis $Z_i$ and $Z_j$ acting sites $i,j$ respectively. When replicated, the operator $Z_i$ becomes $Z_i^{\otimes k}$, and is evolved via the replicated unitary dynamics described above. Finally, we take its product with $Z_j^{\otimes k}$, and then take the overlap with the cycle permutation $\hat \Omega$ where $\Omega=(1\dots k)\in S_k$ on each site. The operator basis is normalized to have unital overlap with $\Omega$ in the absence of the probe operator $Z^{\otimes k}$, which simplifies the $\kotoc$ to only having to consider  the weight distribution on the probe site. Hence, the OTOC is re-interpreted cleanly as a \textit{local} observable expectation value. As we show in \cref{sec:A_OTOCWeights}, each sample weight configuration contributes either 1 if site $j$ is empty or -1/3 if site $j$ hosts support. This makes it particularly easy to evaluate the OTOC given a weight configuration. Moreover, because we've reduced computing the $\otoc$ to sampling a \textit{bounded} variable, we can calculate the mean efficiently. It is worth emphasizing that replica methods organize random-circuit averages into statistical mechanics of permutations~\cite{PhysRevB.99.174205} and domain walls between these variables underpin the entanglement-membrane description, which also extends to nonrandom chaotic dynamics~\cite{PhysRevX.10.031066}. Next, we will put these results together to outline an efficient classical algorithm for the 2-OTOC.

We can define the circuit of the system whose $\otoc$ we wish to calculate by a sequence of random gate ensembles $\{(\mathcal{U}_g)_\alpha:\alpha=1\dots M\}$. Each gate ensemble has a corresponding transfer matrix $(T^{(2)})_\alpha$ which updates the weight configuration on the sites $l_\alpha,r_\alpha$ of its support, according to a classical probability distribution $p_\alpha(l_
\alpha r_\alpha \rightarrow l_
\alpha' r_\alpha' )$ determined by the specific choice of locally-scrambled gate ensemble. We can represent the presence (absence) of support with the bit 1 (0), and then the $p_\alpha$ defines how the bits are updated and with what probability. These transfer matrices, and therefore the probabilistic update rules for each gate, can be easily computed ahead of time using the formulas in the \cref{sec:C}. Then, the algorithm samples the $\otoc$ by simply updating a bitstring representing the support according to these update rules $p_\alpha$. Simulations of the $\otoc$ for various choices of random gate ensemble are presented in \cref{fig:otoc_demos}. We see a rich diversity in the structure of the $\otoc$ as we vary the gate parameters.

\section{Higher point ($k>2$) $\kotocs$}\label{sec:higher_point_otocs}

\subsection{Phenomenology and Preliminary Analysis}

The existing literature on the behavior, dynamics, profile and other features of the $\kotoc$ for $k>2$ is somewhat sparse, so we begin this section with some analytical results for the $\kotoc$ for arbitrary $k$. Before doing so, we comment on the difficulty of simulating \textit{any}, nontrivial $\kotoc$ for $k>2$. For large, thermalizing systems, tensor network techniques struggle to capture dynamics beyond logarithmic depth, as bond dimensions grow, limiting the study of the physics and phenomenology. Similarly, Pauli Propagation techniques will also struggle with $\kotocs$ in thermalizing systems due to rapid bifurcation. Moreover, as previously mentioned, past attempts to simulate the full dynamics in the replica space have been hindered by the sign problem. 

What may be surprising is that even traditionally tractable but thermalizing circuits run into problems at higher replica order. For example, it turns out that Clifford circuits have trivial $\kotocs$ for $k=4,8,12\dots$ and equivalent $\kotocs$ for $k=2,6,10,\dots$ and so on. The reason is that evolution of any Pauli string will give another Pauli string, up to a phase factor, which either commutes or anticommutes with the probe. When $k=2$, the fluctuation of this phase factor contributes a $\pm 1$ to the $\kotoc$, and the average of these fluctuating signs produces the expected $\kotoc$ profile. When $k=4$, however, each Pauli string only contributes $1$ to the $\kotoc$, so after we take the average the $\kotoc$ is trivial everywhere. For $k=6$, the $\kotoc$ reduces to the $k=2$ case, and so on. On the other hand, for dual-unitary circuits, while work has been done to calculate the asymptotic behavior of $\otocs$ and potentially $\kotocs$, there are no known exact simulation algorithms that work for arbitrary order and geometry. Most of the studies have been limited to Haar-random circuits due to their special but limited structure. This further underscores the importance of developing tools that can offer a phenomenological understanding of $\kotoc$ dynamics since they evade typical classical simulation methods.

We now move to analyzing the $\kotoc$ as defined in the replica picture in \cref{eq:kotoc_def_replica_pic}. In particular, we find that there is an interesting qualitative difference between the $\kotoc$ for a small number of qubits and a large number of qubits. While Schur-Weyl duality holds in all dimensions, if $k$ is greater than the Hilbert space dimension then the permutation
operators become linearly dependent. However, usually one is interested in the case where the total Hilbert space dimension ($2^n$) exceeds $k$ (large-$n$ limit) which dramatically changes the dependence of the bulk $\kotoc$ value on $k$, implying a simple and smooth relationship between the bulk $\kotoc$ value and $k$. This is the first indication that for a large, thermalizing system, the diffusion picture wins out. This intuition motivates our extension of the previous algorithm for the $k>2$ $\kotoc$ case.

First, we observe, as in the case for the $\otoc$, the $\kotoc$ equal to one when the probe sits outside the lightcone of the source. The reason for this is simple: outside the lightcone, each site only hosts $I^{\otimes k}$. The trace of this quantity with $Z^{\otimes k}\Omega^\dagger $ is unity for $k$ even. Since inside the lightcone, the operator evolves unitarily, its overall trace with $\Omega^\dagger$ on each site in the lightcone is conserved. Therefore, the $\kotoc$ takes value one outside the lightcone, i.e.,

\begin{align}
    \kotoc|_{|y-x|>t}=1.
\end{align}

What about in the bulk? First, we consider the case of a single qubit $\kotoc$ for $k>2$. In this case, Schur-Weyl duality gives linearly dependent permutation operators. Nevertheless, we show by direct integration in \cref{sec:B_SQ} that for a single qubit, the $\kotoc$ decays as a $\sim k^{-2}$. The single qubit limit is relevant here because it describes the $t=0$ bulk value of the $\otoc$. Note that $t=0$ refers to zero-depth in the sense that no entangling gates have been applied but only locally-scrambling has occurred. In contrast, in the many-qubit case, the guarantee of Schur-Weyl duality means that the full permutation group can be represented on each site. By summing over the permutation group and taking the dominant component in the global unitary limit, we get that the $\kotoc$ depends \textit{linearly} on $k$. This limit describes the value that the $\kotoc$ takes at a probe site in the bulk at late times $t\rightarrow\infty$ in an $n$ qubit system, where $2^n\gg k$. Summarizing the results in \cref{sec:B_SQ}, \cref{sec:B_MQ},

\begin{align}\label{eq:kotoc_lims}
    \kotoc|_{x=y} = \begin{cases}
        \frac{-1}{k^2-1} & t\rightarrow 0 \\
        \frac{-k}{2^{2n+1}} & t\rightarrow \infty
    \end{cases},
\end{align}

where the $\kotoc$ is evaluated at the source site i.e. $x=y$. In a thermalizing circuit, we expect that the source operator $\mathcal{O}_x$ will explore operator space evenly, tending towards an equal superposition of $I,X,Y,Z$ on each site. If the replica layers were uncorrelated, then the bulk value of the $\kotoc$ would tend towards a bounded, constant value related to the eigenvalues of $I+X+Y+Z$. The above result \cref{eq:kotoc_lims} shows that the correlations between the replicas persist even as $k$ becomes very large. 

We can also bound the values of the $\kotoc$ from its values at lower replica order $k$ by considering the eigenphases $\{e^{i\phi_i}\}_{i=1\dots2^n}$ of the $\kotoc$ unitary $M$, where 
\begin{equation}\label{eq:kotoc-unitary}
    M=U^\dagger \mathcal{O}_x U \mathcal{O}_y.
\end{equation}
The $\kotoc$ measures the moments of the spectrum of $M$, via 
\begin{equation}\label{eq:kotoc-phase-formula}
    \kotoc= \mathbb{E}_{U\in \mathcal{U}} \, (\sum_{i=1}^{2^n}e^{ik\phi_i})\big/2^n.
\end{equation}
Using straightforward trigonometric identities, we can derive the following bound on the average $\kotoc$ value,
\begin{align}\label{eq:otoc-kotoc-bound}
    0&\leq 1-\kotoc \leq (k/2)^2(1-\otoc).
\end{align}
See \cref{sec:echo-spectral-bound} for proof. This bound can be thought of as limiting the outward growth of a $\kotoc$ in terms of the standard $\otoc$. The above bound says that $\kotoc$ approaches 1 at least as fast as the $\otoc$ along the same contour, up to an overall $k$-dependent factor. While this suggests that the spatial growth of the $\kotoc$ profile could be slower than the $\otoc$ profile, we will see shortly that it is not the full story.

We now turn our attention to analyze thermalizing $\kotoc$ circuits. In this discussion, it will be helpful to assume a brickwall structure to the unitary ensemble. The usual $\otoc$ measures the amount of non-commutativity between the source and sink operators. For locally scrambled circuits, we saw that this non-commutativity was determined by how much of the operator weight was able to leak into the support of the sink. The likelihood of this happening was determined by a classical probability distribution. How should we think about the higher order $\kotocs$ in the locally-scrambled case?

For a simple intuitive picture, one can make an analogy with the tides. The standard $\otoc$ represents one push and pull of the tides. The time evolved source operator represents the ocean water, and the sink can be illustrated by a hole in the sand on the beach. With some probability, the water is able to reach the sink and fill it up a little. The $\kotoc$ represents multiple pushes and pulls of the tide. Each push and pull gives the source an opportunity to reach the sink. We expect that the amount of water deposited in the sink after $k$ cycles would increase with $k$, consistent with the linear factor in the $\kotoc$ in \cref{eq:kotoc_lims}.

The profile of the standard $\otoc$ is determined by the butterfly velocity $v_B$ of the underlying circuit. In a standard, brick-wall style circuit, the butterfly velocity defines the region where the $\otoc$ takes $O(1)$ values. For example, in thermalizing dual-unitary circuits, as in (b,c) in \cref{fig:otoc_demos}, the butterfly velocity is the lightcone velocity, which gives the $\kotoc$ the largest possible profile. In contrast, for weakly interacting Hamiltonians as in (f) in \cref{fig:otoc_demos}, their effective lightcone is reduced. Using this intuition, we can define a generalized effective butterfly velocity, $v_B^{(k)}$, which describes the profile of the $\kotoc$. The usual butterfly velocity $v_B$ will then equal $v_B^{(2)}$. How do we expect this generalized butterfly velocity to depend on $k$? 

In higher order $\kotocs$, points further away in the lightcone will generally have more opportunities to interact with the sink. Each time, it will be able to scramble the sink operator a little more, so that the $\kotoc$ takes a lower value. In this way, we expect that the effective butterfly velocity $v_B^{(k)}$ should \textit{increase} with $k$. In the example of the tides, from the perspective of the hole, it cannot distinguish between a single wave that goes further out and therefore deposits more water between many visits from a shorter tide that deposits less water each time. 

How do we reconcile this intuition with the bound in \cref{eq:otoc-kotoc-bound} above? The important distinction is that we're ultimately interested in real, finite systems, as opposed to asymptotics. Consider two contours passing the origin with velocities $v_B,v_B^{(k)}$ respectively. Along the first contour, $x=v_B t$, the $\otoc$ takes value 1/2, and we can think of this contour as defining the standard butterfly velocity $v_B$. Now, let's suppose that the second contour, $x=v_B^{(k)}t$, defines the effective light-cone of the $\kotoc$ at time $t$ so that at this point, $\kotoc=1/2$. According to the bound, at this same point, $\otoc\leq 1-\frac{1}{2}(2/k)^2$, which is generally greater than 1/2 for $k\geq 4$. Comparing $v_B^{(k)}t$ with the contour $\otoc=1-\frac{1}{2}(2/k)^2$, we get that
\begin{equation}
    v_B^{(k)}-v_B\lesssim at^{\alpha-1},
\end{equation}
where $\alpha$ is the effective diffusion exponent of the $\otoc$ at the same depth $t$, and $a$ is some constant. Therefore, we see that while the bound excludes a faster $\kotoc$ profile at infinite times, the $\kotoc$ butterfly velocity $v_B^{(k)}$ can experience a boost at finite times. For many circuits such as the weakly interacting Ising case in \cref{fig:anom_diff}, this boost can persist to late times.

If we define the butterfly velocity $v_B^{(k)}$ of the $\kotoc$ by the rate of propagation of the $\kotoc$ at finite depths, we conjecture that then in a thermalizing circuit $v_B^{(k)}$ can be bounded as,

\begin{align}
\label{eq:vb}
0<v_B\leq v_B^{(k)}\leq 1
\end{align}

Note that the bound in \cref{eq:otoc-kotoc-bound} limits how far the $\kotoc$ front can lead the $\otoc$ front, but does not by itself establish the ordering in \cref{eq:vb}, which remains a conjecture. A brief discussion on the generalized effective butterfly velocity in classical particle transport models can be found in \cref{sec:B_VB}. 

The growth of the $\kotoc$ can further be characterized by the broadening of the front. At finite times, the standard $\otoc$ is governed by a (potentially anomalous) classical diffusion process. The front moves ballistically because it is biased to move with some velocity, but in the frame of reference of the front, the edge behaves like a random walker. Hence, we expect that the front itself broadens with a width that scales like $\sim t^\alpha$. This behavior is expected to hold in higher order $\kotocs$ as well. How should this broadening front behave as we increase $k$? As before, the repeated opportunities to reach the sink should ensure that this front sharpens as we increase $k$. Points in the bulk will essentially thermalize more quickly, making the increase in the $\kotoc$ value as one approaches edge much sharper. 

In the standard $\otoc$, the object that was diffusing was the operator weight. In higher order $\kotocs$, the operator weight is a more complicated object, since the operators on each site don't necessarily have to match and so one can have varying support on each replica site. So what exactly is diffusing in the $\kotoc$ picture? It turns out that, in the replica picture, the $\kotoc$ is characterizing the diffusion of a bulk, cycle \textit{condensate} into a surrounding identity condensate. Because the cycle permutation describes entanglement across replica layers, we can view this diffusion as a kind of replica-entanglement diffusion through the system.

To build an understanding of this, recall that local scrambling ensures that the operators on each site are permutations or linear combinations thereof. Starting with an initial operator $Z^{\otimes k}$ localized on site $x$, we initially have the identity permutations $\hat e$ outside of $i$ and a linear combination of different permutations at $i$. As the operator's support expands, the bulk will resemble linear combinations of different permutations on each site whereas outside the bulk we have a condensate of identity permutations. 

However, as the system thermalizes, it produces strong ferromagnetic correlations in the choice of permutation operator on each site, exponentially suppressing fluctuations in the bulk. These ``ferromagnetic'' correlations are simply the \textit{global} permutations that dominate as the unitary evolution approaches the global random unitary limit. Since entangling, locally scrambling circuits generically produce chaotic dynamics, and past works have demonstrated that the global random unitary limit is approximated even at short (log depth) times, we expect that ferromagnetic correlations will quickly dominate the bulk region in interacting, e.g. brickwall, circuits.

\begin{figure}
    \centering
    \textbf{Diffusion of permutation operators in replica space} \\ \vspace{20pt}
    \includegraphics[width=0.9\linewidth]{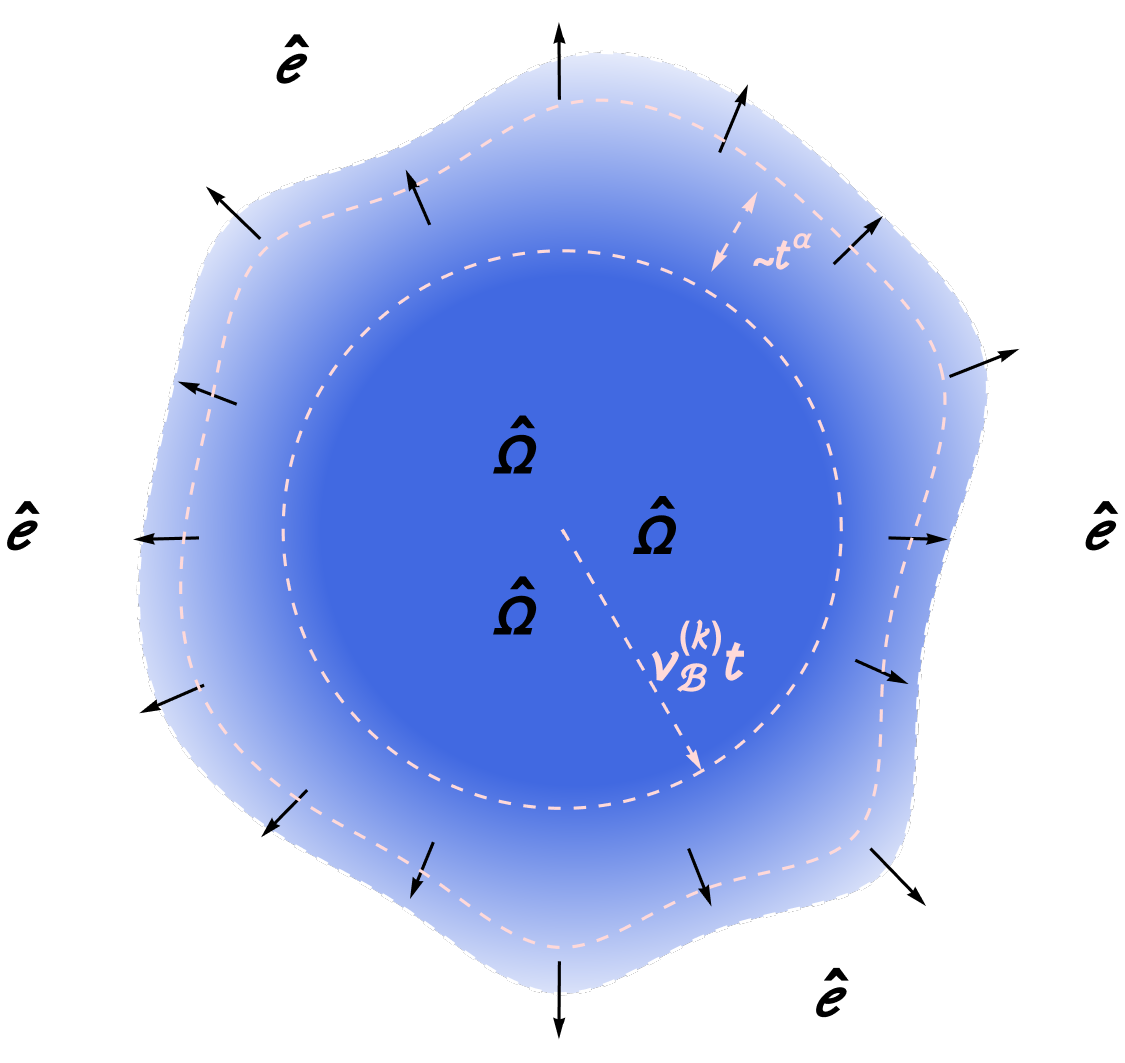}
    \caption{The diffusion of cycles in the $\kotoc$. As the source operator evolves, its spreads over a larger and larger region characterized by the butterfly velocity. This region is polarized along the direction of $\hat\Omega$, whereas the outside is polarized in the $\hat e=I^{\otimes k}$ direction. This region expands through the transfer matrices on the boundaries of the two regions. We show in the following section that there is again a classical, diffusive process that governs the interplay between the cycle and identity permutations. 
    }
    \label{fig:kotoc-bulk-diffusion}
\end{figure}

The final overlap with global cycle permutation $\Omega$ acts as a kind of magnetic field that strongly weights the configurations that are polarized in the $\hat\Omega$ direction. As discussed in the previous paragraph, the evolved source operator will contain very strong ferromagnetic correlations in the choice of permutation operator, and so it will be dominated by terms which are also global permutations. The overlap of any two, unequal global permutations must decay exponentially with the overall system size $2^n$. We can view this as a trivial case of \textit{the approximate orthogonality of permutation operators}~\cite{Harrow2023}. Therefore, the $O(1)$ contribution to the $\kotoc$ will then come from configurations where the bulk is polarized along the cycle permutation $\Omega$. The contribution from the overall cycle permutation in the expanding bulk is depicted in \cref{fig:kotoc-bulk-diffusion}.  

Inspired by the physical picture above, we would like to devise a simple algorithm for characterizing the dynamics of the $\kotoc$. To model the replica dynamics, instead of using all the permutations, we restrict the local configurations to the ones which are parallel ($\hat\Omega$) and anti-parallel ($\hat e$) to the magnetic field. This coarse graining represents the high-magnetic field or large qudit dimension limit, since in this limit other permutations are strongly penalized. Remarkably, we find that within this restricted basis, the bulk evolves in a classical, diffusive fashion.

We therefore look for a method to characterize higher order $(k>2)$, locally-scrambled $\kotocs$ in the classical diffusion picture with the following desiderata,

\begin{enumerate}
    \item Captures the overall profile of the $\kotoc$, such as a growing butterfly velocity and a sharpening front.
    \item Reduces to the exact algorithm for $k\rightarrow2$.
    \item Preserves the efficient $O(M/\epsilon^2)$ scaling observed in the $k=2$ algorithm, in any dimension or geometry.
\end{enumerate}

As we will show momentarily, our \textit{cyclic-scalar} (CS) $\kotoc$ simulation algorithm meets desiderata 2 and 3 and gives the correct values far outside and deep inside the lightcone. This simplified algorithm is based on simply tracking the evolution of cycle $\hat\Omega$ and identity $\hat e$ operators in the replica space. Remarkably, this subspace undergoes classical diffusion and also retains the efficient sampling complexity for the $\kotoc$, enabling the satisfaction of the desiderata above.

Nevertheless, there's several key features that the CS method gets wrong, namely the $t\rightarrow 0$ limit in \cref{eq:kotoc_lims} and the bound \cref{eq:otoc-kotoc-bound}. For these, we propose a second method based on an abelian extension of the cyclic scalar algebra which we call the \textit{extended cyclic scalar} (ECS) method. Lastly, we will discuss the tradeoffs for the extension: we lose the efficient $O(M/\epsilon^2)$ sampling $\kotoc$ complexity in exchange for greater accuracy, but still retain the classical diffusion picture. Our second approach exploits this classicality using a tensor network approach. A summary comparison of the approaches is in \cref{tab:CS/ECS-comparison}.

\subsection{Classical diffusion in a privileged subspace in $k$-replicated operator dynamics}

\begin{table*}[t]
  \caption{\label{tab:CS/ECS-comparison} Comparing and Contrasting the CS/ECS Methods for $k>2$.}
  \begin{ruledtabular}
    \begin{tblr}{colspec={||c|c||},colsep=4pt}
    \hline
      CS: Monte Carlo Sampling of Cyclic Scalar Basis & ECS: MPS Simulation of Abelian Extension \\
      \hline
      {$\bm{\sim}$\quad Demonstrates growing $v_B^{(k)}$, but erroneous asymptotically.\\
      \checkmark\quad Provable efficient complexity.\\
      \checkmark\quad Generalizes to any dimension or geometry. \\
      $\bm{\times}$\quad Accurate at early times. \\
      $\bm{\times}$\quad Respects \cref{eq:otoc-kotoc-bound}.
      } & 
      {\checkmark\quad Demonstrates slowly growing $v_B^{(k)}$ at \textit{finite} times.\\
      $\bm{\sim}$ \quad Observed converging bond dimension. \\
      ?\quad Observed simulability in 1d (2d) using MPS (PEPS) techniques. \\
      \checkmark\quad Accurate at early times and exact on the lightcone (for $k=4$). \\
      $\bm{\sim}$ \quad Violates \cref{eq:otoc-kotoc-bound} up to $0.02$ at $k=4$ in \cref{fig:vbtest}.
      } \\
      \hline      
    \end{tblr}
  \end{ruledtabular}
\end{table*}

For $k>2$, the subspace of operators which survive local scrambling is enlarged to include more complicated combinations of Pauli strings. At any time and at any site throughout the evolution, the replicated operator dynamics is invariant under the twirl operator $\Phi^{(k)}:\hom((\mathbb{C}^2)^{\otimes k})\rightarrow \hom((\mathbb{C}^2)^{\otimes k})$ given by
\begin{align}
    \Phi^{(k)}(X):=\int_{U(2)} dV (V^\dagger)^{\otimes k} X V^{\otimes k}
\end{align}
where we integrate over the fundamental representation of $SU(2)$ using the standard (Haar) integration measure. In this sense, the replicated operator dynamics form a \textit{twirl-condensate}. Moreover, the quantum evolution is constantly projected back onto the twirl-condensate via $\Phi^{(k)}$, so we can study their effective action within the condensate.

The rank of $\Phi^{(k)}$ gives the dimension of the local, twirl-invariant operator basis. We denote this local operator dimension as $d_{\text{eff}}$, 
\begin{align}
    d_{\text{eff}}=\frac{(2k)!}{(k+1)(k!)^2},
\end{align}
and leave the proof to the \cref{sec:C_PHIK}. The local symmetric dimension is reduced from the usual result of $k!$ since for qubits the symmetric group $S_k$ can no longer yield a faithful representation. The reduced local dimension is a major advantage for numerical simulations of $k-$replicated operator dynamics. Instead of having to consider the full $4^k$ basis, the computational basis is much smaller, suggesting some speedups e.g. when using tensor networks to simulate the average $\kotoc$. Instead, we will propose an even simpler algorithm that is inspired by the $k=2$ case.

\begin{table}[htbp]
    \centering
    \begin{tabular}{c|c|c|c}
       $k$  & $4^k$ & $k!$ & $d_{\text{eff}}$ \\ \hline
       2  & 16  & 2 & 2\\
       4  & 256 & 24 & 14 \\
       6 & 4096 & 720 & 132
    \end{tabular}
    \caption{The effective symmetric dimension $d_{\text{eff}}$ for qubit systems at different replica orders $k$.}
    \label{tab:symmdim}
\end{table}

What do these twirl-invariant operators look like in the Pauli operator basis? While the identity $I$ transforms in the scalar representation of $SU(2)$, the nontrivial Pauli operators $X,Y,Z$ evolve in the vector (spin-1) representation of $SU(2)$. Therefore, we can identify each twirl-invariant operator with a singlet in the decomposition of $k$ spins $s_1\otimes \dots s_k$ where $s\in\{0,1\}$. In this way, all twirl invariant operators can be generated in the Pauli basis by summing over Clebsch-Gordan symbols, and therefore one can also construct a generalization of the transfer matrix in \cref{eq:tmat2} to the $k$ replica case in the twirl-invariant basis.

A natural question to ask at this point is: does the full transfer matrix in the $k$ replica case continue to be classical, in same sense as $k=2$? The answer to this question is \textit{no}. Given a locally-scrambled ensemble, one can calculate the $d_{\text{eff}}^2\times d_{\text{eff}}^2$ transfer matrix, and one runs into a sign problem. This sign problem arises from the fact that we have a non-abelian gauge symmetry group, $S_k$. While standard sampling techniques can be applied here by reweighting the matrix elements, it's sample complexity will generally grow exponentially with the $L^1$-norm of the columns of the full transfer matrix. To avoid this problem, we instead look for a subspace of twirl-invariant operators which diffuse amongst each-other. The idea is to use this subspace to characterize the diffusive part of the operator dynamics. 

When studying qubit systems, one needs to be careful about using Schur-Weyl duality for $k>2$ due to linear dependence of permutation operators. However, one can check that twirl-invariant operators are equivalent to permutations on the $k$ replica spaces. We define the \textit{cyclic scalar basis} as the following linear combinations of identity and cycle permutations:
\begin{align}\label{eq:csbasis}
    \mathcal{O}^{(k)}_0=\hat{e}, \quad \mathcal{O}^{(k)}_1=(2^{k-1}\hat\Omega-\hat{e})/(2^{2(k-1)}-1),
\end{align}
where $\hat{e}=I^{\otimes k}$ is the identity permutation, and the cycle $\hat\Omega$ is chosen as the same cycle as in \cref{eq:otoc_def_replica_pic}. The cyclic scalar operators form a special subsector of the $SU(2)$ scalar invariants that resolve the cycle permutation and (as we show in the \cref{sec:C_Classicality}) classically diffuse amongst each other. Since $\mathcal{O}^{(k)}_0$ has no weight and $\mathcal{O}^{(k)}_1$ has full weight, these two operators can also be thought of as characterizing the diffusion of weight throughout the system. 

The astute reader will also note that the cyclic scalar basis, when $k=2$, is precisely the basis used in the previous section \cref{eq:2basis}. Therefore, when $k=2$, the cyclic scalar basis is a \textit{complete} operator basis. In $k=2$, there is no operator ``leakage'' outside of this subspace, so it is able to capture the full dynamics in the locally scrambled case. For $k>2$, the cyclic scalar basis is no longer complete, but we believe still captures the overall behavior of the $\kotoc$.

We now consider the transfer matrix $T^{(k)}$ for the $\kotoc$, whose components are defined in the cyclic basis as
\begin{multline}\label{eq:tmatk}
    \int_{\mathcal{U}}dU (U^\dagger)^{\otimes k} (\mathcal{O}_{i_c}^{(k)}\otimes \mathcal{O}_{j_c}^{(k)}) U^{\otimes k} \\= \sum_{i_r,j_r=0}^1T_{i_rj_r,i_c j_c}^{(k)}(\mathcal{O}_{i_r}^{(k)}\otimes \mathcal{O}_{j_r}^{(k)})+\dots,
\end{multline}
where the $\dots$ means additional terms that are not in the cyclic scalar operator subspace. As before, $\mathcal{U}\subset SU(4)$ is a locally-scrambled gate ensemble on two qubits. This is a $4 \times 4$ real transfer matrix that quantifies how the weight evolves under a locally-scrambled transfer matrix. The above equation can also be inverted to give the matrix elements in terms of the operators.

We now state without proof two properties of the transfer matrix that show that it is a classical transition matrix, giving rise to diffusive dynamics: 
\begin{align}
    T_{i_rj_r,i_c j_c}^{(k)}\geq 0, \quad \sum_{i_r,j_r}T_{i_rj_r,i_c j_c}^{(k)}=1.
\end{align}
As usual, we leave the proofs to \cref{sec:C_Classicality}. The specific matrix elements of $T^{(k)}$ are determined by the operator entanglements, 
\begin{align}\label{eq:purities}
    \mathcal{I}_{AA':BB'}^{(k)}&\coloneq \frac{1}{2^{2k}}\int_{\mathcal{U}}dU \Tr((\hat\Omega^\dagger\otimes I )\, (U^\dagger)^{\otimes k}( \hat\Omega\otimes I)U^{\otimes k}),\\
    \mathcal{I}_{AB':BA'}^{(k)}&\coloneq \frac{1}{2^{2k}}\int_{\mathcal{U}}dU \Tr((\hat\Omega^\dagger\otimes I) \, (U^\dagger)^{\otimes k}( I\otimes \hat\Omega)U^{\otimes k}),
\end{align}
which characterize the average scrambling power of the gate ensemble. These can be calculated for each gate ensemble either analytically or numerically, and define the probability distribution governing classical diffusion within the cyclic scalar basis. We can compute the transfer matrix exactly in terms of the gate parameters $t_x,t_y,t_z$ for the OLS gate ensemble. We leave the full transfer matrix in terms of these gate parameters in \cref{sec:C_TMATs}.

We now comment on the robustness of our simulation scheme for the choice of permutation basis. Our primary insight comes from understanding the $\kotoc$ as the diffusion of the bulk cycle permutation into an environment of identity permutations. One could be worried that the other permutations may diffuse at different rates into the environment, modifying important features like the generalized butterfly velocity. We find, however, that our method is robust to the choice of bulk permutation: choosing to track the evolution of a different permutation makes little difference for the overall diffusion rate in the system. We leave this analysis to the \cref{sec:C_robustness}.

\subsection{$\kotoc$ technique and simulations}

\begin{figure*}[t]
    \centering
    \textbf{Average $\kotoc$ space-time profile in one dimension (Ising, $J=\pi/8$).} \\ \vspace{5pt}
    \includegraphics[width=0.99\linewidth]{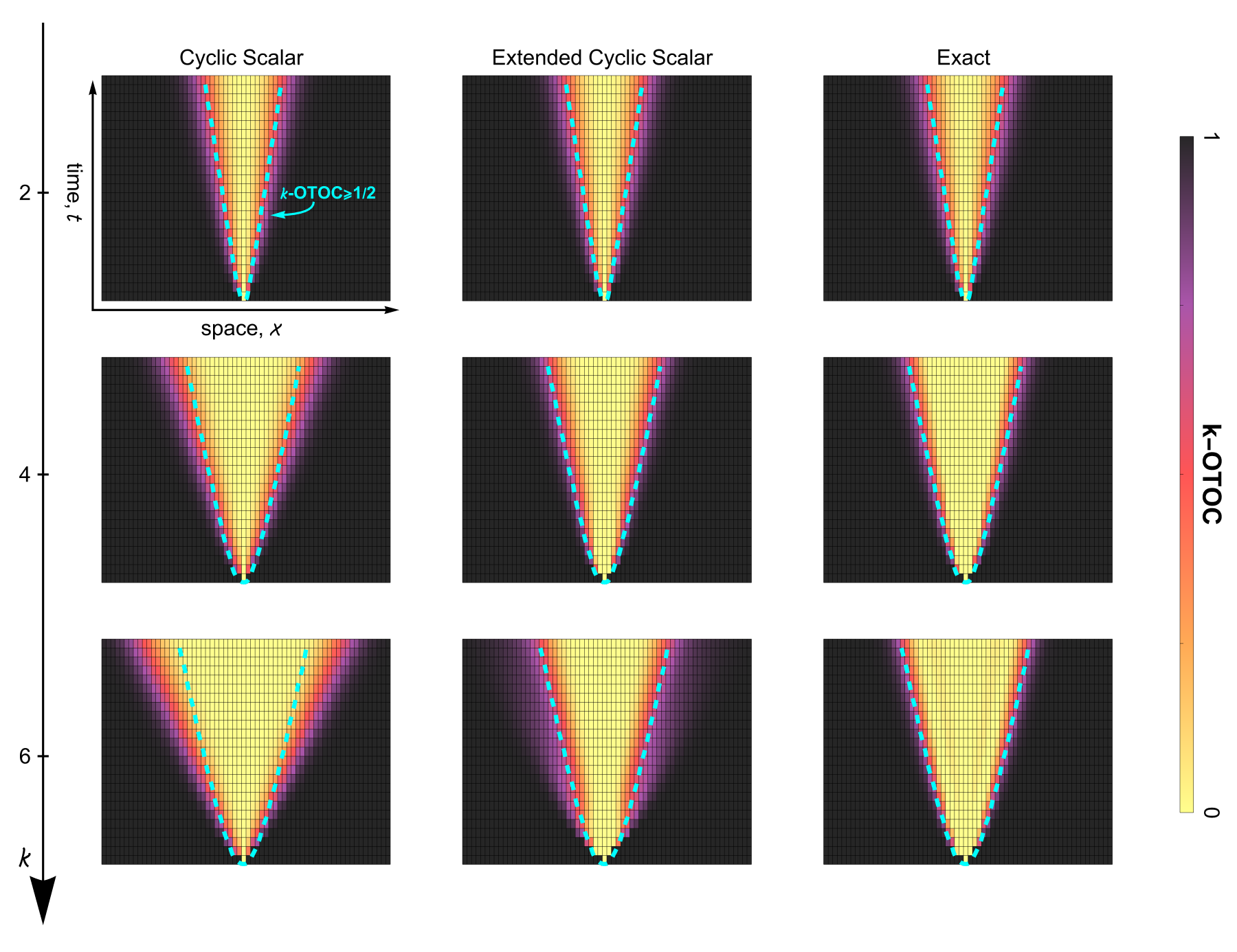}
    \caption{Average $\kotoc$ simulations in one spatial dimension on a 64 qubit system for a brickwall, OLS Ising ensemble with $J=t_x=\pi/8$ and $t_y=t_z=0$ up to circuit depth of $t=24$. Each time step is composed of an even and odd brickwall layer. The bound \cref{eq:otoc-kotoc-bound} is depicted with cyan blue dashed lines. The exact data was generated using a bond dimension $\chi=256$ MPS simulation of the full, twirl-invariant operator space ($d_{\text{eff}}=2,14,132$ for $k=2,4,6$, respectively). The exact data was also generated using the full transfer matrix. The ECS data was generated using the same maximum bond dimension of $\chi=256$ but only simulated the dynamics in the extended, cyclic scalar sub-space as discussed in the main text. The CS data was generated using the sampling procedure discussed in the text using 50000 samples. We now comment on several distinct trends in the figures: (i) all three clearly indicate a $\kotoc$ front that increases with $k$, in line with our intuition in \cref{eq:vb}; (ii) the cyclic scalar method shows the most rapid growth, but violates the bound in \cref{eq:otoc-kotoc-bound}, whereas the ECS and exact methods mostly agree on the location of the front; (iii) all three match exactly for $k=2$, as expected; (iv) for $k=4$, the ECS method is fairly accurate, but for $k=6$ predicts anomalous broadening in the front; (v) the ECS method also predicts an interesting ``squeezing'' effect at short times which doesn't seem to occur in the exact numerics.}
    \label{fig:vbtest}
\end{figure*}

Now that we have the CS transfer matrix for an arbitrary choice of parameters, it is a simple matter to generalize the previous algorithm to the case for $k>2$. The CS algorithm is nearly identical to before, except with an updated transfer matrix $T^{(k)}$ for the cyclic scalar basis at higher replica order $k$. Another minor difference is the weighting of $\mathcal{O}^{(k)}_1$ in the final calculation of the $\kotoc$. We leave these details to the appendix, \cref{sec:C_Classicality}.

In \cref{fig:vbtest}, we see some example simulations for the $\kotoc$ for a weakly entangled Ising gate and various replica number $k$. An immediate observation from these simulations is that, in the cyclic scalar model, the effective butterfly velocity increases rapidly with $k$. Furthermore the front is contracted, and the $\kotoc$ approaches the expected limits inside and outside the lightcone. Moreover, we see that the bulk becomes more uniform and more featureless as we increase $k$. In this sense, the large $k$ limit seems to mirror the large $t$ limit, but only inside the lightcone of the source operator. 

We can further perform some basic sanity checks of the algorithm. First, we observe that the $\kotoc$ always decays to zero in the bulk, which is consistent with our analysis of the $\kotoc$ transfer matrix and the bulk weight tending towards $\frac{2^{2(k-1)}-1}{2^{2(k-1)}}$. Since the exact many-qubit $\kotoc$ limit \cref{eq:kotoc_lims} also decays to an exponentially small value $O(2^{-2n})$ for large systems, our simulations are consistent with this picture.

Moreover, one can confirm that the final state of evolution tends towards the all cycles state which is precisely the leading order contribution to the $\kotoc$ at late times. Thus, our CS simulation scheme does in fact capture some of the desired phenomenology of the replicated operator state at late times.

We can also check that butterfly velocity seen from the $\kotoc$ is consistent with \cref{eq:echo-front-drift}. While the true generalized butterfly velocity (depending on how one defines it) differs from the CS front velocity in \cref{eq:echo-front-drift}, we nevertheless see that the algorithm can capture the location of the front expected from the CS method.

It is worth emphasizing that for higher-order OTOCs, the stochasticity of the transfer matrix does not by itself control the error introduced by discarding the other twirl-invariant operators. We therefore interpret the higher-order profiles as coarse-grained predictions of the cyclic scalar approximation. In contrast, the $k=2$ simulation and profiles are exact. While aspects of these $\kotocs$ are not captured well by our approximate algorithm, our desiderata are somewhat limited. Nevertheless, we now isolate several key features which the CS method gets wrong. 

First, in \cref{eq:kotoc_lims}, we observe that the single qubit $\kotoc$ tends towards a finite value $O(1/k^2)$ for small $k$, which does not match the above $\kotoc$ formula evaluated on a single site with average occupation one. This is not surprising, as our intuition for focusing on the cyclic scalar basis derives from our intuition about the late time behavior of permutation operators in a thermalizing circuit. In some sense, the single qubit $\kotoc$ value is an extreme, non-entangling limit of locally-scrambled evolution that we are not interested in. However, even after one application of a gate, by comparing with exact numerics for small systems, we find that the CS method can get the sign of the $\kotoc$ wrong or produce significantly differing values locally. While the difference in the bulk value vanishes for large systems, these discrepancies raise concerns about its viability for predicting average $\kotoc$ values in real experiments.

Second, we know from \cref{eq:otoc-kotoc-bound} that the growth of the $\kotoc$ is constrained. Namely, boosts to the butterfly velocity from increasing $k$ are expected to vanish asymptotically. From \cref{fig:vbtest}, and our analysis of the butterfly velocity in simple particle transfer models in the \cref{sec:B_VB}, we find that the CS method incorrectly predicts an asymptotically finite increase to the butterfly velocity as we increase $k$. Therefore, we seek an improved approach that mitigates these issues while still retaining simulability.  

The issues arise partly from the peculiarity of the replica operators $\Phi^{(k)}(Z^{\otimes k})$ and $\Omega^\dagger\Phi^{(k)}(Z^{\otimes k})$ present in the $\kotoc$ when viewed as an overlap in the replica theory. Neither of these operators are representable by CS basis when $k>2$. It is the inability of representing these replica operators in the cyclic scalar basis that leads to inaccuracies even in the $t\rightarrow 0$ limit. Therefore, to mitigate these concerns and produce an algorithm that can capture the early time behavior better, we introduce an expanded local operator algebra.

\subsection{Extending the cyclic scalar method}

We will enlarge the cyclic scalar basis to include $\Phi^{(k)}(Z^{\otimes k})$ as follows. In order to do this, it is not enough to simply consider the three local operator basis spanned by $\hat e, \hat \Omega,$ and $\Phi^{(k)}(Z^{\otimes k})$. To reproduce the $t\rightarrow 0$ limit and a stochastic transfer matrix, we will need to consider the full, abelian algebra generated by these operators. Therefore, we define the abelian extended cyclic scalar algebra,

\begin{align}
 \mathcal A_{\mathrm{ab}}^{(k)}
 \coloneq \operatorname{alg}^{*}\!
 \left\{\hat\Omega,\Phi^{(k)}(Z^{\otimes k})\right\}.
 \label{eq:hyb_abelian_algebra}
\end{align}

The notation $\operatorname{alg}^{*}$ means the unital algebra generated by these operators and their adjoints (i.e., a unital ${}^*$-algebra). Note that this expanded algebra not only contains powers of the cycle, but also the locally twirled Pauli source and its products with powers of the cycle, i.e. the probe. 

Since the operator $Z^{\otimes k}$ is proportional to a total $S_z^{\text{tot}}$ rotation, it can be expanded in terms of the projectors $\Pi^j$ onto the copies of the total spin-$j$ irrep. Then, together with the powers of the cycle $\hat\Omega$, they span the abelian algebra $\mathcal{A}_{\mathrm{ab}}^{(k)}$, so we can bound the dimension as
\begin{equation}
    \dim \mathcal{A}_{\mathrm{ab}}^{(k)} \leq k(k/2+1).
\end{equation}
The cycle $\hat \Omega$ itself does not decompose into total projectors $\Pi^j$ since the cycle can act non-trivially in the multiplicity space. Nevertheless, because the cycle commutes with the total spin operator, it can be simultaneously diagonalized with the projectors $\Pi^j$. We can label the joint projectors $\Pi^{j,l}$ where $j$ is the total spin and $l\in\{ 0, 1,\dots, (k-1) \}$ defines the eigenphase of the cycle, i.e.
\begin{equation}
    \Pi^{j'}\Pi^{j,l}=\delta_{j,j'}\Pi^{j,l},\quad \hat \Omega\Pi^{j,l}=e^{2\pi il/k}\Pi^{j,l}.
\end{equation}
Since not every eigenvalue $l$ is guaranteed to appear in the total spin $j$ sector, the actual dimension of $\mathcal{A}_{\mathrm{ab}}^{(k)}$ will be smaller than the bound above. We list some exact dimensions in \cref{tab:abdim} for comparison with $d_{\text{eff}}$.
\begin{table}[t]
    \centering
    \begin{tabular}{c|c|c}
       $k$  & $\dim \mathcal{A}_{\mathrm{ab}}^{(k)}$ & $d_{\text{eff}}$ \\ \hline
       2  & 2  & 2\\
       4  & 6 & 14 \\
       6 & 16 & 132 
    \end{tabular}
    \caption{The dimension of the extended cyclic scalar algebra $\dim \mathcal{A}_{\mathrm{ab}}^{(k)}$ for different values of $k$ compared to the dimension of all twirl-invariant local operators allowed by local-scrambling.}
    \label{tab:abdim}
\end{table}
Nevertheless, while the abelian extension increases the local operator dimension beyond two, it does so only at-most polynomially in $k$. Because the algebra is abelian, $\mathcal{A}_{\mathrm{ab}}^{(k)}$ targets operators that are charge zero under a rotation of the replicas, i.e. 
\begin{equation}
    \mathcal{O}\in \mathcal{A}_{\mathrm{ab}}^{(k)}\implies \hat\Omega^\dagger \mathcal{O} \hat\Omega=\mathcal{O}.
\end{equation}
Surprisingly, when $k=4$, it fully spans the charge zero sector, while for $k\geq6$ the charge zero sector will be bigger. Moreover, since the replicated two-local evolution operator i.e. the adjoint action of $ U^{\otimes k}$, commutes with $\hat\Omega\otimes\hat\Omega$, the evolution is total charge preserving, and so we can think of the abelian extension in $k=4$ as targeting charge-neutral dynamics.  This dramatically improves the dynamical accuracy of the CS method at short times, since the charged sector needs at least a few layers before it can affect the dynamics, and so, for $k=4$, the ECS method is guaranteed to be exact for the first two layers of gates (one time step of \cref{fig:vbtest}).

The charge conservation also has another nice property: in $k=4$, it guarantees that the ECS technique is exact whenever the gates that connect the source to the probe do not form a loop, and in particular on the edge of the lightcone. 
The proof is given in \cref{app:ecs-lightcone} and works as follows. Conjugation by the cycle assigns a charge to every twirl-invariant operator, and each averaged gate conserves the total charge of its two legs. The source, the identity and both readouts are neutral. Two legs can nevertheless carry opposite charges between the gate at which they separate and a later gate at which they meet again, which requires a loop in the causal diamond [see \cref{fig:edge-learning}(b)]. Without a loop every leg is neutral, and at $k=4$, the neutral sector is the ECS algebra, so the ECS is exact. This is the case (i) for every probe until a gate acts on two sites that are both inside the lightcone, which in a brickwall chain is the third layer, and (ii) at any depth for probes whose diamond is a single path of gates, which in a brickwall chain are the two outermost sites of the lightcone on each side [see \cref{fig:edge-learning}(a)]. On a single path the exact average is a product of one-site maps at every $k$ [\cref{eq:lc-path}]; what is special to $k=4$ is that the ECS method reproduces it. At $k=6$ the neutral sector has 28 states and the ECS algebra 16, and neither statement holds for general gates.

\begin{figure*}[!th]
    \centering
    \textbf{ECS bond truncation error and space-time error profile in one dimension (Ising, $J=\pi/8$).} \\ \vspace{5pt}    
    \includegraphics[width=0.95\textwidth]{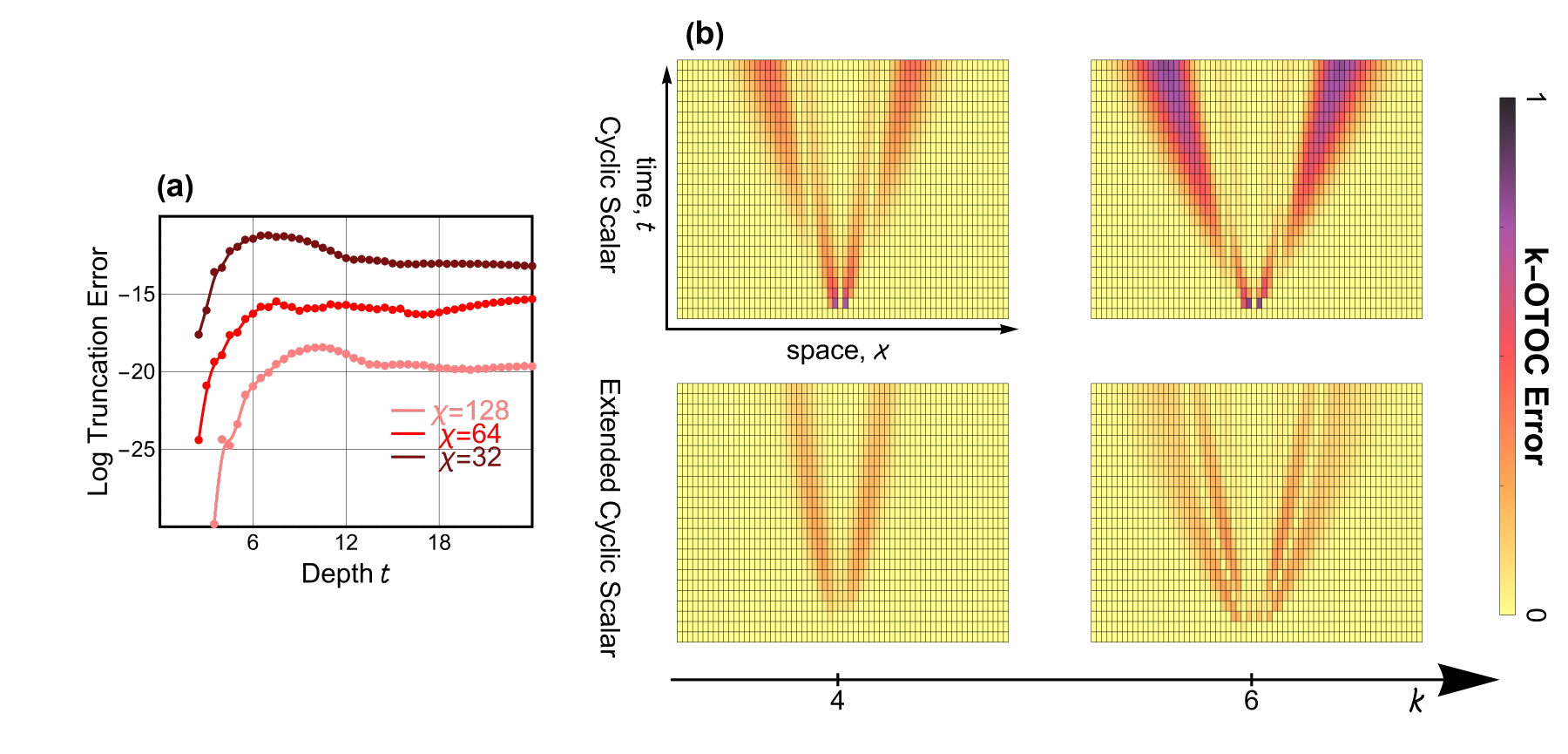}
    \caption{We analyze the convergence of the MPS technique utilized in the ECS method as well as its difference from exact numerics for a one-dimensional, Ising $J=\pi/8$ brickwall system. In (a), we look at the bond truncation error compared against $\chi = 256$ MPS simulation of the ECS technique. We find that the bond dimension converges smoothly. (b). Next, we analyze the error against exact $\kotoc$ numerics generated using an $\chi=256$ MPS simulation of the full twirl-invariant subspace. The corresponding simulations of the CS and ECS techniques are generated using 50000 MC samples and a $\chi=256$ MPS state. We find that the CS technique has significant error in the region between the true and predicted butterfly velocity. In comparison, the ECS method has relatively limited error, with the maximum deviation from the exact numerics never exceeding $\sim 0.3$ for both $k=4$ and $k=6$. While $k=4$ only shows a thin, faint region of error around the boundaries of the predicted front, the $k=6$ ECS technique produces an interesting error profile due to the anomalous squeezing effect observed in \cref{fig:vbtest}.}
    \label{fig:error}
\end{figure*}

Moving onto the dynamics, in the extended cyclic scalar basis spanned by $\Pi^{j,l}$, the transfer matrix $\tilde T^{(k)}$ can be defined similarly to \cref{eq:tmatk}, with

\begin{multline}\label{eq:ab_tmat_def}
    \int_{\mathcal{U}}dU (U^\dagger)^{\otimes k} (\Pi^{\underline{a}}\otimes \Pi^{\underline{b}}) U^{\otimes k} \\= \sum_{\underline{c},\underline{d}}\tilde{T}_{\underline{c}\underline{d},\underline{a}\underline{b}}^{(k)}(\Pi^{\underline{c}}\otimes \Pi^{\underline{d}})+\dots,
\end{multline}

where $\underline{a},\underline{b},\underline{c},\underline{d}$ label the joint eigenvalues $(j,l)$ of each projector. As before, the dots includes terms outside the extended cyclic scalar basis. Lastly, we state without proof that $\tilde T^{(k)}$ is classically stochastic, i.e. contains only non-negative entries and the columns sum to one, after a basis rescaling. We leave the proof to \cref{sec:ab_classicality}.

While our study mostly focuses on $k=2$ and $k=4$, the ECS method is also quantitatively exact in certain regimes for all even $k$. For example, in addition to capturing the desired bulk phenomenology, it is exact for dual-unitary circuits on three of the four lightcone-edge sites of a one-dimensional brickwall chain at any depth (see \cref{app:dual-unitary-appendix}). By a stay, we mean a gate along the lightcone-edge path at which the tracked operator exits on the same qubit it entered (with the other output leg contracted with $\hat\Omega$), rather than crossing to the opposite qubit. In dual-unitary circuits, every crossing step acts as the identity on all twirl-invariant operators and therefore commutes with projection onto $\mathcal{A}_{\mathrm{ab}}^{(k)}$, while both the twirled source $\Phi^{(k)}(Z^{\otimes k})$ and the boundary readouts $\hat\Omega$ and $\hat\Omega\Phi^{(k)}(Z^{\otimes k})$ lie in $\mathcal{A}_{\mathrm{ab}}^{(k)}$. Whenever a trajectory contains at most one stay, no ECS projection separates two stays, making the ECS method exact for all even $k$ on the zero-stay site and both single-stay sites (and, with the bipartite spin extension of \cref{app:dual-unitary-appendix}, on the two-stay site as well).

While the dynamics is classical, this does not necessarily guarantee sampling efficiency of the $\kotoc$. The key is that in the basis where the dynamics is classical, the $\kotoc$ should have a bounded variance. In the original cyclic scalar basis, this is guaranteed, but the abelian extension will generally contain basis elements $\Pi^{j,l}$ which can contribute to the variance of the sampled $\kotoc$ even outside the probe site. This cannot be fixed even with normalizing the basis to have unital overlap with $\hat\Omega$, as in \cref{eq:csbasis}. This causes the sampling complexity to diverge in a large system, and forces us to consider an alternative approach than Monte Carlo sampling. \cref{app:ecs-geometry} quantifies this cost and what a better choice of operator basis gains.

Instead, we evaluate the ECS network with tensor networks. The intuition comes from Grover and Fisher \cite{grover_fisher_sign_structure}, who show that the Rényi entropies of typical positive wavefunction are of
order one, and from \cite{akhtar_dual-unitary_2025,Akhtar2023Scalable,Akhtar2024Measurement,Akhtar2020MultiRegion}, where matrix product states describe the evolution of entanglement-feature states, whose sign structure is limited. Sampling fails while tensor-network contraction converges. The same separation is known for random tensor networks with a positive bias \cite{Jiang2025PositiveTN,chen-schuch-sign-tn-contraction}. Our network differs from those: our gate tensors are exactly nonnegative, and all signs sit in the one-site boundary vectors, a case that \cite{Jiang2025PositiveTN,chen-schuch-sign-tn-contraction} do not treat. We find that TEBD \cite{cirac_matrix_2021} converges when the state is carried in a local basis that contains the identity as a basis vector. In two dimensions we have checked the contraction on lattices of up to 6 × 6 qubits (\cref{app:ecs-geometry}).

We end this section with some figures demonstrating the updated desiderata for the ECS method: greater accuracy at short times and much smaller violations of known bounds. In \cref{fig:vbtest}, we observe the space-time profiles of the CS and ECS approaches against exact simulations. In particular, we find good agreement with the exact numerics for the ECS method. We also see that the ECS front generally sits behind the contour $\otoc=1-\frac{2}{k^2}$ predicted by \cref{eq:otoc-kotoc-bound}. In \cref{fig:error}, we look at the both the error against exact simulations and the truncation error of these two methods. We find that the bond dimension converges quickly in the ECS method. We also find that the ECS is more accurate at early and late times. We summarize the advantages and disadvantages between the CS and ECS methods in \cref{tab:CS/ECS-comparison}.

\section{Hamiltonian Learning via locally-scrambled OTOCs}\label{sec:applications}

\begin{figure*}[t]
    \centering
    \includegraphics[width=0.99\linewidth]{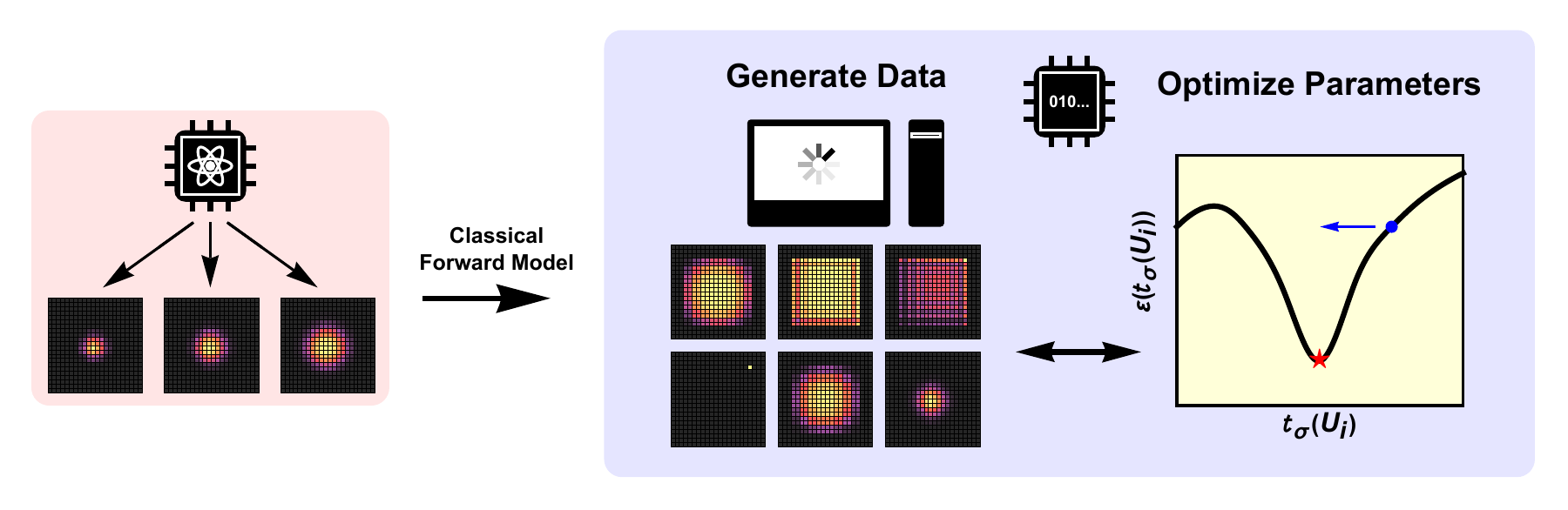}
    \caption{The scheme for Hamiltonian learning using locally-scrambled $\otoc$ data. Using $\otoc$ data from an experiment or quantum computer, we want to determine the locally-scrambled dynamics that is generating this data. This is like learning the dynamics up to local scrambling, or the OLS equivalence class corresponding to the underlying circuit. Traditionally, one required access to a quantum device to extract the dynamics comparing against the quantum device's simulation of the $\otoc$. The method works by comparing the output from the experiment to efficiently generated data on a classical device using the algorithm outlined in this paper. Because of the favorable $O(M/\epsilon^2)$ complexity scaling of our algorithm, and the compact parameter range of OLS gate ensembles, vast amounts of OTOC data can be efficiently generated and compared against on a classical device.
    }
    \label{fig:hltest}
\end{figure*}

Learning from quantum data is a novel and useful application for current quantum computers~\cite{huang_quantum_2022}. The problem can generally be stated as follows: Given some quantum states and/or measurement outcomes from a quantum system, how do we utilize that data to learn properties of the quantum system? It has been shown that quantum computers could be exponentially efficient in analyzing raw quantum data quantum-mechanically  due to their built-in ability to simulate quantum dynamics and/or construct nontrivial entangling quantum measurements efficiently~\cite{Rebentrost2014,Lloyd2014,Huang2021}. In general, the effectiveness of the learning protocol will depend on the structure of the quantum dynamics and the observables of interest. While learning quantum features from time-ordered correlators is generally difficult due to exponentially decaying signals in time, $\otocs$ can persist even at relatively late times~\cite{PhysRevResearch.5.043284,PhysRevA.108.062608}. This enables the efficient measurement of dynamical features such as operator entanglement at late times from OTOCs. This can be intuitively understood as another example of a more general property of quantum algorithms: protocols with access to both forward and backward evolution can measure properties with a scaling advantage over their counterparts that have access to only forward evolution~\cite{allen2026powertimereversalhamiltonian,tang2026amplitudeamplificationestimationrequire}.

This suggests that a quantum device capable of simulating $\otocs$ could be well suited for learning features from $\otoc$ data. In Ref. \cite{Google2025OTOCs}, the authors show that 4-$\otoc$ data can be used to learn an unknown two-qubit unitary gate parameter $\xi$. In their version of the learning problem, one is provided the 4-$\otoc$ values of individual, known circuit instances containing a gate with an unknown gate parameter $\xi^*$, and the goal is to identify the value $\xi^*$ of the gate parameter $\xi$. They solve the problem by utilizing their quantum computer to simulate the 4-$\otoc$ of the same circuit instances for different values of $\xi$. By comparing their simulation for each value of $\xi$ to the given data, they are able to ascertain the value of the hidden parameter $\xi=\xi^*$. In principle, their technique can be generalized to learn the parameters $(t_x,t_y,t_z)$ that identify a two-qubit unitary in the KAK form, $U=\exp(i(t_x XX+t_yYY+t_zZZ))$. Moreover, the ability to learn these Hamiltonian parameters has been conjectured as a viable path to practical and verifiable quantum advantage from simulating OTOCs~\cite{Google2025OTOCs,kammerlander2026compendiumsuperquadraticcomputationalquantum}. The proposed practical quantum advantage arises from the difficulty of exactly simulating higher order $\otocs$ in chaotic systems. While recent studies focus on the instance-wise complexity of 1d $\otoc$ simulation in Haar-random circuits, e.g. \cite{liu2026efficientclassicalalgorithmotocs,lewis2026provablyefficientclassicalalgorithm}, it seems that even average, locally-scrambled $\otocs$ are hard to simulate exactly for $k>2$ (in the sense that no provably efficient and exact method is known). Our work points to some approximate methods for $k>2$ that seem efficient, but these methods simplify the underlying average operator dynamics. Hence, measurements of chaotic 4-$\otocs$ as demonstrated in \cite{Google2025OTOCs} are remarkable given the obvious challenges to simulating them classically.

Recent attempts have been made to simulate $\otocs$ in random unitary circuits to understand proposals for practical quantum advantage~\cite{liu2026efficientclassicalalgorithmotocs,lewis2026provablyefficientclassicalalgorithm,bermejo2026tensornetworksbeliefpropagation,mele2026verifiablequantumadvantagerandom}. Interestingly, the two-qubit gate in \cite{Google2025OTOCs} is locally equivalent to $ U(\xi, \phi) = \exp \left[i\left(\frac{\pi}{4} XX+\frac{\pi}{4} YY+J ZZ\right)\right]$ where $J=(2 \xi-\phi) / 4$. With $\phi$ known, the hidden parameter $\xi$ enters every locally-scrambled average only through the gate invariant $J$, up to $\xi\rightarrow\phi-\xi$ (mod $\pi$), which gives a locally equivalent gate. Note that this gate is quite special and belongs to the class of so-called \textit{dual-unitaries}, whose $\otoc$ dynamics in one dimension are known exactly on the lightcone and, in special cases, inside it~\cite{yx73-dk86}. Given the literature on dual-unitary circuits~\cite{yx73-dk86,Chen2025freeDU,ternary_quantum_circuits}, it remains open whether their exact experiment is classically simulable. We show below that the averaged 2-$\otoc$ already determines $J$.

\begin{figure}[t]
    \centering
    \includegraphics[width=0.99\linewidth]{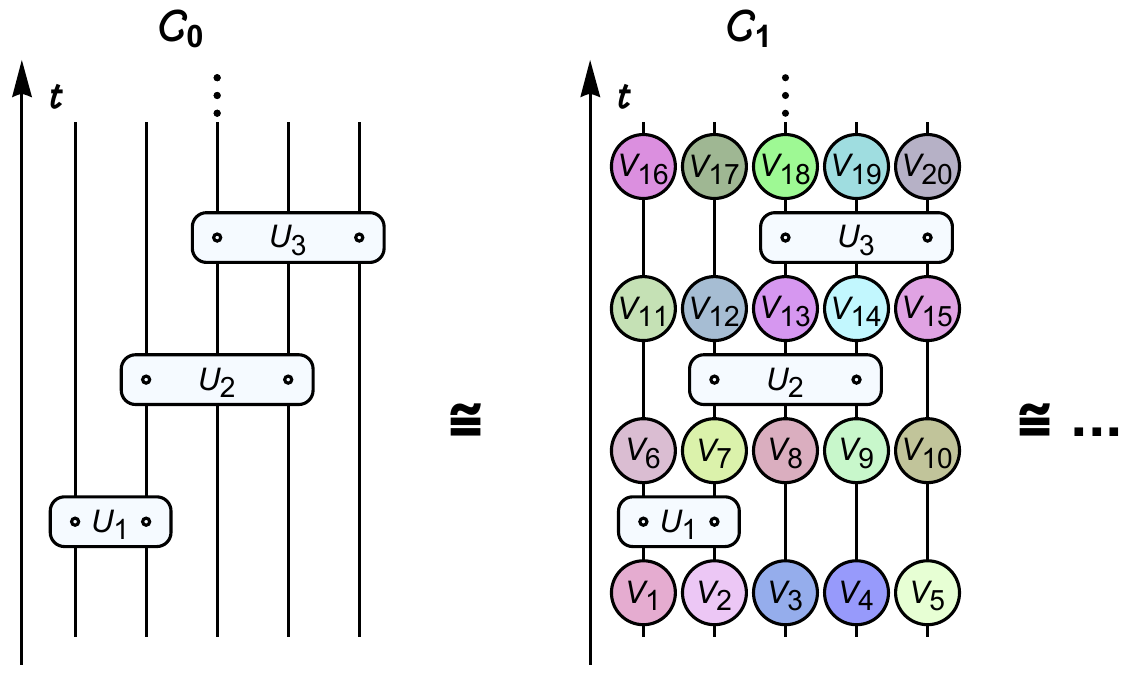}
    \caption{We depict an OLS equivalence class of circuits. On the left, we depict a circuit $\mathcal{C}_0$ composed of fixed gates $U_1,U_2,\dots$ which are arbitrary. An equivalent circuit $\mathcal{C}_1\cong\mathcal{C}_0$ to this one is depicted to the right, where local unitaries have been inserted between the gates. The equivalence class consists of all circuits related to the first by local basis insertions.}
    \label{fig:equiv}
\end{figure}

In this section, we will generalize this Hamiltonian learning task in a more practical setting. The objective can be stated as follows: suppose one wants to learn gate parameters of an unknown Hamiltonian, \textit{up to one-local scrambling}. For simplicity, we assume that the Hamiltonian evolution can be Trotterized and is two-local, and so the evolution is composed of a sequence of arbitrary, two-local unitary gates. One can then characterize the full circuit by learning each individual gate. However, instead of learning the full gate parameters, suppose that we want to learn their equivalence class under local scrambling. We can think of this equivalence class as forming the fiber in the space of unitary evolutions. By averaging over this fiber, we see that this equivalence class is determined by the OLS gate parameters of each gate $t_x^i,t_y^i,t_z^i$. The equivalence class is depicted in \cref{fig:equiv}. 

There are many reasons one might be satisfied by learning the equivalence class e.g. in locally-scrambled circuits, every element of the equivalence class is identical, so learning the equivalence class corresponds to learning the circuit parameters. This is true, for example, of the gate parameter learned in Ref.~\cite{Google2025OTOCs}, as we show below. Alternatively, one might be interested in coarse-grained features of the circuit such as its entanglement features. For chaotic circuits, learning the circuit's OLS equivalence class can often be a good first approximation to characterizing thermalizing dynamics, since OLS circuits automatically wash out any local, conserved densities.

Now, we propose our Hamiltonian learning task. Given averaged 2-$\otoc$ and 4-$\otoc$ data generated from a locally-scrambled quantum circuit $\mathcal{C}$, the goal is to characterize the gates of the circuit up to one-local scrambling. In the two-local case, this corresponds to learning the OLS parameters $t_x,t_y,t_z$ of each gate. There are potentially many different ways of providing the $\otoc$ data. For concreteness, we assume that the experimenter chooses the locations of the source $x$ and of the sink $y$, as well as the layers of the circuit on which the echo is run, as is possible on a gate-based processor. Instead of utilizing a quantum computer, our solution to the learning problem will utilize our exact algorithm for the average $\otoc$ together with our ECS method for simulating locally-scrambled 4-$\otocs$ on the lightcone edge. Both orders are needed: for a single gate, the 4-$\otoc$ alone provides only two numbers, one for each sink location, which cannot fix three parameters. We show below how to learn a gate that the echo can isolate, as well as the gates along a lightcone edge; whether $\otoc$ profiles in the bulk identify many independently varying gates at once remains open. The scheme is depicted in \cref{fig:hltest}.

Before proceeding, we discuss the limitations of our Hamiltonian learning framework. Firstly, it does not entail learning Hamiltonian parameters from systems that are not locally scrambled, e.g. Hubbard models, integrable systems, etc. Secondly, because our simulation scheme is approximate at later depths, it could provide imprecise estimates of the circuit parameters. The reason is that while the ECS method is exact for simulating 4-$\otocs$ for the first two layers of gates, effects from the cycle-charged sector can contribute at larger depth which are not captured by our technique. Thirdly, a locally-scrambled average does not change when a gate is multiplied by single-qubit unitaries, so one-local terms such as local fields and single-qubit phases cannot be learned, only the nonlocal part $(t_x,t_y,t_z)$ of each gate. Lastly, the average $\otoc$ and the 4-$\otoc$ on the lightcone edge do not distinguish a gate from its mirror image, $t_z\rightarrow -t_z$.

\begin{figure*}
    \centering
    \includegraphics[width=0.9\linewidth]{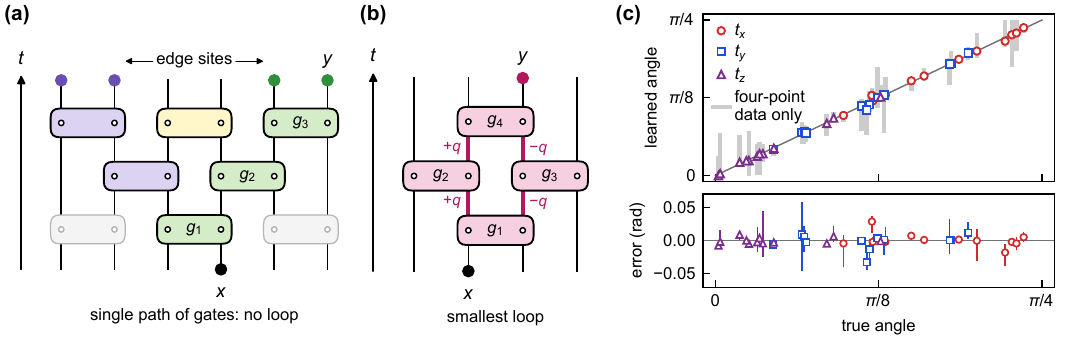}
    \caption{(a) We illustrate the sink locations along the light-cone for which the ECS technique is exact when $k=4$. When $x$ and $y$ lie along the same light-cone edge, their causal diamond is collapsed into a measure-zero, null boundary in which the charged sector cannot contribute. (b) We illustrate a choice for $x,y$ for which the charged sector \textit{can} contribute. Since the boundary conditions enforce charge neutrality, the only way for the charged sector to contribute is via a creation/annihilation process within the causal diamond. Whether such a process is possible depends on the specific circuit geometry: here we illustrate the smallest ``loop'' which can contribute in the one-dimensional, brick-wall case. (c) We test the learning procedure of \cref{sec:applications} on $12$ randomly chosen gates, each in a homogeneous circuit with unknown gate parameters $(t_x,t_y,t_z)$. The input data are the averaged $2\textrm{-}\otoc$ and $4\textrm{-}\otoc$ on the lightcone-edge sites up to three layers (depth $t\le 1.5$), estimated from sampled circuits with $4\times 10^4$ shots per value. Top: learned versus true angle; gray bars indicate the range of each angle compatible with the $2\textrm{-}\otoc$ data alone. Bottom: estimation error (16th to 84th percentile error bars).}
    \label{fig:edge-learning}
\end{figure*}

We get around the second problem by focusing on the lightcone edge, where the ECS technique is \textit{exact} for $k=4$. For example, in one dimension, this is equivalent to utilizing $\otoc$ and 4-$\otoc$ data on just four sites at each depth, the two outermost sites of the lightcone on either side, as depicted in \cref{fig:edge-learning}(a). When the probe $y$ sits on the lightcone edge of $x$, unitarity simplifies the evaluation of the 4-$\otoc$ to a product of transfer matrices along the lightcone edge (\cref{app:ecs-lightcone}). In the $k=4$ case, these are 6 $\times$ 6 transfer matrices (see \cref{tab:abdim}), but can be reduced to 4 $\times$ 4 matrices due to the boundary conditions imposed by the initial operator $\Phi^{(4)}(Z^{\otimes 4})$ and final overlap with the sink. The values of the average $\otoc$ and 4-$\otoc$ along the lightcone edge can then be used to determine the gate parameters of each gate along the lightcone edge.

This suggests a novel framework to learn Hamiltonian parameters of arbitrary two-qubit gates using averaged 2-OTOC and 4-OTOC data. Suppose that one is given access to an oracle that can provide locally-scrambled 2-$\otoc$ and 4-$\otoc$ data from a circuit for arbitrary choices of the source/sink location and of the layers on which the echo is run. In this scenario, one wants to use this information to learn the individual gates that make up the circuit up to one-local scrambling. Then, to learn an arbitrary two-qubit gate, one chooses the source and sink to lie along a lightcone boundary on which the gate sits. By using the values of the $\otoc$ and 4-$\otoc$ along this lightcone, one can parameterize the gates along the lightcone edge one after the other, because each additional layer adds one new gate to the path. Since the ECS technique can efficiently and precisely simulate the 4-$\otoc$ along the lightcone edge, the ``learning'' happens entirely classically. This also highlights the fact that the inaccuracies in the ECS algorithm when describing bulk OTOC data do not significantly affect the Hamiltonian learning protocol discussed above, it only needs to be accurate along the lightcone edges for accurate and efficient learning.

One might be concerned that this data would be insufficient to learn the full invariants of the two-qubit gate parameters under locally-scrambled condition. However, here we show that the 2-$\otoc$ data on the two qubits of a gate fixes the two invariants $\mathcal{I}_1$ and $\mathcal{I}_2$ defined below, and the 4-$\otoc$ on the same two qubits fixes a third [\cref{eq:lc-one2,eq:lc-one4}]. Together they determine the set $\{\cos^2 2t_x,\cos^2 2t_y,\cos^2 2t_z\}$, that is, the gate up to one-local scrambling and its mirror image $t_{x/y/z}\leftrightarrow-t_{x/y/z}$, so it suffices to simply minimize the squared error with the input data to determine the hidden gate parameters. In \cref{fig:edge-learning}(c), we demonstrate the efficacy of our approach by learning all three hidden parameters of randomly chosen gates from data on the lightcone edge of sampled circuits, with $4\times 10^4$ shots per measured value. The median error of the learned parameters is $0.004$~rad, and the largest error, $0.03$~rad, occurs where two of the parameters nearly coincide and the inversion is poorly conditioned. When every gate of the circuit is different, the gates along a lightcone edge are learned one after the other in closed form; with noise of $10^{-3}$ on every value, the median error grows from $0.01$~rad for the first gate to $0.07$~rad for the sixth. We find near-perfect prediction accuracy for the predicted value.

Under the hood, the algorithm works by essentially learning the gate invariants of the locally-scrambled gate ensembles. The $2\textrm{-}\otoc$ data fix two of the three invariants, leaving a one-dimensional curve of compatible gates, and the $4\textrm{-}\otoc$ data select a point along this curve. These gate invariants characterize the properties of the two-local unitary that are independent of local-basis choice. Because the procedure is learning intrinsically non-local data, the algorithm works by learning the \textit{entanglement features} of the underlying gate ensemble. By learning invariants such as these, the algorithm is able to isolate the gate parameters.

Lastly, we observe that the locally-scrambled 4-$\otoc$ is actually necessary for this generalized learning task, and cannot be accomplished using the standard $\otoc$. Contrarily, for the task of learning a single gate invariant, such as the one that carries $\xi$ in \cite{Google2025OTOCs}, the locally scrambled $k=2$ $\otoc$ suffices. Following Ref.~\cite{akhtar_dual-unitary_2025} (by a subset of the authors; see also Ref.~\cite{PhysRevResearch.4.013228}), the two invariants controlling the exact averaged four-point transfer matrix $T^{(2)}$ are
\begin{align*}
\mathcal{I}_1&=T^{(2)}_{10,10}=\frac{4\mathcal{I}_{AA':BB'}^{(2)}-1}{3},\\
\mathcal{I}_2&=T^{(2)}_{10,01}=\frac{4\mathcal{I}_{AB':BA'}^{(2)}-1}{3}.
\end{align*}
Here $\mathcal{I}_{AA':BB'}^{(2)}$ and $\mathcal{I}_{AB':BA'}^{(2)}$ are the operator purities across the two cuts of the normalized gate Choi state, with $A,B$ the output qubits and $A',B'$ their input copies. These invariants jointly determine the entangling power and gate typicality. They are functions of the local invariants of two-qubit gates. Already for a single locally-scrambled two-qubit gate, single-qubit Pauli source and probe operators on the same site or on different sites give $\otoc=(4\mathcal{I}_2-1)/3$ or $\otoc=(4\mathcal{I}_1-1)/3$, respectively, so both invariants are accessible. For the dual-unitary family $t_x=t_y=\pi/4$, $t_z=J$, we have $\mathcal{I}_1=0$ and $\mathcal{I}_2=1-\frac{2}{3}\cos^2(2J)$. Thus our exact averaged 2-OTOC algorithm suffices to infer the parameter of the corresponding one-parameter learning task in Ref.~\cite{Google2025OTOCs}: with the phase $\phi$ known, the unknown phase $\xi$ enters through $J=(2\xi-\phi)/4$, which can be inferred on a specified branch where $\mathcal{I}_2(J)$ is one-to-one and sufficiently sensitive. This determines the parameter up to the ambiguity left by local scrambling, $\xi\rightarrow\phi-\xi$ (mod $\pi$). This conclusion does not rely on Haar-random single-qubit gates. The single-qubit gates of Ref.~\cite{Google2025OTOCs} are rotations by $\pi/4$, $\pi/2$ or $3\pi/4$ about a random axis in the $xy$ plane, which do not even form a 1-design. Nevertheless, for their iSWAP-like gates and a $Z$ probe, the 2-$\otoc$ averaged over these single-qubit gates is exactly the one obtained with Haar-random single-qubit gates in their place, which our algorithm samples (see~\cref{app:google-design-properties}). The same does not hold for the 4-$\otoc$, nor for two-qubit gates that are not a SWAP times a diagonal gate. For a general gate, $\mathcal{I}_1,\mathcal{I}_2$ do not generically determine all three KAK parameters $(t_x,t_y,t_z)$ at a fixed gate duration. For more general OLS gates, for this reason, 4-$\otocs$ are required [see the gray bars in \cref{fig:edge-learning}(c)].

One more thing worth emphasizing here is to highlight the classicality of quantum features. This is by now well understood via statistical mechanical models for computing quantum many-body physics properties, such as the time it takes to form a unitary $t$-design. As it turns out, entanglement features are another rich example of this. Namely, one can learn a lot about a quantum many-body system (namely, large-scale entanglement structure) by a classical, coarse-grained description. This is useful since operator entanglement quantifies the cost of distributed quantum computing~\cite{necaise2026distributioncomplexityelectronicstructure}. One can also locate unentanglement in a quantum many-body state by using entanglement features~\cite{Bouland2025Unentanglement}. In this sense, the techniques discussed here are much more general than simply learning two-qubit gate invariants. They characterize the entanglement structure of quantum dynamics by an efficient coarse-grained classical structure.

\section{Conclusion and Outlook}

Quantum experiments with access to time-reversal can efficiently measure out-of-time-ordered correlators, which probe nonlocal features of quantum many-body systems that are generally inaccessible via usual correlation functions. Although the full simulation of chaotic quantum dynamics is expected to be classically hard, within the description of a complex quantum process there could be a hidden classical process that captures much of its phenomenology. For example, matrix product states provide a classical description of gapped ground states in one dimension~\cite{cirac_matrix_2021}, and stabilizer methods provide a simple description of Clifford circuits~\cite{PhysRevA.70.052328}. Similarly, statistical mechanical models enable an efficient classical description of entanglement dynamics~\cite{Nahum2018,vonKeyserlingk2018operator}, the growth of circuit complexity~\cite{hunter-jones_unitary_2019,brandao_models_2021}, and measurement-induced phase transitions~\cite{PhysRevB.101.104301,PhysRevB.101.104302} in random quantum circuits. In this work, we show that averaged, locally-scrambled quantum echoes can provide another example: behind them lies a commuting structure in which the operator weight diffuses classically. This classical part of quantum echoes can be simulated efficiently and already suffices for learning two-qubit gate invariants.

The key ingredient in our classical description is local basis invariance, which exposes certain structure of quantum many-body entanglement, even for chaotic and volume-law entangled evolutions~\cite{akhtar2023reject}. As we show, local basis invariance provides a minimal coarse-graining that also simplifies the dynamics of $\kotocs$. Building upon previous work on transfer matrices for locally-scrambled dynamics, we show that the averaged OTOC of a circuit with $M$ gates can be estimated to precision $\epsilon$ in time $O(M/\epsilon^2)$, by sampling the classical (hydrodynamical) dynamics of the operator weight. This description is exact, regardless of circuit depth, locality, and dimensionality. We generalize it to $\kotocs$ by projecting onto commuting subalgebras of the replicated operator dynamics, leading to an approximate method for higher-order echoes that is exact for the 4-OTOC on the lightcone edge.

Higher-order echoes provide information beyond the standard OTOC, even though their profiles have less visible structure. In our cyclic scalar model, the profile of the $\kotoc$ flattens at finite depth as $k$ increases (\cref{fig:vbtest}). The exact averages show a milder version of this effect: the front sharpens, and its lead over the front of the standard OTOC is limited by a bound. Despite this sharpening of the front, the 4-OTOC measures a gate invariant that is otherwise inaccessible to the standard OTOC (see~\cref{sec:applications}). One can understand this by noting that the $\kotoc$ probes the $k$-th moment of the underlying gate ensemble, so that higher orders can resolve features of the dynamics that are hidden to the lower ones. It will be interesting to explore whether these structures persist in disordered systems, which have richer physics.

Our work turns the classically simulable part of OTOC data into a forward model for learning the two-qubit gates of an unknown circuit from averaged echo data. In particular, the averaged 2-OTOC fixes two of the three invariants of a two-qubit gate and the 4-OTOC on the lightcone edge fixes the third, leading to the full learning of two-qubit gate invariants. While we have introduced an efficient and approximate classical forward model for this specific Hamiltonian learning task, we emphasize that the unknown quantum data must still come from a quantum device or experiment. Namely, only the measurement of the echoes requires the quantum processor, whereas the forward model and the optimization are classical, which also makes the learning task easy to verify. 

Beyond hardness and utility, practical quantum advantage also requires classical verifiability. While classically hard quantum dynamics can in principle be cross-checked against other quantum simulators or natural quantum systems, direct classical verification (analogous to checking prime factors in Shor's algorithm) is generally unavailable for many-body time evolution. Even if individual circuit instances cannot be verified classically, ensemble averages can still provide rigorous and scalable consistency benchmarks without simulating the quantum computation itself~\cite{dunjko2026benchmarkingquantumalgorithmsquantum}. Our framework realizes this principle for quantum-echo-based Hamiltonian learning: given instance-wise locally-scrambled echo measurements used to infer candidate Hamiltonian parameters, one can average the measured signals across circuit instances and check consistency against our classical forward model. This enables benchmarking the ensemble-level accuracy of the experiment without simulating individual circuit instances. Moreover, the generality of locally-scrambled dynamics provides structure that is absent in Haar-random circuits, unitary $t$-designs and randomized benchmarking, and could enable novel verification and validation protocols within quantum-HPC testbeds~\cite{mohseni2026buildquantumsupercomputerscaling,necaise2026distributioncomplexityelectronicstructure}.

From the perspective of useful quantum advantage, it is not only important for a task to be classically hard, but it also needs to be practical. The recent experimental measurement of higher-order OTOCs in Ref.~\cite{Google2025OTOCs} suggested a viable path towards practical quantum advantage by learning unknown parameters of a two-qubit unitary. The instance-wise simulation of such echoes in two dimensions remains hard for all currently known classical techniques, such as tensor network Monte Carlo, Pauli propagation, and stabilizer simulation, among others. However, this does not exclude the possibility of solving the practical task via other means: as we show in \cref{sec:applications}, the locally-scrambled 2-OTOC ("OTOC1" in the notation of Ref.~\cite{Google2025OTOCs}) retains this parameter, up to a mirror symmetry. As a result, this learning task can be performed by classically simulating the averaged standard OTOC with our algorithm and fitting the parameter to the measured averages, circumventing the simulation of instance-wise quantum circuits.

In general, establishing practical quantum advantage necessitates the nontrivial task of not just refuting the existence of any effective or approximate simulation, sampling, or modeling over a desired probability distribution that is sufficient to achieve the task, but demonstrating that there does not exist any efficient classical way of achieving the underlying task itself. We hope that our work further sharpens the boundaries of practical quantum advantage and inspires the community to expand the horizons of what useful tasks a quantum computer can do.

\section*{Acknowledgments}
We thank Yi-Zhuang You for insightful discussions at KITP during the program on AI for Quantum Matter. The results presented in this work are the subject of a patent application (Patent Application No. 64/185,870).

\textbf{AI statement.} All ideas, proofs, coding, and writing in this paper were originally done \textit{by hand}. After finishing the first draft, we used Claude Fable 5.2 and Gemini Carbon extensively to assist with internal review and to fix errors and typos. In particular, AI helped to find background research and clarified certain connections with the literature. AI also generated the schematic in Figure 11 and assisted in writing~\cref{app:ecs-lightcone} through~\cref{app:google-design-properties}. All code was verified by the authors and we take responsibility for all content.

\bibliography{refs}
\PRLrefsep

\clearpage
\onecolumngrid
\widetext
\appendix
\crefalias{section}{appendix}
\crefalias{subsection}{subappendix}
\renewcommand{\theHequation}{\thesection.\arabic{equation}}

\section{Classical Diffusion of Pauli Weight in $k=2$ Replicated Operator Dynamics}\label{sec:A}
\subsection{Twirl Invariant Operator Basis in $k=2$}\label{sec:A_Basis}

In this section, we give a simple proof for why the twirl-invariant subspace for $k=2$ is spanned by just two operators. First, it is obvious that $II$ satisfies

\begin{align}
    (V\otimes V) (I\otimes I) (V^\dagger \otimes V^\dagger)= VV^\dagger\otimes VV^\dagger=I\otimes I
\end{align}

for any $V\in SU(2)$, so the operator $II$ is clearly a twirl-invariant.

Next, suppose that $\mathcal{O}$ is some other twirl invariant operator that is orthogonal to $II$. For simplicity, suppose we expand it in the Pauli basis as follows

\begin{align}
     \mathcal{O}=\sum_{i,j=0}^3 c_{i,j}P_i P_j 
\end{align}

where $c_{0,0}=0$ and $P_i$ is the compact representation of an arbitrary Pauli operator i.e. $P_0=I,P_1=X,P_2=Y,P_3=Z$. Then, if $\mathcal{O}$ is twirl-invariant, it follows that any term of the form $IP_i$ or $P_iI$, where $i>0$, must be zero, since we can always perform the single qubit rotation on each site that takes $P_i\rightarrow -P_i$. Moreover, all the terms of the form $P_i P_i$, where $i>0$, must have the same coefficient since there's a single qubit rotation that relates all of them i.e. rotation by $\pi/2$ about an orthogonal axis. Therefore, the twirl invariant operator must take the form

\begin{align}
    \mathcal{O}\propto XX+YY+ZZ.
\end{align}

How do we know that this twirl invariant, under any single qubit rotation $V$? First, recall that the Pauli matrices transform in the spin one representation of $SU(2)$ under the adjoint action of $V$. Therefore, under an arbitrary single qubit rotation,

\begin{align}
    XX+YY+ZZ=\sum_{i=1}^3 P_i P_i \rightarrow \sum_{i,j,k=1}^3 \mathcal{R}_{j,i}\mathcal{R}_{k,i} P_j P_k,
\end{align}

where $\mathcal{R} \in SO(3)$. Performing the sum over $i$ and using that $\mathcal{R}$ is an orthogonal matrix gives the desired result:

\begin{align}
    XX+YY+ZZ \rightarrow XX+YY+ZZ.
\end{align}

Hence, for $k=2$, the twirl-invariant subspace is spanned completely by 

\begin{align}\label{eq:app_2basis}
    \text{im }\Phi^{(2)}=\text{span }\{ II,XX+YY+ZZ\},
\end{align}

and we note that these are simply linear combinations of the identity and swap permutations on two qubits. $\blacksquare$

\subsection{Classicality of $T^{(2)}$}\label{sec:A_Classicality}

As previously discussed, the effect of local-scrambling is to reduce the dimension of operators that can live on a ($k$-replicated) site. This reduction is greatly advantageous when $k=2$, since it reduces the effective local dimension from 16 to 2. From \cref{eq:app_2basis}, we know that the only two types of operators that survive twirling are an operator with no support ($\mathcal{O}_0 \propto II$) and an operator with support $(\mathcal{O}_1\propto XX+YY+ZZ)$. Therefore, as in \cref{fig:diffusion} (b), we can visualize the basis states as an unfilled circle and a filled circle corresponding to the weightless and weighted operators, respectively:

\begin{align}
    \mathcal{O}_0=\ket{\lgwhtcircle} = II, \quad \mathcal{O}_1=\ket{\lgblkcircle} = \frac{1}{3}(XX+YY+ZZ).
\end{align}

In $k=2$, the classicality of the replicated operator dynamics follows from the structure of the $SU(2)$ rotation invariant operators for $k=2$, which forces the operator on each site and its replica to match exactly. Let $U\in\mathcal{U}$ be a gate belonging to a local basis-invariant ensemble. Then we can restrict the action of $U$ to the twirl-invariant operator space. Let $T^{(2)}$ represent the basis coefficients of the average action of this gate
\begin{align}
    \int_{\mathcal{U}}dU (U^\dagger)^{\otimes 2} (\mathcal{O}_i\otimes \mathcal{O}_j) U^{\otimes 2} = \sum_{k,l=0}^1T_{kl,ij}^{(2)}(\mathcal{O}_k\otimes \mathcal{O}_l),
\end{align}
where
\begin{align}
    T_{kl,ij}^{(2)}=\frac{3^{k+l}}{16}\int_{\mathcal{U}}dU  \Tr\left( (\mathcal{O}_k\otimes \mathcal{O}_l)(U^\dagger)^{\otimes 2} (\mathcal{O}_i\otimes \mathcal{O}_j) U^{\otimes 2} \right),
\end{align}
and the factor of $3^{k+l}$ is included to account for the basis operators being orthogonal but not being normalized. Immediately, several properties become of the transfer matrix $T^{(2)}$ emerge:
\begin{itemize}
    \item \textbf{Non-negativity of matrix elements $(T_{kl,ij}^{(2)}\geq 0)$:} Since the locally scrambled basis forces the operators on each site to match with their replica, and since $U$ also matches between the replica layers, the coefficients are a sum of strictly non-negative terms and so must all be positive. This only happens at $k=2$ because the permutation group $S_k$ is rather limited and only admits identity and swap operators, and the swap operator forces the operators on each site to match.
    \item \textbf{Columns add to one:} If we sum over $k,l$ and use the Fierz' identity, i.e. $2\,\textit{SWAP}=II+XX+YY+ZZ$, to represent the sum as a swap, we find that 
    \begin{align}
        \sum_{k,l=0}^1 T_{kl,ij}^{(2)} = \frac{1}{4} \Tr(\mathcal{O}_i \, \textit{SWAP}) \Tr(\mathcal{O}_j \, \textit{SWAP}) = 1
    \end{align}
\end{itemize}

The matrix elements describe a classical probabilistic process whereby a given weight configuration evolves via the application of a gate. The matrix elements themselves as functions of $\mathcal{U}$ are described in \cite{PhysRevX.11.031019,PhysRevResearch.4.013228,akhtar_dual-unitary_2025} and can be related to the average operator entanglements of the random channel described by $\mathcal{U}$. For a fixed Hamiltonian and locally-scrambled evolution, we give the matrix elements in terms of the parameters $t_x,t_y,t_z$ in \cref{sec:C_TMATs}. We reiterate that while the transfer matrix approach is approximate for $k>2$, it is exact in the $k=2$ case.

\subsection{Relation of Pauli Weight to $\otoc$ Weight}\label{sec:A_OTOCWeights}
Given a weight configuration i.e. a basis state $\bigotimes_{i=1}^n \mathcal{O}_{\alpha_i}$ where $\alpha_i\in\{0,1\}$, what OTOC value does it evaluate to? Since the basis operators $\mathcal{O}_0,\mathcal{O}_1$ are chosen such that their trace with $\hat\Omega$ is one, the only non-trivial contribution comes from the sink site $j$. The contribution from this site is 

\begin{flalign}\label{eqn:2weights}
    \Tr(\mathcal{O}_{i} Z^{\otimes 2}\hat \Omega)/2=
    \left\{
    \begin{array}{llll}
            \Tr(IZIZ)/2 &= &1 & i=0\\
            \frac{1}{3}(\Tr(XZXZ)/2+\Tr(YZYZ)/2+\Tr(ZZZZ)/2) &= &-1/3 & i=1
    \end{array}
    \right.
\end{flalign}

so each sample weight configuration contributes either 1 if site $j$ is empty or -1/3 if site $j$ hosts support. This makes it particularly easy to evaluate the OTOC given a weight configuration: if $\rho$ is the average occupation of $\mathcal{O}_1$ type operators, 

\begin{align}
    \otoc=1-\frac{4}{3}\rho.
\end{align}

So, by simulating the average occupation of the $\mathcal{O}_1$ according to the update rules given in the transfer matrix, we can efficiently evaluate the average $\otoc$.

\section{Higher order $\kotoc$ Phenomenology}\label{sec:B}

\subsection{$t\rightarrow 0$ Limit: Single Qubit $\kotocs$ in the Locally-Scrambled Case}\label{sec:B_SQ}

The single qubit $\kotoc$ is given by

\begin{align}\label{eq:app_sqotoc}
    \kotoc_{\text{sq}}=\frac{1}{2}\int dV \Tr((V^\dagger ZVZ)^k) 
\end{align}

where the integral is over $V\in SU(2)$. Let $V=V(\alpha,\beta,\gamma)$ be the Euler Angle representation of the $V$ in $SU(2)$. Then we have
\begin{align}
    V^\dagger Z VZ=e^{i\gamma Z/2}e^{i\beta Y/2}e^{i\alpha Z/2}Ze^{-i\alpha Z/2}e^{-i\beta Y/2}e^{-i\gamma Z/2}Z=e^{i\gamma Z/2}e^{i\beta Y/2}Ze^{-i\beta Y/2}e^{-i\gamma Z/2}Z,
\end{align}
where we used commutativity of $Z$ with any function of $Z$. Then, the trace in \cref{eq:app_sqotoc} reduces to only depending on one Euler angle,
\begin{align}
    \Tr((V^\dagger ZVZ)^k) =\Tr ( (e^{i\beta Y/2}Ze^{-i\beta Y/2}Z)^k) = \Tr \left( 
    \begin{pmatrix}
        \cos \beta & \sin \beta \\
        -\sin \beta & \cos \beta
    \end{pmatrix}^k \right).
\end{align}
The matrix in the trace is simply a rotation matrix, so its $k-$th power is also a rotation matrix with a rotation angle that is multiplied by $k$. Then
\begin{align}
    \frac{1}{2}\Tr((V^\dagger ZVZ)^k)=\cos(k\beta).
\end{align}
Thus the integrand can be easily integrated over $SU(2)$ in the Euler Angle coordinate basis. The integration measure is given by the Weyl integration formula, allowing us evaluate \cref{eq:app_sqotoc} finally below:
\begin{align}
    \kotoc_{\text{sq}}=\frac{1}{2}\int_0^\pi d\beta \sin \beta \cos k\beta=\begin{cases}
        0 & k\in 2\mathbb{Z}+1 \\
        \frac{-1}{k^2-1} & k\in 2\mathbb{Z}
    \end{cases},
\end{align}
and we note the interesting power-law dependence on $k$. $\blacksquare$

\subsection{$t\rightarrow \infty$ Limit:Many Qubit, Global Haar $\kotocs$}\label{sec:B_MQ}

In this section, we will derive the bulk saturation value of the $\kotoc$ at late times by choosing $\mathcal{U}$ to be a Haar-random global unitary. We can choose $\mathcal{O}_x=P,\mathcal{O}_y=Q$ to be arbitrary (non-identity) Pauli operators of arbitrary locality since the global unitary is blind to the geometry. We assume that we have many qubits, enough such that the (linearly independent) permutation decomposition of Schur-Weyl duality holds, then

\begin{align}
    \kotoc_{\text{mq}} = 
    D^{-1}\sum_{\sigma,\tau\in S_k} \textrm{Wg}^{(k)}(\sigma^{-1}\hat\Omega^{-1}\tau)\Tr(\hat\sigma P^{\otimes k})\Tr(\hat\tau Q^{\otimes k})
\end{align}

where $D=2^n$ and $\textrm{Wg}^{(k)}$ is the Weingarten function for replica order $k$ and dimension $D$. In the sum, $\sigma,\tau \in S_k$ are permutations, and $\hat\sigma,\hat\tau$ are their representations on the full $n$ qubit Hilbert space. An immediate observation is that this quantity, as defined, is identically zero for any odd $k$, since the traces of $P^{\otimes k}$ and $Q^{\otimes k}$ will give zero. For the time being, we will assume that $k$ is even and acknowledge that a redefinition is needed to model replicated dynamics for odd $k$. 

The large-$D$ behavior of the Weingarten function is given by
\begin{align}
    \textrm{Wg}^{(k)}(\sigma)= D^{-2k+n(\sigma)}(m(\sigma)+O(D^{-2}))
\end{align}
where $n(\sigma)$ is the number of disjoint cycles in $\sigma$, and $m(\sigma)$ is a non-zero $O(1)$ constant that depends on the conjugacy class of $\sigma$. For completeness, we give it here below,
\begin{align}
    m(\sigma)=\prod_{C_i\in \sigma}(-1)^{|C_i|-1}c_{|C_i|-1},
\end{align}
in terms of the disjoint cycles $C_i$ in $\sigma$, their lengths $|C_i|$, and the Catalan numbers $c_n$. The dominant contributions to the $\otoc$ will therefore come from permutations $\sigma,\tau$ for which $\sigma, \tau$ and $\sigma^{-1}\Omega^{-1}\tau$ contain the most number of cycles, since 
\begin{align}
    \kotoc =D^{-1-2k}\sum_{\sigma,\tau\in S_k'} (m(\sigma^{-1}\Omega^{-1}\tau)+O(D^{-2}))D^{n(\sigma)+n(\tau)+n(\sigma^{-1}\Omega^{-1}\tau)}.
\end{align}
In the above equation, the sum over permutations is constrained to $S'_k$ instead of the full permutation group $S_k$. This is because $\sigma,\tau$ must be composed of disjoint cycles of even length for the traces over $P^{\otimes k},Q^{\otimes k}$ to contribute. We denote this subset of permutations (namely, those which are products of cycles of even length), as $S'_k$. 

Let's analyze the exponent $n(\sigma)+n(\tau)+n(\sigma^{-1}\Omega^{-1}\tau)$ in the equation above. Since $\sigma,\tau$ cannot contain any trivial (length one) cycles, we have that $n(\sigma),n(\tau)\leq k/2$. On the other hand, there is no such constraint on $\sigma^{-1}\Omega^{-1}\tau$, so the last term is trivially bounded above by $k$ in the case where $\sigma^{-1}\Omega^{-1}\tau$ is the identity permutation. Overall, this bounds the exponent in the sum as  
\begin{align}
    n(\sigma)+n(\tau)+n(\sigma^{-1}\Omega^{-1}\tau)\leq 2k.
\end{align}
First, let us see if the bound above can be saturated. In order for that, it must be that $\sigma^{-1}\Omega^{-1}\tau=e$ where $e$ is the identity permutation in $S_k$, and $\sigma,\tau$ are involutions with no fixed points i.e. $\sigma,\tau$ are of the form $(i_1 i_2)\dots (i_{k-1}i_k)$ where $i_1\dots i_k$ is some rearragement of the sequence $1\dots k$. However, since $\Omega$ has odd sign for even $k$, and $\sigma,\tau$ have equivalent sign, it follows $\sigma^{-1}\Omega^{-1}\tau$ has odd sign. Therefore, it cannot be that $\sigma^{-1}\Omega^{-1}\tau=e$, so the bound cannot be saturated and $\kotoc$ must be $O(D^{-2})$ overall. 

While it is not possible to saturate the above bound, the next order does have solutions for arbitrary, even $k$. For these terms, 

\begin{align}\label{eq:app_2k-1power}
    n(\sigma)+n(\tau)+n(\sigma^{-1}\Omega^{-1}\tau)=2k-1,
\end{align}

and there are only two ways we can get this answer.

\begin{enumerate}
    
    \item $n(\sigma)=n(\tau)=k/2$ and $n(\sigma^{-1}\Omega^{-1}\tau)=k-1$. It turns out that there are exactly $(k/2)^2$ ways to do this.
    \begin{quote}
    \textit{Proof. } In order for $n(\sigma^{-1}\Omega^{-1}\tau)=k-1$, it must be that $\sigma^{-1}\Omega^{-1}\tau=(s_1 s_2)$ for some $s_1<s_2$. Let $n(\tau)=n(\sigma)=k/2$, so that $\tau,\sigma$ are a product of $k/2$ disjoint swaps i.e. $\sigma=(i_1 i_2)\dots (i_{k-1} i_k)$ and $\tau=(j_1 j_2)\dots (j_{k-1}j_k)$. WLOG, we can let $\Omega$ be any fixed $k-$cycle, so for ease of argument let $\Omega^{-1}=(1\dots k)$. Also, since there is a cyclic symmetry to the problem, we can simplify further and let $s_1=1$ and $s_2=s>1.$ Hence, let us start by determining the number of ways that the following equations hold:
    \begin{align}
        &\sigma=(i_1 i_2)\dots (i_{k-1} i_k), \\
        &\tau=(j_1j_2)\dots(j_{k-1}j_k),\\
        &\sigma(1\dots k)\tau=(1 \,s).\label{eq:app_cycleconst}
    \end{align}
    In the above, we use that $\sigma^{-1}=\sigma$ since $\sigma$ is a product of two cycles. Firstly, since $\sigma $ is determined by $\tau$ via \cref{eq:app_cycleconst}, there are at most $(k-1)!!$ solutions to the above constraint. There can clearly be much less, since \cref{eq:app_cycleconst} alone doesn't guarantee that $\sigma$ is a product of disjoint swaps. In fact, we will see that $s$ will strongly constrain $\sigma,\tau$ so that \cref{eq:app_cycleconst} holds. Moreover, not every value of $s$ has solutions. First, we show that the system of equations has $q$ solutions if $s=q+1$, where $k=2q$. 

    To see this, first let $(1,l)\in\tau$ where $l>q$. Then, since $1\rightarrow q+1$ in the overall permutation, we have that $(l+1,q+1)\in\sigma$. Moreover, since $l+1$ must be a fixed point of the whole cycle, we have that $(\tau(l+1)+1,l+1)\in \sigma$, which implies $\tau(l+1)+1=q+1$ i.e. $(q,l+1)\in\tau$. 
    \begin{align}
        &\sigma=(q+1,l+1)\dots,\\&\tau=(1,l)(q,l+1)\dots
    \end{align}
    Next, since $l+2$ and $q$ are fixed points of both sides, we have that $(\tau(l+2)+1,l+2)\sigma$ and $(\tau(q)+1,q)=(l+2,q)\in\sigma$. This implies $q=\tau(l+2)+1$, so $(q-1,l+2)\in\tau.$
    \begin{align}
        &\sigma=(q+1,l+1)(q,l+2)\dots,\\&\tau=(1,l)(q,l+1)(q-1,l+2)\dots
    \end{align}
    This line of argumentation will continue until
    \begin{align}
        &\sigma=(q+1,l+1)(q,l+2)\dots(l+1-q,1)\dots,\\&\tau=(1,l)(q,l+1)(q-1,l+2)\dots(l+1-q,2q)\dots
    \end{align}
    Next, we will use the transformation properties of the remaining points $q+1,\dots l-1$. Because $q+1\rightarrow 1$ in the overall permutation, $(\tau(q+1)+1,1)\in\sigma$, which implies $\tau(q+1)+1=l+1-q$ or equivalently $(q+1,l-q)\in\tau$. Since $l-q$ is a fixed point, this implies $(q+2,l-q)\in\sigma$. Continuing in this way, we complete the remaining swaps, so that $\tau$ and $\sigma$ are of the form
    \begin{align}
        &\sigma=(q+1,l+1)\dots(l+1-q,1)(q+2,l-q)\dots(l,2)\\
        &\tau=(q,l+1)\dots(l+1-q,2q)(1,l)\dots(l-q,q+1)
    \end{align}
    Overall, this gives $q$ distinct solutions, for each allowed value of $l=q+1\dots 2q$. Since the overall permutation has a cyclic symmetry, i.e. the permutation on the right could be $(i,i+q)$ and the argument above would be identical, this implies $q^2$ solutions.

    To understand why these are the only solutions, repeat the same arguments as above but starting with $l\leq q$. One quickly encounters a contradiction. $\square$

    \end{quote}
    \item $n(\sigma^{-1}\Omega^{-1}\tau)=k,$ and $n(\sigma)=k/2,n(\tau)=k/2-1$ or vice versa. It turns out that there are exactly $(\frac{k}{2})(\frac{k}{2}-1)$ ways for this to happen.
    \begin{quote}
    \textit{Proof.} The solutions to this are in one to one correspondence with the solutions to the first case, provided that $\tau$ does not contain the cycle $(1\,\frac{k}{2}+1)$, where we assume the RHS is $(1\,\frac{k}{2}+1)$ as before. Since there are precisely $\frac{k}{2}-1$ ways for this to happen, there are exactly $\frac{k}{2}(\frac{k}{2}-1)$ ways for this case to be satisfied. $\square$
    \end{quote}
\end{enumerate}

Interestingly, we find that the permutations which dominate the $\kotoc$ combine a small number of replica layers. We can view this as a form of entanglement monogamy in the replica layers. The layers tend to become strongly correlated pairwise. Gathering all the terms of order will give

\begin{align}
    \kotoc = \frac{k}{2}\otoc + O(D^{-4})\approx\frac{-k/2}{D^2}.\quad\blacksquare
\end{align}

This equation says that the bulk saturation value of the $\kotoc$ is simply a multiple of the usual $\otoc$. Interestingly, outside the lightcone, we expect $\kotoc=\otoc$, so the additional replicas modify the bulk dynamics but only by a linear factor. We can think of the $k/2$ factors of the $\otoc$ as arising from an additional pairs of replica spaces.

\subsection{General bounds on $\kotoc$ growth from $\otoc$}
\label{sec:echo-spectral-bound}

First, the $\kotoc$ unitary $M$, defined in \cref{eq:kotoc-unitary}, satisfies $\mathcal O_y M\mathcal O_y=M^\dagger$. Since $\mathcal O_y$ is unitary, the eigenvalues of $M$ 
occur in complex-conjugate pairs, with real eigenvalues allowed. If we consider $\phi$ as a random variable, then \cref{eq:kotoc-phase-formula} can be re-interpreted as an average over the phase angle variable,
\begin{equation}
 \kotoc=\mathbb{E}[\cos(k\phi)] .
 \label{eq:echo-spectral-means}
\end{equation}
where we've incorporated the symmetry $\phi\rightarrow-\phi$ in the spectrum. In particular, $\otoc=\mathbb E[\cos(2\varphi)]$. The average $\mathbb{E}$ does not assume anything about the unitary ensemble $\mathcal{U}$. 

Using the trigonometric identity $\cos(k\phi)=2\cos^{2}(k\phi/2)-1$, we get that 

\begin{equation}\label{eq:echo-spectral-variance}
    \kotoc=2(\text{Var}[\cos(k\phi/2)]+((\frac{k}{2})\text{-OTOC})^2)-1
\end{equation}
and hence the two-sided bound follows
\begin{equation}
 2((\frac{k}{2})\text{-OTOC})^2-1 \leq  \kotoc \leq 1 .
 \label{eq:hyb_moment_bound}
\end{equation}

In the case $k=4$, this says that $2(\otoc)^2-1\ \leq\ 4\textrm{-}\otoc\ \leq\ 1$. Alternatively, we can also use that $|\sin(m\varphi)|\leq m|\sin\varphi|$ for every positive integer $m$ (by the sine addition formula and induction). Taking $m=k/2$ and using some more trigonometric identities gives
\begin{equation}
 0\leq 1-\kotoc\leq (k/2)^2(1-\otoc).
 \label{eq:echo-spectral-all-orders}
\end{equation}
Therefore, along any sequence of sites and depths where the standard $\otoc$ tends to one, every fixed even-order $\kotoc$ also tends to one. However, finite-depth contours can still occur at different positions for different $k$. This allows us to observe an \textit{effective} butterfly velocity that seems to increase with $k$, in the sense that the bulk thermalization region spreads out farther as we increase $k$.

\section{Notes on simulation of $\kotocs$}\label{sec:C}

\subsection{Properties of the Average Twirl Operator $\Phi^{(k)}$}\label{sec:C_PHIK}

Local basis invariance ensures that the dynamics are symmetric under inserting an arbitrary local basis rotation $V\in SU(2)$. Since this property holds over the entire group $SU(2)$, the $k$-replicated operator dynamics are \textit{twirl-invariant}. At any time and at any site throughout the evolution, the replicated operator dynamics is invariant under the twirl operator $\Phi^{(k)}_d:\hom((\mathbb{C}^d)^{\otimes k})\rightarrow \hom((\mathbb{C}^d)^{\otimes k})$ given by
\begin{align}
    \Phi^{(k)}_d(X):=\int_{U(d)} dV (V^\dagger)^{\otimes k} X V^{\otimes k}
\end{align}
where we use the Haar integration measure. We will primarily be interested in this operator for qubits (when $d=2$), it will be helpful to consider arbitrary $d$ at the moment. In this sense, the replicated operator dynamics form, what can be understood as a \textit{twirl-condensate}. Moreover, the quantum evolution is constantly projected back onto the twirl-condensate, so we can study their effective action within the condensate.

Let us analyze the algebraic properties of $\Phi^{(k)}_d$. First, it is clear that $\Phi$ is hermitian (under the Hilbert-Schmidt inner product). Moreover, using multiplicative invariance in the Haar measure, it follows
\begin{align}
    (\Phi^{(k)}_d)^2(X)&=\Phi^{(k)}_d(X),
\end{align}
i.e. $\Phi^{(k)}_d$ is a projector, as expected. Therefore, the effect of twirling is to continuously project onto the $SU(2)$ symmetric operator subspace $\mathcal{B}^{(k)}_d$ which can be defined as the image of the map $\Phi$,
\begin{align}
    \mathcal{B}^{(k)}_d=\text{im }\Phi^{(k)}_d.
\end{align}
The dimension of this subspace $d_{\text{eff}}=\dim \mathcal{B}^{(k)}_d$ is given by the trace of $\Phi^{(k)}_d$ which can be determined through the integral
\begin{align}
    d_{\text{eff}}=\int_{U(d)} dV |\Tr(V)|^{2k}.
\end{align}
In random matrix studies, $d$ is usually taken to be sufficiently large, however, since we are primarily interested in qubit systems here, we will also consider the case $d=2$. In this case,
\begin{align}
    d_{\text{eff}}=\begin{cases}
        k! & d\geq k \\
        \frac{(2k)!}{(k+1)(k!)^2} & d=2, k>2
    \end{cases}
\end{align}
the local symmetric dimension is reduced from the usual result of $k!$ since for $d=2$ the symmetric group $S_k$ can no longer yield a faithful representation. Regardless, on $n$ sites, the space of local-basis invariant operators $\mathcal{B}^{(k,n)}_d$ is given as a tensor product of locally-invariant operators,

\begin{align}
    \mathcal{B}^{(k,n)}_d = \bigotimes_{i=1}^n\mathcal{B}^{(k)}_d.
\end{align}

The reduced local dimension is a major advantage for numerical simulations of $k-$replicated operator dynamics. Instead of having to consider the full $4^k$ basis, the computational basis is much smaller.

\begin{table}[htbp]
    \centering
    \begin{tabular}{c|c|c|c}
       $k$  & $4^k$ & $k!$ & $d_{\text{eff}}$ \\ \hline
       2  & 16  & 2 & 2\\
       3  & 64 & 6 & 5\\
       4  & 256 & 24 & 14
    \end{tabular}
    \caption{The effective symmetric dimension $d_{\text{eff}}$ for qubit ($d=2$) systems at different replica orders $k$.}
    \label{tab:symmdim_app}
\end{table}

Since $\Phi^{(k)}_d$ is a projector, its only eigenvalues are zero and one. Here, we describe how to enumerate the nontrivial (unital) eigenvectors. First, when $d>k$, Schur-Weyl duality gaurantees $k!$ independent, unital eigenvectors given by the representation of the permutation group elements on the $k$ tensor copies of the physical Hilbert space. 

In contrast, when $d=2$, the dimension is reduced. For concreteness, let us work in the Pauli operator basis $\mathcal{P}_k$ for the space of  $k$-replicated operators,
\begin{align}
    \mathcal{P}_k = \{ P_1 \dots P_k : P_i\in \{ I,X,Y,Z \} \}.
\end{align}

To form $SU(2)$ scalars out of the Pauli operators, it helps to first recall the identity for the transformation rule of a Pauli operator $O=\vec \omega \cdot \vec P = \omega_X X + \omega_Y Y+ \omega_Z Z$. Under the adjoint action of $V=e^{-i \frac{\theta}{2} \hat n \cdot \vec{P} }$, the Pauli vector $\vec\omega$ transforms in the vector (spin-1) representation of $SU(2)$

\begin{align}
    O\rightarrow O'=V^\dagger O V=\vec \omega' \cdot \vec P
\end{align}

where 

\begin{align}
    \omega'= e^{-i \theta \hat n \cdot \vec J} \cdot \omega
\end{align}

where $\vec J$ are the Lie algebra generators in the vector representation

\begin{align}
    (J_i)_{j,k}=i\epsilon_{ijk}.
\end{align}

Therefore, under replicated local basis rotation, a Pauli string of weight $k$ transforms in the tensor product representation of $k$ spin-1s, i.e.

\begin{align}
    P_1^{\alpha_1} \dots P_k^{\alpha_k} &\rightarrow (V^\dagger P_1V)\dots (V^\dagger P_1V) \\&=R_{\alpha_1 \beta_1}\dots R_{\alpha_k \beta_k} P_1^{\beta_1} \dots P_k^{\beta_k}.
\end{align}

The scalar invariants can be formed by enumerating the possible internal fusion channels from the fusion of $k$ spin-1s. These can be generated directly using the Clebsch-Gordan coefficients, but for small $k$ they are easy to find via inspection. Moreover, each scalar invariant corresponds to a symmetric tensor $\omega_{\alpha_1 \dots \alpha_k}$ of rank $k$ and dimension $3$, satisfying
\begin{align}
    \omega_{\alpha_1\dots\alpha_k}=R_{\alpha_1 \beta_1}\dots R_{\alpha_k \beta_k}\omega_{\beta_1\dots\beta_k},
\end{align}
for any $3\times 3$ rotation matrix $R$. For $k=1$, there are obviously no scalar invariants. Therefore, we start with the first non-trivial case.

$\underline{\bm{k=2}}$: The goal is to find symmetric, rank two tensors $\omega_{\alpha_1\alpha_2}$ of dimension 3. 
\begin{align}
\omega_{\alpha_1\alpha_2}=R_{\alpha_1\beta_1}R_{\alpha_2\beta_2}\omega_{\beta_1\beta_2}.
\end{align}
To eliminate the $R$ matrices on the right hand side, the tensor must contract them and so only the trace-channel survives,
\begin{align}
\omega_{\alpha_1\alpha_2}\propto \delta_{\alpha_1\alpha_2}.
\end{align}
This tensor corresponds to the equal superposition Pauli sum $XX+YY+ZZ$, which is of course related to the swap operator via the Fierz' identity. Together with the weight zero $P=II$, these give the two unital eigenvectors for $k=2$. Therefore, the local symmetric subspace is spanned by 

\begin{align}\label{eq:2basis_app}
    \mathcal{B}^{(2)}_2=\text{span}\{II,XX+YY+ZZ\}.
\end{align}

$\underline{\bm{k=3}}:$ The goal is to find symmetric, rank three tensors $\omega_{\alpha_1\alpha_2\alpha_3}$ of dimension 3. 
\begin{align}
\omega_{\alpha_1\alpha_2\alpha_3}=R_{\alpha_1\beta_1}R_{\alpha_2\beta_2}R_{\alpha_3\beta_3}\omega_{\beta_1\beta_2\beta_3}.
\end{align}

Since the product of three spin 1's produces only one scalar invariant, we only need to find one new tensor. The other scalar operators will be generated by the rank two symmetric tensors. This new tensor is evidently given by the determinant of a three by three matrix $R$, for which
\begin{align}
    \omega_{\alpha_1\alpha_2\alpha_3}\propto \epsilon_{\alpha_1\alpha_2\alpha_3}.
\end{align}
Therefore, the local symmetric subspace for $k=3$ is spanned by
\begin{multline}
    \mathcal{B}^{(3)}_2=\text{span}\{III,XXI+YYI+ZZI,XIX+YIY+ZIZ,
    IXX+IYY+IZZ,\\XYZ+YZX+ZXY-YXZ-ZYX-XZY\}.
\end{multline}

$\underline{\bm{k=4}}$: The goal is to find symmetric, rank four tensors. How many are there? There should be three such tensors since there are three ways to product four spin ones into a scalar. If we group the first two and last two spins together i.e. $(1\otimes1)\otimes(1\otimes 1)$, in order for the output spin to be spin zero, we must have the two spins match. Since there are three ways for this to happen ($0\otimes 0, 1\otimes 1$ and $2\otimes 2$) there are three scalar invariants given by $\omega\propto \delta_{\alpha_1\alpha_2}\delta_{\alpha_3\alpha_4}, \delta_{\alpha_1\alpha_3}\delta_{\alpha_2\alpha_4},$ and $\delta_{\alpha_1\alpha_4}\delta_{\alpha_2\alpha_3}$. These correspond to operators of the form 

\begin{multline}
    \sum_{i,j=1}^3P^iP^iP^jP^j, \sum_{i,j=1}^3P^iP^jP^iP^j, \sum_{i,j=1}^3P^iP^jP^jP^i
\end{multline}

which are all linearly independent but not orthogonal. The remaining 11 scalars for $k=4$ are given by the $IIII$, $\binom{4}{2}=6$ operators with weight two, and $\binom{4}{3}=4$ operators of weight three.

\subsection{Classicality of $T^{(k)}$ in the Cyclic Scalar Subspace}\label{sec:C_Classicality}

Schur-Weyl duality guarantees that the twirl-invariant operators are equivalent to permutations on the $k$ replica spaces. When $k\geq 3$, all $k!$ permutations are no longer linearly independent for qubit systems. Given a permutation $\sigma\in S_k$, we define its representation $\hat\sigma$ on $k$ copies of the local Hilbert space as
\begin{align}
    \hat\sigma\ket{i_1\dots i_k} = \ket{i_{\sigma(1)}\dots i_{\sigma(k)}}.
\end{align}
It's easy to check that these operators are in fact twirl invariant. We define the \textit{cyclic scalar basis} as the following linear combinations of identity and cycle permutations:
\begin{align}\label{kbasis}
    \mathcal{O}^{(k)}_0=\hat{e}, \quad \mathcal{O}^{(k)}_1=(2^{k-1}\hat\Omega-\hat{e})/(2^{2(k-1)}-1),
\end{align}
where $\hat{e}=I^{\otimes k}$ is the identity permutation, and the cycle $\hat\Omega$ is chosen as the same cycle as in \cref{eq:otoc_def_replica_pic}. In the Pauli basis, the cycle $\hat\Omega$ can be expanded as 
\begin{align}
    \hat\Omega=\frac{1}{2^k}\sum_P P\Tr(\hat\Omega \cdot P)
\end{align}
where the sum $P$ is over the Pauli group on $k$ qubits. In this form, it is easy to see that the cyclic scalar basis operators are indeed linearly independent for all $k$, and moreover orthogonal but not normalized. The cycle can also be expanded in the cyclic scalar basis as

\begin{align}\label{eq:resolve}
    \frac{1}{2}\hat\Omega=\frac{\mathcal{O}^{(k)}_0}{\Tr((\mathcal{O}^{(k)}_0)^\dagger\mathcal{O}^{(k)}_0)}+\frac{\mathcal{O}^{(k)}_1}{\Tr((\mathcal{O}^{(k)}_1)^\dagger\mathcal{O}^{(k)}_1)}
\end{align}

The cyclic scalar operators form a special subsector of the $SU(2)$ scalar invariants that resolve the cycle permutation and (as we will show momentarily) undergo classical diffusion. Since $\mathcal{O}^{(k)}_0$ has no weight and $\mathcal{O}^{(k)}_1$ has full weight, these two operators can be thought of as characterizing the diffusion of weight throughout the system.

Let us denote the full, local scalar basis as 
\begin{align}
    \mathcal{B}^{(k)}_2=\{ \mathcal{O}^{(k)}_0,\mathcal{O}^{(k)}_1,\dots \mathcal{O}^{(k)}_{d_{\text{eff}}-1} \}
\end{align}
where the additional operators are the Gram-Schmidt completion of the local, twirl-invariant operator basis. Hence, by construction, they must each be orthogonal to the cyclic scalars $\mathcal{O}^{(k)}_w$, from which it follows that these operators do not contribute to the $\kotoc$ outside the probe site $j$. The reason is as follows. Outside the probe site, the $\kotoc$ is defined by taking an overlap with the global cycle permutation which is a tensor product of cycle permutations $\hat\Omega^\dagger$ on each site. Since the cyclic scalars resolve the identity, and the remaining operators must be orthogonal to them, they must also be orthogonal to the cyclic permutation on each site. In this sense, only the cyclic scalars are visible the $\kotoc$. In contrast, the cyclic scalar basis elements always have the same constant overlap with the cycle:
\begin{align}\label{cycle_normalization}
    \frac{1}{2}\Tr(\hat\Omega^\dagger\mathcal{O}^{(k)}_0)=\frac{1}{2}\Tr(\hat\Omega^\dagger\mathcal{O}^{(k)}_1)=1
\end{align}
At the site $j$, the overlap with $\hat\Omega$ is prepended with a product by $Z^{\otimes k}$ so the overlap is no longer with a fixed permutation, and therefore it's possible for operators outside the cyclic scalar basis to contribute. These fluctuations can contribute to the $\kotoc$, but become less relevant as the system thermalizes for reasons we discuss in the main text.

We now consider the transfer matrix $T^{(k)}$ for the $\kotoc$, whose components are defined in the cyclic basis via \cref{eq:tmatk} in the main text:
\begin{align}
    \int_{\mathcal{U}}dU (U^\dagger)^{\otimes k} (\mathcal{O}_{i_c}^{(k)}\otimes \mathcal{O}_{j_c}^{(k)}) U^{\otimes k} = \sum_{i_r,j_r=0}^1T_{i_rj_r,i_c j_c}^{(k)}(\mathcal{O}_{i_r}^{(k)}\otimes \mathcal{O}_{j_r}^{(k)})+\dots,
\end{align}
where the $\dots$ means additional terms that are not in the cyclic scalar operator subspace. This is a $4 \times 4$ real transfer matrix that quantifies how the weight evolves under a locally-scrambled transfer matrix. The above equation can also be inverted to give the matrix elements in terms of the operators.

We now prove two properties of the transfer matrix that show that it is a classical transition matrix, giving rise to diffusive dynamics.

\begin{itemize}
    \item \textbf{Non-negativity of matrix elements:} Let the average action of replicated gate ensemble be $\Phi_U^{(k)}(X)=\int dU (U^{\otimes k})^\dagger X U^{\otimes k}$. Then, from the definition of the basis elements \cref{kbasis}, we can check that the independent, non-trivial matrix elements are given by
    \begin{align}
        T^{(k)}_{10,10}=\frac{1}{2^{2k}(2^{2(k-1)}-1)}\Tr \left( (2^{k-1}\hat\Omega^\dagger-I)\otimes I \right.   \left. \Phi_U^{(k)}((2^{k-1}\hat\Omega-I)\otimes I) \right),
    \end{align}
        \begin{align}
        T^{(k)}_{10,01}=\frac{1}{2^{2k}(2^{2(k-1)}-1)} \Tr \left( (2^{k-1}\hat\Omega^\dagger-I)\otimes I \right.  \left. \Phi_U^{(k)}(I\otimes (2^{k-1}\hat\Omega-I)) \right),
    \end{align}
    \begin{align}
        T^{(k)}_{11,10}=\frac{1}{2^{2k}(2^{2(k-1)}-1)} \Tr \left( (2^{k-1}\hat\Omega^\dagger-I)\otimes (2^{k-1}\hat\Omega^\dagger-I) \right. \left. \Phi_U^{(k)}((2^{k-1}\hat\Omega-I)\otimes I) \right),
    \end{align}
    \begin{align}
        T^{(k)}_{10,11}=\frac{1}{2^{2k}(2^{2(k-1)}-1)^2} \Tr \left( (2^{k-1}\hat\Omega^\dagger-I)\otimes I \right. \left.  \Phi_U^{(k)}((2^{k-1}\hat\Omega-I)\otimes (2^{k-1}\hat\Omega-I)) \right),
    \end{align}
    and 
    \begin{align}
        T^{(k)}_{11,11}=\frac{1}{2^{2k}(2^{2(k-1)}-1)^2} \Tr \left( (2^{k-1}\hat\Omega^\dagger-I)\otimes (2^{k-1}\hat\Omega^\dagger-I) \right. \left.  \Phi_U^{(k)}((2^{k-1}\hat\Omega-I)\otimes (2^{k-1}\hat\Omega-I)) \right).
    \end{align}
    These can be written in terms of the average, $k$-th operator Renyi purity of the gate ensemble, 
    \begin{align}
        \mathcal{I}_{AA':BB'}^{(k)}&\coloneq \frac{1}{2^{2k}}\Tr((\hat\Omega^\dagger\otimes I )\, \Phi_U^{(k)}( \hat\Omega\otimes I)),\\
        \mathcal{I}_{AB':BA'}^{(k)}&\coloneq \frac{1}{2^{2k}}\Tr((\hat\Omega^\dagger\otimes I) \, \Phi_U^{(k)}( I\otimes \hat\Omega)).
    \end{align}
    In terms of the operator $k$-purities, the matrix elements are given by 
    \begin{align}
        T^{(k)}_{10,10}&=\frac{2^{2(k-1)}\mathcal{I}_{AA':BB'}^{(k)}-1}{2^{2(k-1)}-1},\\
        T^{(k)}_{10,01}&=\frac{2^{2(k-1)}\mathcal{I}_{AB':BA'}^{(k)}-1}{2^{2(k-1)}-1},\\
        T^{(k)}_{11,01}&=\frac{2^{2(k-1)}(1-\mathcal{I}_{AA':BB'}^{(k)}-\mathcal{I}_{AB':BA'}^{(k)})+1}{2^{2(k-1)}-1},\\
        T^{(k)}_{10,11}&=\frac{2^{2(k-1)}(1-\mathcal{I}_{AA':BB'}^{(k)}-\mathcal{I}_{AB':BA'}^{(k)})+1}{(2^{2(k-1)}-1)^2}.
    \end{align}

The purity lower bounds
$\mathcal{I}_{AA':BB'}^{(k)},\mathcal{I}_{AB':BA'}^{(k)}
\geq1/2^{2(k-1)}$ are not enough on their own. We also need
\begin{align}
    \mathcal{I}_{AA':BB'}^{(k)}
    +\mathcal{I}_{AB':BA'}^{(k)}
    \leq 1+\frac{1}{2^{2(k-1)}}.
\end{align}
For a fixed OLS entangler, use the Pauli coefficients $z_i$ defined
by $U=\sum_{i=0}^3z_iP_iP_i$ in \cref{sec:C_TMATs}.
The four values $|z_i|^2$ have the form
\begin{align}
    \frac{1}{4}\bigl[
    1\pm\cos(2t_x)\cos(2t_y)
     \pm\cos(2t_x)\cos(2t_z)
     \pm\cos(2t_y)\cos(2t_z)\bigr],
\end{align}
where the product of the three signs is positive.
In $\sum_i|z_i|^{2k}$, summing these four sign choices retains
only terms whose three sign exponents have the same parity.
The result is therefore a polynomial with non-negative coefficients
in $\cos^2(2t_x),\cos^2(2t_y),\cos^2(2t_z)$.
Its constant coefficient is $1/2^{2(k-1)}$, and its coefficients
sum to one. Multiplication by SWAP exchanges the two Choi cuts
and replaces these variables by
$\sin^2(2t_x),\sin^2(2t_y),\sin^2(2t_z)$.
Any nonconstant monomial plus its complementary monomial is at
most one: choose a variable appearing in it, and bound the two
monomials by that variable and its complement.
Adding with the non-negative coefficients gives the required bound.
Averaging over entanglers preserves it.
Together with the lower bounds, this proves non-negativity of the
four displayed entries. The remaining diagonal entry satisfies
\begin{align}
    T^{(k)}_{11,11}
    =1-2T^{(k)}_{10,11}
    \geq1-\frac{2}{2^{2(k-1)}-1}
    \geq\frac{1}{3},
\end{align}
for $k\geq2$; the other entries follow by symmetry and identity
decoupling. $\blacksquare$

    \item \textbf{Columns add to one:} This can be checked directly by adding the derived matrix elements, but a much more straightforward proof comes from \cref{eq:resolve}. Since 
    \begin{align}
        \sum_{i=0}^1 (\mathcal{O}^{(k)}_i)^\dagger/\Tr((\mathcal{O}^{(k)}_i)^\dagger \mathcal{O}^{(k)}_i)=\frac{\Omega^\dagger}{2},
    \end{align}
    when we sum over the rows of the transfer matrix we introduce an inverse cycle permutation on each site. This is contracted with the cyclic scalar basis elements and using \cref{cycle_normalization} completes the proof. $\blacksquare$
\end{itemize}

From the derived form of the transfer matrix, one can check that final state (dominant left eigenvector of a brickwork circuit) tends towards $ \frac{\mathcal{O}_0^{(k)}}{2^{2(k-1)}}+\frac{\mathcal{O}_1^{(k)}(2^{2(k-1)}-1)}{2^{2(k-1)}}$ which is precisely $\hat\Omega$ in accordance with the expected asymptotic behavior of thermalizing, locally scrambled systems.

Finally, now that we've proven the classicality of the transfer matrix, we give the $\kotoc$ weights associated to each operator. From the definitions, it can be checked that

\begin{align}
    \frac{1}{2}\Tr(\hat\Omega^\dagger Z^{\otimes k}\mathcal{O}^{(k)}_0)=1,\\ 
    \frac{1}{2}\Tr(\hat\Omega^\dagger  Z^{\otimes k}\mathcal{O}^{(k)}_1)=\frac{-1}{2^{2(k-1)}-1}.
\end{align}

From this we get $\kotoc$ in terms of the average density $\rho^{(k)}$ of cycle operators $\mathcal{O}_1^{(k)}$,

\begin{align}
    \kotoc=1-\frac{2^{2(k-1)}}{2^{2(k-1)}-1}\rho^{(k)}.
\end{align}

This reduces to the same weight in the formula for the $k=2$ average $\otoc$ as expected. The dynamics with this transfer matrix (in the nonzero scrambling case) implies an $\kotoc$ that goes to zero as the system thermalizes. Comparing with the late time limits in the single/many-qubit case, \cref{eq:kotoc_lims}, we see some difference. First, the single qubit $\kotoc$ tends towards a finite value $O(1/k^2)$ for small $k$, which does not match the above $\kotoc$ formula evaluated on a single site with $\rho^{(k)}=1$. However, we point out that this is an extreme, non-entangling, limit of locally-scrambled evolution that we are not interested in. The diffusion picture we develop in the main text is in the context of a large, thermalizing system, which is primarily the case we're interested in. The exact many-qubit $\kotoc$ limit decays to an exponentially small value $O(2^{-2n})$ for large systems. Our $\kotoc$ always decaying to zero in this case is consistent with this picture, even if the exact final values differ by an amount that is exponentially small in the system size.

\subsection{Examples of Transfer Matrices in higher order $\kotoc$ dynamics}\label{sec:C_TMATs}

A useful parameterization that captures the different choices of two-local, locally-scrambled ensembles, in terms of three real variables, is given by the KAK decomposition for $SU(4)$. It says that any two qubit unitary can be written in the form

\begin{align}
    U=\exp(i(t_x XX+t_yYY+t_zZZ))
\end{align}

up to local basis rotations i.e. $V_1\otimes V_2 \, U \, V_3 \otimes V_4 $ where $V_1\dots V_4\in U(2)$.

Since the transfer matrix (and moreover any entanglement measure) should not depend on the local basis rotations $V_i$, by varying $t_x,t_y,$ and $t_z$, we are able to capture the behavior of locally-scrambled two local quantum brownian ensembles.
First, observe that we can expand the unitary in the Pauli basis as follows:
\begin{align}
    U= \sum_{i=0}^3 z_i P_i P_i=z_0 II + z_1 XX+z_2 YY+z_3 ZZ,
\end{align}
where the generally complex coefficients are given by 
\begin{align}
    z_0(t_x,t_y,t_z)&=\frac{1}{2} e^{-i t_z} \left(\cos \left(t_x+t_y\right)+e^{2 i t_z} \cos \left(t_x-t_y\right)\right),\\
    z_1(t_x,t_y,t_z)&=\frac{1}{2} i e^{-i t_z} \left(\sin \left(t_x+t_y\right)+e^{2 i t_z} \sin \left(t_x-t_y\right)\right),\\
    z_2(t_x,t_y,t_z)&=-\frac{1}{2} i e^{-i t_z} \left(-\sin \left(t_x+t_y\right)+e^{2 i t_z} \sin \left(t_x-t_y\right)\right),\\
    z_3(t_x,t_y,t_z)&=\frac{1}{2} e^{-i t_z} \left(-\cos \left(t_x+t_y\right)+e^{2 i t_z} \cos \left(t_x-t_y\right)\right).
\end{align}
The $z_i=z_i(t_x,t_y,t_z)$ are essentially the Schmidt decomposition of the unitary $U$ (up to phase redefinition) in terms of the Hamiltonian parameters $t_x,t_y,t_z$. We will now give the $k$-purities in terms of the gate parameters.
\begin{align}
    \mathcal{I}_{AA':BB'}^{(k)}(t_x,t_y,t_z)=\sum_{i=0}^3|z_i(t_x,t_y,t_z)|^{2k}.
\end{align}
\begin{quote}
    \textit{Proof.} Using the definitions provided in \cref{eq:purities}, we have that
    \begin{align}
        \mathcal{I}_{AA':BB'}^{(k)}=\frac{1}{2^{2k}}\sum_{i_1,j_1\dots i_k,j_k} z_{i_1}z_{j_1}^*\dots z_{i_k}z_{j_k}^* \Tr((\hat\Omega^\dagger\otimes I ) (P_{\vec j}\otimes P_{\vec j}) ( \hat\Omega\otimes I) (P_{\vec i}\otimes P_{\vec i})), 
    \end{align}
    where we've adopted the convenient notation
    \begin{align}
        P_{\vec j }:=P_{j_1}\otimes \dots P_{j_k}
    \end{align}
    for the Pauli string operators on each of the sites. Separating the tensor factors on each site, we get
    \begin{align}
        \mathcal{I}_{AA':BB'}^{(k)}=\sum_{i_1,j_1\dots i_k,j_k} z_{i_1}z_{j_1}^*\dots z_{i_k}z_{j_k}^* (\xi_1)_{\vec i,\vec j}(\xi_2)_{\vec i,\vec j},
    \end{align}
    where
    \begin{align}
        (\xi_1)_{\vec i,\vec j}&=\frac{1}{2^k}\Tr(\hat\Omega^\dagger P_{\vec j} \hat \Omega P_{\vec i}), \\
        (\xi_2)_{\vec i,\vec j}&=\frac{1}{2^k}\Tr( P_{\vec j} P_{\vec i}).
    \end{align}
    The traces are readily evaluated using the orthonormality of the Pauli basis, and we get the desired result:
    \begin{align}
        \mathcal{I}_{AA':BB'}^{(k)}&=\sum_{i_1,j_1\dots i_k,j_k} z_{i_1}z_{j_1}^*\dots z_{i_k}z_{j_k}^* \prod_{\alpha=1}^k \delta_{i_\alpha,j_\alpha}\delta_{i_\alpha,j_{\Omega(\alpha)}},\\
        &=\sum_{i}(z_i z_i^*)^k = \sum_{i}|z_i|^{2k}. \quad\blacksquare 
    \end{align}
\end{quote}

On the other hand, we have
\begin{align}
    \mathcal{I}^{(k)}_{AB':BA'}(t_x,t_y,t_z)=\Tr (M(t_x,t_y,t_z)^k)
\end{align}
where the $4\times 4$ matrix $M$ is given by
\begin{align}\label{eq:app_mmat}
    M=\frac{1}{4}\begin{pmatrix}
        1 & a & b & c \\
        a & 1 & c & b \\
        b & c & 1 & a \\
        c & b & a & 1 
    \end{pmatrix},
\end{align}
and 
\begin{align}\label{eq:app_mmatelems}
    a(t_x,t_y,t_z)&=z_0 z_1^*+z_1z_0^*+z_2z_3^*+z_3z_2^*,\\
    b(t_x,t_y,t_z)&=z_0 z_2^*+z_2z_0^*+z_1z_3^*+z_3z_1^*,\\
    c(t_x,t_y,t_z)&=z_0 z_3^*+z_3z_0^*+z_2z_1^*+z_1z_2^*.
\end{align}

\begin{quote}
    \textit{Proof.} Following the same steps of the previous proof, we get that 
    \begin{align}
        \mathcal{I}_{AB':BA'}^{(k)}=\sum_{i_1,j_1\dots i_k,j_k} z_{i_1}z_{j_1}^*\dots z_{i_k}z_{j_k}^* |(\eta)_{\vec i,\vec j}|^2,
    \end{align}
    where
    \begin{align}
        (\eta)_{\vec i,\vec j}&=\frac{1}{2^k}\Tr(\hat\Omega^\dagger P_{\vec j} P_{\vec i})=\frac{1}{2^k}\Tr(P_{j_1}\cdot P_{i_1} \cdot \dots P_{j_k}\cdot P_{i_k}).
    \end{align}
    The factor $|\eta|^2$ is equal to $4$ if all the Paulis multiply to $I$ and 0 otherwise. Therefore, it suffices to simply keep track of the product of the Pauli strings in the symplectic representation i.e. as an element of $\mathbb{Z}_2\times \mathbb{Z}_2$. So the whole thing gives
    \begin{align}
        \mathcal{I}_{AB':BA'}^{(k)}=4^{1-k}\sum_{P_{j_1}\cdot P_{i_1}\cdot \dots P_{j_k}\cdot P_{i_k}=I} z_{i_1}z_{j_1}^*\dots z_{i_k}z_{j_k}^*,
    \end{align}
    and the sum over $i_\alpha,j_\alpha$ can be recast as a matrix product. The idea is to consider a set of gauge Pauli variables that live on the links, and then keep track of their running product after each insertion of a Pauli operator associated with the factor of $z$. Then
    \begin{align}
        &\mathcal{I}_{AB':BA'}^{(k)}=4^{1-k} \Tr\left( \left( 
        \begin{pmatrix}
            z_0^* & z_1^* & z_2^* & z_3^* \\
            z_1^* & z_0^* & z_3^* & z_2^* \\
            z_2^* & z_3^* & z_0^* & z_1^* \\
            z_3^* & z_2^* & z_1^* & z_0^* 
        \end{pmatrix} \cdot         \begin{pmatrix}
            z_0 & z_1 & z_2 & z_3 \\
            z_1 & z_0 & z_3 & z_2 \\
            z_2 & z_3 & z_0 & z_1 \\
            z_3 & z_2 & z_1 & z_0 
        \end{pmatrix} \right)^k \right)/4 \\&= \Tr\left( \left(\frac{1}{4}
        \begin{pmatrix}
        1 & z_0z_1^*+z_1z_0^*+z_2z_3^*+z_3z_2^* & z_0 z_2^*+z_2z_0^*+z_1z_3^*+z_3z_1^* & z_0 z_3^*+z_3z_0^*+z_2z_1^*+z_1z_2^* \\
        z_0z_1^*+z_1z_0^*+z_2z_3^*+z_3z_2^* & 1 & z_0 z_3^*+z_3z_0^*+z_2z_1^*+z_1z_2^* & z_0 z_2^*+z_2z_0^*+z_1z_3^*+z_3z_1^* \\
        z_0 z_2^*+z_2z_0^*+z_1z_3^*+z_3z_1^* & z_0 z_3^*+z_3z_0^*+z_2z_1^*+z_1z_2^* & 1 & z_0z_1^*+z_1z_0^*+z_2z_3^*+z_3z_2^* \\
        z_0 z_3^*+z_3z_0^*+z_2z_1^*+z_1z_2^* & z_0 z_2^*+z_2z_0^*+z_1z_3^*+z_3z_1^* & z_0z_1^*+z_1z_0^*+z_2z_3^*+z_3z_2^* & 1 
        \end{pmatrix}
         \right)^k \right),
    \end{align}
    
    where we're using that $\sum_i |z_i|^2=1$, and that the sum over gauge variables is four-fold redundant. The eigenvalues of this matrix are easily computed numerically can be used to evaluate the $k$ purity efficiently. $\blacksquare$
\end{quote}

\subsection{Effective butterfly velocity $v_B^{(k)}$ predicted by cyclic scalar method}\label{sec:B_VB}

In this section, we derive the butterfly velocity predicted from a classical particle/hole transport process, such as that described by the CS method. We assume the transfer matrix $T^{(k)}$ is thermalizing and tends towards a uniform equilibrium weight $\rho^{(k)}_\infty$ of 
\begin{equation}
    \rho^{(k)}_\infty=(2^{2(k-1)}-1)/2^{2(k-1)}
\end{equation}
For simplicity, we also assume one-dimensional system with homogeneous gates arranged in an alternating (brickwall) fashion. In this picture, we are interested in the average drift of the front. 

The average drift of the front is determined by two competing effects: a outward drift due to an expanding bulk operator; a inward draft caused by the boundary moving inward. We let $p,q$, respectively, define the probabilities of each process. Let $r$ be the rightmost occupied site of a bulk operator at time $t$, and consider the action of the transfer matrix on sites $r,r+1$. Since site $r$ is guaranteed to be occupied and site $r+1$ is guaranteed to be empty, by assumption, we have that 
\begin{equation}
 p=1-T^{(k)}_{10,10}.
 \label{eq:echo-front-p}
\end{equation}
Now we consider the same scenario as before, but consider the action of the transfer matrix on sites $r-1,r$. In this case, the probability of an inward move $q$ depends on the occupation at site $r-1$. Since we suppose that $r$ is on the butterfly cone, we take $\rho^{(k)}_\infty$ to be probability that site $r-1$ is occupied. Then, the probability of an inward move is
\begin{equation}
 q=\rho^{(k)}_\infty T^{(k)}_{10,11}+(1-\rho^{(k)}_\infty)T^{(k)}_{10,01}.
 \label{eq:echo-front-retreat}
\end{equation}
Depending on where the gate acts relative to the position of the front, there are two scenarios: a) the bond on which the gate acts is ``outward facing'' or type AB, or b) the bond on where the gate acts is ``inward facing'' or type BA. If the bond is type AB, the front advances with probability $p$ or stays where it is with probability $1-p$. If the bond is type BA, the front stays where it is with probability $1-q$ or retreats with probability $q$. The average drift predicted by the CS method is therefore
\begin{equation}
    v_{B,CS}^{(k)}=wp-(1-w)q
\end{equation}
where $w$ is the fraction of type AB bonds experienced by the front. If a bond is type AB, the next bond will be BA with probability $1-p$. Similarly, if the bond is type BA, the next bond will be AB with probability $1-q$. Assuming there's an equilibrium value for $w$, at this value the probability of an orientation flip AB$\rightarrow$BA and BA$\rightarrow$AB must match. This gives
\begin{equation}
    w(1-p)=(1-w)(1-q).
\end{equation}
Thus the mean endpoint drift in the cyclic scalar model is
\begin{equation}
 v_{B,CS}^{(k)}=\frac{p-q}{2-p-q}.
 \label{eq:echo-front-drift}
\end{equation}
In the $k=2$ $\otoc$ case where the CS method is exact, $v_{B,CS}^{(2)}=v_B$ is its butterfly velocity. It can be checked that this formula recovers the exact $v=3/5$ for random unitary circuits \cite{Nahum2018}.

\subsection{Robustness of the cyclic scalar basis}\label{sec:C_robustness}

\begin{figure}[ht]
    \centering
    \includegraphics[width=0.49\linewidth]{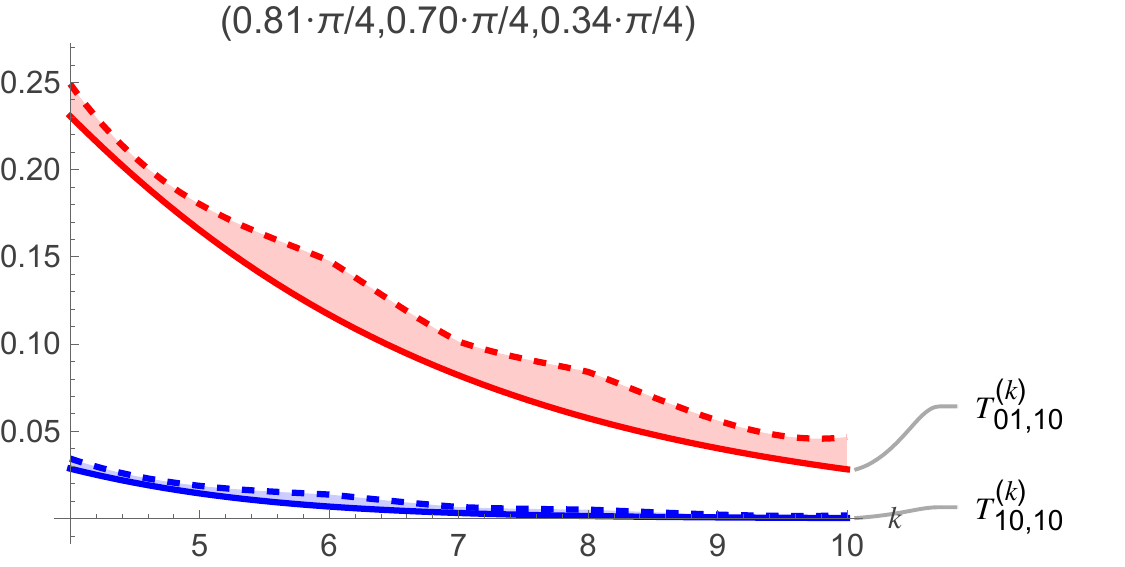}
    \includegraphics[width=0.49\linewidth]{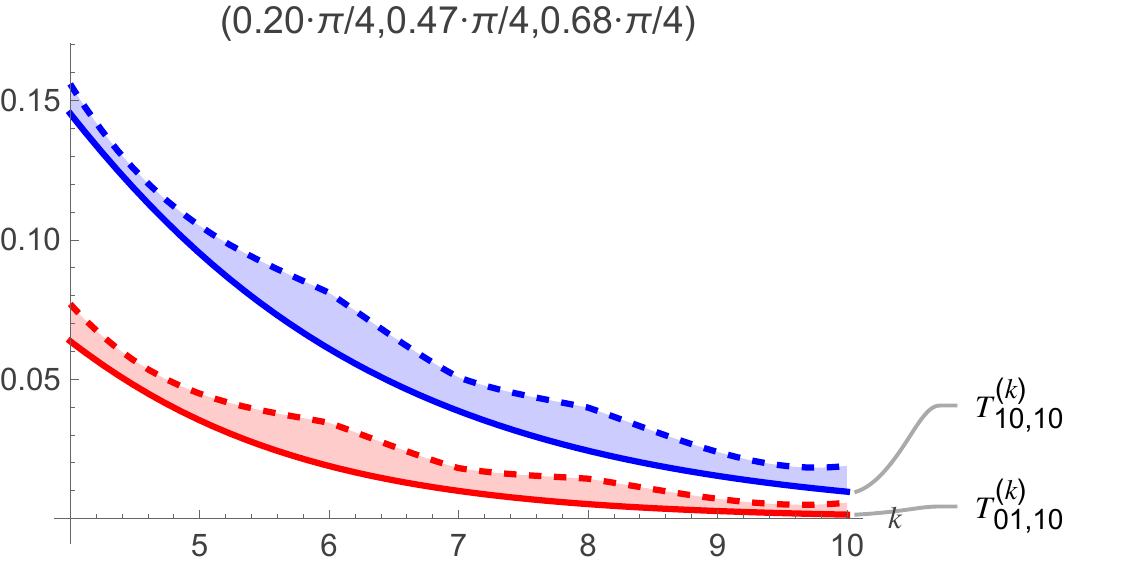}
    \caption{We plot the matrix elements that determine the transfer matrix for two different random, arbitrary choices of gate parameters as a function of $k=\sum_i k_i$. The diagonal matrix element is blue and the off-diagonal is red. The solid line represents the standard transfer matrix element using one cycle permutation. For each fixed value of $k$, there are many different partitions of $k$ for which we can define a different transfer matrix and permutation basis. We indicate the range of values for the transfer matrix by the shaded region, and we indicate the max value with the dotted line. We find that the transfer matrix elements decay as we increase $k$, consistent with our intuition in the main text. Moreover, we find that there is little variation in the actual value of the matrix elements, so the different choices of sub-basis don't impact the diffusion dynamics.}
    \label{fig:robustness}
\end{figure}

Instead of keeping track of the component that is dominant to the overall cycle permutation, it will be advantageous to instead consider the component that is dominant to an arbitrary product of cycle permutations $\Omega_{k_1}\dots\Omega_{k_m}$ of length $k_1\dots k_m$ respectively. In this spirit, we consider a modified set of operators
\begin{align}\label{eq:kvarbasis}
     \mathcal{O}^{(k_1\dots k_m)}_0=\hat{e},\quad
     \mathcal{O}^{(k_1\dots k_m)}_1=(2^{k-m}\hat\Omega_{k_1}\dots \hat\Omega_{k_m}-\hat{e})/(2^{2(k-m)}-1).
\end{align}

One might be interested in doing this for a number of different reasons. Suppose we want to evaluate the following quantity which can be thought of as a kind of ``$m$-point $\kotoc$'' defined as follows,
\begin{align}\label{eq:multi-order-kotoc}
    (k_1\dots k_m)\text{-}\otoc=(2^{-n})^m\mathbb{E}_{U\in \mathcal{U}} \prod_{c=1}^m \Tr ((U^\dagger \mathcal{O}_i U \mathcal{O}_j)^{k_c}).
\end{align}

In the replica picture, the overall boundary condition is modified from a single cycle to a product of cycles each of length $k_i$ i.e.

\begin{align}
    (k_1\dots k_m)\text{-}\otoc = 2^{-nm}\mathbb{E}_{U\in \mathcal{U}} \Tr ((U^\dagger)^{\otimes k} (\mathcal{O}_i)^{\otimes k} U^{\otimes k} (\mathcal{O}_j)^{\otimes k} \hat\Omega^\dagger_{k_1}\dots \hat\Omega^\dagger_{k_m}).
\end{align}

Another reason one might be interested in the diffusion of a modified set of permutation operators is to study the robustness of our simulations scheme against the choice of permutation. For example, it could be possible that different bulk permutations diffuse at a different rates. Focusing on just the overall cycle to characterize the $\kotoc$ could then lead to erroneous approximations. Fortunately, we show that this is not the case.

It is relatively straightforward to show that the operators in \cref{eq:kvarbasis} also obey classical diffusion. The proofs follow the same form as in the usual $\kotoc$ case. Essentially, by carefully choosing the coefficients, the basis spans an overall permutation in the right combination, allowing so that the transfer matrix columns sum to one.

Moreover, the transfer matrix is modified in a relatively straightforward way. The new transfer matrix $\tilde T^{(k_1\dots k_m)}$ becomes

\begin{align}\label{eq:multi-order-tmat}
        \tilde{T}^{(k_1\dots k_m)}_{10,10}&=\frac{2^{2(k-m)}\mathcal{I}_{AA':BB'}^{(k_1\dots k_m)}-1}{2^{2(k-m)}-1},\\
        \tilde{T}^{(k_1\dots k_m)}_{10,01}&=\frac{2^{2(k-m)}\mathcal{I}_{AB':BA'}^{(k_1\dots k_m)}-1}{2^{2(k-m)}-1},\\
        \tilde{T}^{(k_1\dots k_m)}_{11,01}&=\frac{2^{2(k-m)}(1-\mathcal{I}_{AA':BB'}^{(k_1\dots k_m)}-\mathcal{I}_{AB':BA'}^{(k_1\dots k_m)})+1}{2^{2(k-m)}-1},
\end{align}

where $k=k_1+\dots k_m$ and the modified operator entanglements $\mathcal{I}^{(k_1\dots k_m)}$ are a simple product,

\begin{align}
    \mathcal{I}_{AA':BB'}^{(k_1\dots k_m)}=\prod_{i=1}^m \mathcal{I}_{AA':BB'}^{(k_i)},
\end{align}
\begin{align}
        \mathcal{I}_{AB':BA'}^{(k_1\dots k_m)}=\prod_{i=1}^m \mathcal{I}_{AB':BA'}^{(k_i)}.
\end{align}

For the purposes of computing the multiple order $\kotocs$ defined in \cref{eq:multi-order-kotoc}, the final operator weight is similarly modified 

\begin{align}
    \frac{1}{2^m}\Tr(\hat\Omega^\dagger_{k_1}\dots \hat\Omega^\dagger_{k_m} Z^{\otimes k}\mathcal{O}^{(k_1\dots k_m)}_0)=1,\\ 
    \frac{1}{2^m}\Tr(\hat\Omega^\dagger_{k_1}\dots \hat\Omega^\dagger_{k_m}  Z^{\otimes k}\mathcal{O}^{(k_1\dots k_m)}_1)=\frac{-1}{2^{2(k-m)}-1}.
\end{align}

To get a sense of the robustness, one can see how the actual matrix elements \cref{eq:multi-order-tmat} differ for different choices of basis, \cref{eq:kvarbasis}. When $k=\sum_ik_i$ is larger, there are more options for the choice of permutation to use. Nevertheless, for each fixed value of $k$, we see a limited spread in the values of the transfer matrix elements. 

\section{Abelian Extension to the Cyclic Scalar Basis and the ECS Method}\label{sec:hyb_extension}

\subsection{Classicality of the Extended Cyclic Scalar Basis}\label{sec:ab_classicality}

To prove the stochasticity of the transfer matrix $\tilde T^{(k)}$ in \cref{eq:ab_tmat_def}, it will be convenient to introduce a slightly modified operator basis $\{\mathcal{O}^{\underline{a}}\}$. Let $\omega^{\underline{a}}$ denote the eigenvalue of a nonzero joint projector $\Pi^{\underline{a}}$ under the cycle, i.e. $\hat\Omega\Pi^{\underline{a}}=\omega^{\underline{a}}\Pi^{\underline{a}}$. Then for each non-zero projector $\Pi^{\underline{a}}$ we define
\begin{equation}\label{eq:ecs-obasis}
\mathcal{O}^{\underline{a}}\coloneq \frac{2\omega^{\underline{a}}}{d_{\underline{a}}} \Pi^{\underline{a}},
\end{equation}
where $d_{\underline{a}}=\Tr\Pi^{\underline{a}}$ is the rank of the joint projector $\Pi^{\underline{a}}$. Now, each of the following identities can be easily checked:
\begin{subequations}
\begin{align}
    \Tr ((\mathcal{O}^{\underline{a}})^\dagger \mathcal{O}^{\underline{b}})=4\delta_{\underline{a},\underline{b}}/d_{\underline{a}}. \label{eq:sub1}\\
    \hat\Omega=\frac{1}{2}\sum_{\underline{a}}d_{\underline{a}}\mathcal{O}^{\underline{a}}.\label{eq:sub2}\\
    \frac{1}{2}\Tr(\Omega^\dagger\mathcal{O}^{\underline{a}})=1.\label{eq:sub3}
\end{align}
\end{subequations}
Each of these identities follow directly from the definitions and can be checked by the reader. In terms of the $\mathcal{O}^{\underline{a}}$ basis, we have the following definition for the transfer matrix,

\begin{equation}\label{eq:ab_tmat_diff_basis}
\tilde{T}^{(k)}_{\underline{c}\underline{d},\underline{a}\underline{b}}=\frac{d_{\underline{c}}d_{\underline{d}}}{16}\int dU \Tr((\mathcal{O}_{\underline{c}}^\dagger\otimes \mathcal{O}_{\underline{d}}^\dagger) (U^{\dagger})^{\otimes k} (\mathcal{O}_{\underline{a}}\otimes \mathcal{O}_{\underline{b}}) U^{\otimes k}).
\end{equation}

By plugging in the definitions of the $\mathcal{O}^{\underline{a}}$, it can be checked that this transfer matrix is the same as the one in \cref{eq:ab_tmat_def}. Also, that transfer matrix is easily seen to be positive, so the above is as well.

Finally, we check that the columns of \cref{eq:ab_tmat_diff_basis} sum to one. 
\begin{align}
\sum_{\underline{c},\underline{d}} \tilde{T}^{(k)}_{\underline{c}\underline{d},\underline{a}\underline{b}} &= \sum_{\underline{c},\underline{d}}\frac{d_{\underline{c}}d_{\underline{d}}}{16}\int dU \Tr((\mathcal{O}_{\underline{c}}^\dagger\otimes \mathcal{O}_{\underline{d}}^\dagger) (U^{\dagger})^{\otimes k} (\mathcal{O}_{\underline{a}}\otimes \mathcal{O}_{\underline{b}}) U^{\otimes k}), \\
&= \frac{1}{4}\int dU \Tr((\Omega^\dagger\otimes \Omega^\dagger) (U^{\dagger})^{\otimes k} (\mathcal{O}_{\underline{a}}\otimes \mathcal{O}_{\underline{b}}) U^{\otimes k}), \\
&= \frac{1}{4}\Tr(\Omega^\dagger\mathcal{O}_{\underline{a}})\Tr(\Omega^\dagger\mathcal{O}_{\underline{b}}), \\
&=1,
\end{align} 
where in the first second line we used \cref{eq:sub2} and in the third line we used \cref{eq:sub3}. 

In the cycle-normalized basis $\mathcal{O}^{\underline{a}}$, we can also see how the sampling complexity explodes for the extended cyclic scalar basis. For each site outside the lightcone, we have the identity operator $I^{\otimes k}$. When expanded in the cycle normalized basis, we see that the sample $\kotoc$ receives large contributions from each $\mathcal{O}^{\underline{a}}$ with different phases attached, 
\begin{equation}\label{eq:ecs-identity}
    I^{\otimes k}=\sum_{\underline{a}}\Pi^{\underline{a}}=\sum_{\underline{a}}\frac{d_{\underline{a}}}{2\omega^{\underline{a}}}\mathcal{O}^{\underline{a}}.
\end{equation}
The $L^1$ norm of the above coefficients characterize the sampling complexity, and we see it is 
\begin{equation}\label{eq:sampling_error}
\sum_{\underline{a}}|\frac{d_{\underline{a}}}{2\omega^{\underline{a}}}|=\frac{1}{2}\sum_{\underline{a}}|d_{\underline{a}}|=2^{k-1}.
\end{equation}
Since there are already $O(n)$ points outside the lightcone at short times, the sampling complexity diverges like $O(2^{kn}),$ making a naive Monte Carlo approach unfeasible.

\section{The ECS Method on the Lightcone Edge}\label{app:ecs-lightcone}

\subsection{Cycle-Charge Conservation and Single-Path Reduction}\label{sec:E_path}

In \cref{sec:higher_point_otocs}, we argued that for $k=4$ the extended cyclic scalar (ECS) method gives the exact locally-scrambled average whenever the gates connecting the source to the probe form no loops, and in particular along the lightcone edge. To see this explicitly, note that on a single site, conjugation by the replica cycle $\hat\Omega$ defines an order-$k$ symmetry $X \mapsto \hat\Omega^\dagger X \hat\Omega$ of the twirl-invariant operator space $\mathcal{B}_2^{(k)}$. This decomposes $\mathcal{B}_2^{(k)}$ into discrete cycle-charge sectors labeled by $q \in \{0,1,\dots,k-1\}$,
\begin{align}
    \mathcal{B}_{2,q}^{(k)} \coloneq \left\{ X \in \mathcal{B}_2^{(k)} \;:\; \hat\Omega^\dagger X \hat\Omega = e^{2\pi i q/k} X \right\}.
\end{align}
For any two-qubit gate $U$, the replicated action $(U^\dagger)^{\otimes k}(\cdot)U^{\otimes k}$ commutes with $\hat\Omega \otimes \hat\Omega$. Averaging over a locally-scrambled gate ensemble preserves this symmetry, so the two-site transfer operator $T^{(k)}$ conserves the total cycle charge $q_1 + q_2 \pmod{k}$ across its two legs. Meanwhile, all of the single-site boundary operators entering the $\kotoc$ carry zero charge ($q=0$): this is true for the identity $I^{\otimes k}$ outside the lightcone, the twirled source $\Phi^{(k)}(Z^{\otimes k})$ at site $x$, the bulk readout $\hat\Omega$, and the probe readout $\hat\Omega\Phi^{(k)}(Z^{\otimes k})$ at site $y$.

Consider now the causal diamond connecting $x$ to $y$, i.e. the subgraph of gates lying in the overlap of the forward lightcone of $x$ and the backward lightcone of $y$. Because total charge mod $k$ is conserved at each gate and all external legs are neutral, the charges on internal legs form a conserved $\mathbb{Z}_k$ current with zero boundary flux. If this causal subgraph contains no loops, cutting any internal leg separates the graph into two disconnected components, so charge conservation forces the charge on every internal leg to vanish. Opposite nonzero charges $\pm q$ can only split at one gate and recombine at a later gate if two paths meet again to form a closed loop, as depicted in \cref{fig:edge-learning}(b). Whenever the causal diamond is loop-free, the exact evolution remains inside the neutral sector $\mathcal{B}_{2,0}^{(k)}$ on every site. Comparing dimensions in \cref{tab:abdim,tab:symmdim_app}, for $k=4$ the neutral sector has dimension $6$, matching $\dim \mathcal{A}_{\mathrm{ab}}^{(4)}=6$. Hence $\mathcal{A}_{\mathrm{ab}}^{(4)} = \mathcal{B}_{2,0}^{(4)}$, and projecting onto the ECS algebra is exact on any loop-free causal graph. When $k=6$, the neutral sector has dimension $28$ while $\dim \mathcal{A}_{\mathrm{ab}}^{(6)}=16$, so neutral operators outside $\mathcal{A}_{\mathrm{ab}}^{(6)}$ can already appear without loops. $\blacksquare$

The simplest loop-free case is when the causal diamond reduces to a single chain of gates $g_1, g_2, \dots, g_m$, as happens for the two outermost sites on either side of the lightcone in a one-dimensional brickwall circuit [\cref{fig:edge-learning}(a)]. Along a single path, each gate $g_i$ receives the evolved operator on one qubit and $I^{\otimes k}$ on the other, while the outgoing leg that leaves the path never encounters another gate in the causal diamond and is contracted directly with the cycle readout. Introducing the linear functionals
\begin{align}
    \ell(X) \coloneq \frac{1}{2}\Tr\bigl(\hat\Omega^\dagger X\bigr), \qquad
    \ell_Z(X) \coloneq \frac{1}{2}\Tr\bigl(\hat\Omega^\dagger Z^{\otimes k} X\bigr),
\end{align}
the exact locally-scrambled $\kotoc$ at site $y$ reduces for any even $k$ to a composition of single-site maps,
\begin{equation}\label{eq:lc-path}
    \kotoc = \ell_Z\bigl(M_m \cdots M_2 M_1 \Phi^{(k)}(Z^{\otimes k})\bigr),
\end{equation}
where each factor $M_i \in \{E_{g_i}^{\times}, E_{g_i}^{=}\}$ is one of the two reduced channel maps of the gate $g_i$,
\begin{align}\label{eq:lc-maps}
    E^{\times}_{g}(X) &\coloneq (\ell \otimes \mathrm{id})\,T^{(k)}\bigl(X \otimes I^{\otimes k}\bigr),\nonumber\\
    E^{=}_{g}(X) &\coloneq (\mathrm{id} \otimes \ell)\,T^{(k)}\bigl(X \otimes I^{\otimes k}\bigr).
\end{align}
Here the first tensor factor denotes the qubit on which the tracked operator enters $g_i$: $E_g^{\times}$ describes a crossing step in which the path exits on the other qubit, while $E_g^{=}$ describes a stay step in which it exits on the same qubit. For an OLS entangler $U=\exp[i(t_x XX + t_y YY + t_z ZZ)]$, both maps depend on the gate parameters only through $c_\alpha = \cos^2(2t_\alpha)$ ($\alpha\in\{x,y,z\}$). Multiplying $U$ by $\mathrm{SWAP}$ swaps the two output legs, so $E_g^{=}$ is obtained from $E_g^{\times}$ by sending $c_\alpha \to 1 - c_\alpha$. When $k=4$, both $E_g^{\times}$ and $E_g^{=}$ leave invariant the four-dimensional subspace of $\mathcal{A}_{\mathrm{ab}}^{(4)}$ spanned by $I^{\otimes 4}$, $\hat\Omega^\dagger$, $\Phi^{(4)}(Z^{\otimes 4})$, and $\Phi^{(4)}(Z^{\otimes 4})\hat\Omega$, giving the reduction from $6\times 6$ to $4\times 4$ transfer matrices used in \cref{sec:applications}.

\subsection{Single-Gate Correlators and Extraction of Gate Invariants}\label{sec:E_invariants}

Let $e_1, e_2, e_3$ be the elementary symmetric polynomials of $(c_x, c_y, c_z)$,
\begin{align}
    e_1 = c_x + c_y + c_z, \qquad
    e_2 = c_x c_y + c_y c_z + c_z c_x, \qquad
    e_3 = c_x c_y c_z.
\end{align}
For $k=2$, the twirled source $\Phi = \Phi^{(2)}(Z^{\otimes 2})$ is the operator $\mathcal{O}_1$ of \cref{eq:2basis}, and the maps $E_g^{\times}, E_g^{=}$ preserve $I^{\otimes 2}$ while acting on $\Phi$ as
\begin{align}
    E_g^{\times}(\Phi) = (1-p)\,I^{\otimes 2} + p\,\Phi, \qquad
    E_g^{=}(\Phi) = (1-\tilde p)\,I^{\otimes 2} + \tilde p\,\Phi,
\end{align}
where the crossing and stay weights are related to the two $k=2$ invariants $\mathcal{I}_1, \mathcal{I}_2$ of \cref{sec:applications} via
\begin{equation}\label{eq:lc-p}
    p = 1 - \mathcal{I}_1 = 1 - \frac{e_2}{3}, \qquad
    \tilde p = 1 - \mathcal{I}_2 = \frac{2e_1 - e_2}{3}.
\end{equation}
After $s$ layers of a homogeneous one-dimensional brickwall circuit, each of the four lightcone-edge sites is connected to the source by a single path containing $j$ stays and $s-j$ crossings, with $j=0,1$ on the side favored by the first gate acting on the source and $j=1,2$ on the opposite side. Evaluating \cref{eq:lc-path} using $\ell_Z(I^{\otimes 2})=1$ and $\ell_Z(\Phi)=-1/3$ [\cref{eqn:2weights}] gives
\begin{equation}\label{eq:lc-k2}
    1 - \otoc = \frac{4}{3}\,\tilde p^{\,j}\,p^{\,s-j},
\end{equation}
recovering the $j=0,1$ expressions obtained in Ref.~\cite{PhysRevResearch.4.013228}.

To see how the $4$-$\otoc$ supplies the third invariant of a general two-qubit gate, consider a single locally-scrambled gate $U$ with source and probe placed on opposite qubits. Using cyclicity of the trace, the single-qubit Haar averages over the source and probe reduce to an average over two independent unit vectors $\hat n, \hat m$ on the Bloch sphere,
\begin{align}
    \kotoc^{\times} = \frac{1}{4}\,\mathbb{E}_{\hat n,\hat m} \Tr\left[ \bigl(U^\dagger (I \otimes \hat n\cdot\vec P)\,U\,(\hat m\cdot\vec P \otimes I)\bigr)^k \right],
\end{align}
which involves only the second and fourth moments on the sphere for $k=2,4$. Evaluating these averages in terms of $(e_1,e_2,e_3)$ gives
\begin{align}
    \otoc^{\times} &= -\frac{1}{3} + \frac{4}{9}\,e_2, \label{eq:lc-one2}\\
    4\textrm{-}\otoc^{\times} &= -\frac{1}{15} + \frac{16}{9}\,e_2 - \frac{512}{225}\,e_1 e_2 + \frac{64}{25}\,e_2^2 + \frac{256}{75}\,(1-e_1)\,e_3. \label{eq:lc-one4}
\end{align}
Placing the probe on the same qubit as the source sends $c_\alpha \to 1 - c_\alpha$, which gives $\otoc^{=}$ and $4\textrm{-}\otoc^{=}$ through the replacement
\begin{align}
    (e_1, e_2, e_3) \longrightarrow (3 - e_1,\; 3 - 2e_1 + e_2,\; 1 - e_1 + e_2 - e_3).
\end{align}
From these two probe locations, $\otoc^{\times}$ and $\otoc^{=}$ fix $e_2$ and $2e_1 - e_2$, and hence $(e_1, e_2)$ (or equivalently $\mathcal{I}_1$ and $\mathcal{I}_2$), but carry no dependence on $e_3$. Adding $4\textrm{-}\otoc^{\times}$ and $4\textrm{-}\otoc^{=}$ brings in a linear dependence on $e_3$ with slopes proportional to $1-e_1$ and $e_1-2$, which cannot vanish at the same time. Together, $(e_1,e_2,e_3)$ fix the unordered set $\{\cos^2(2t_x), \cos^2(2t_y), \cos^2(2t_z)\}$ as the roots of $t^3 - e_1 t^2 + e_2 t - e_3 = 0$, determining the gate up to local scramblers and mirror reflection $t_\alpha \to -t_\alpha$. Inverting $\{c_\alpha\}$ for the angles $\{t_\alpha\}$ becomes ill-conditioned only when two of the $c_\alpha$ nearly coincide or when one of them sits near $0$ or $1$. Along the lightcone edge of a deeper circuit, each additional brickwall layer appends one new gate to the product in \cref{eq:lc-path}, so the gates along an inhomogeneous boundary can be learned one layer after another.

\subsection{Signal Attenuation and Regimes of Gate Learning}\label{sec:E_regimes}

When the echo starts at the first layer of the circuit, the signal reaching the lightcone edge after $s$ layers is controlled by the crossing probability $p$. Combining \cref{eq:otoc-kotoc-bound} with \cref{eq:lc-k2} on the $j=0$ outermost site gives
\begin{align}
    1 - 4\textrm{-}\otoc \leq 4(1 - \otoc) = \frac{16}{3}\,p^s.
\end{align}
Whenever $p < 1$ (as for the Ising gate of \cref{fig:vbtest}, where $p = 1/3$), the edge signal decays exponentially with depth, so resolving a gate deep along the boundary from a fixed-origin echo requires an exponentially growing number of shots. Dual-unitary gates have $p = 1$ and avoid this decay: their outermost ($j=0$) site sits at $-1/(k^2-1)$ for every member of the family, while the neighboring ($j=1$) site retains the depth-independent value $\otoc = 1 - \frac{8}{9}\cos^2(2t_z)$.

More generally, because gates outside the causal diamond cancel out of the trace, the sample cost of learning a gate does not depend on the total system size $n$, but rather on which layers the echo probes. If the echo can be run across the single layer containing the target gate, \cref{eq:lc-one2,eq:lc-one4} apply directly with $O(1)$ signal: assuming $\pm 1$ Pauli readouts with independent single-qubit scramblers drawn in each shot (so $N_{\text{shots}}$ repetitions have standard error at most $1/\sqrt{N_{\text{shots}}}$), a few $10^4$ shots per observable suffice to estimate the invariants to $10^{-2}$ precision. If instead the echo must begin $s$ layers earlier, the $p^s$ attenuation on the lightcone edge makes isolated-layer echoes preferable whenever the third invariant from the $4$-$\otoc$ is needed. For the $2$-$\otoc$, on the other hand, our classical simulator is exact on every bulk probe, and probes near the qubits of the target gate retain a much larger sensitivity that falls off only as a modest power law in $s$ on one-dimensional chains (and does not decay for dual-unitary gates). Finally, when the unknown parameter is shared by every gate, as in a translation-invariant circuit, its effect accumulates across layers so that the sensitivity of the bulk $2$-$\otoc$ profile grows with depth, saturating in the dual-unitary case. In these multi-layer settings, our sampling and ECS algorithms supply the classical forward model needed both to fit shared parameters and to check experimental echo profiles against a classical prediction. Moreover, for translation-invariant parameters and dual-unitary circuits, our forward model learns directly from deep many-body echoes without isolating individual layers, which is closer to the spirit of Hamiltonian learning proposals.

\section{Dual-Unitary Gates on the Lightcone Edge}\label{app:dual-unitary-appendix}

\subsection{Space-Time Duality and Single-Path Channel Maps}\label{sec:F_channels}

For dual-unitary circuits, space-time duality makes the lightcone edge analytically solvable at every even replica order $k$. Let $U \in U(d^2)$ be a two-qudit gate with space-time reshuffled matrix $\tilde{U}$ defined by $\bra{b,d}\tilde{U}\ket{a,c} \coloneq U_{ab,cd}$~\cite{yx73-dk86}. Under the Choi-Jamio\l{}kowski correspondence, the reduced Choi state of $U$ across the $AA':BB'$ cut has the same nonzero eigenvalues as $\tilde{U}\tilde{U}^\dagger / d^2$, so the operator $k$-purity in \cref{eq:purities} takes the form
\begin{equation}\label{eq:lc-du-purity}
    \mathcal{I}_{AA':BB'}^{(k)}(U) = \Tr\left[\left(\frac{\tilde{U}\tilde{U}^\dagger}{d^2}\right)^{\!k}\right] \geq \frac{1}{d^{2(k-1)}}.
\end{equation}
Because $\tilde{U}\tilde{U}^\dagger / d^2$ is positive semidefinite of trace one and rank at most $d^2$, this lower bound is saturated if and only if $\tilde{U}\tilde{U}^\dagger = I_{d^2}$, i.e. $U$ is dual-unitary. Equivalently, $U$ is dual-unitary if and only if $T^{(k)}_{10,10}=0$ in \cref{sec:C_Classicality} (giving $v_{B,\text{CS}}^{(k)}=1$ in \cref{eq:echo-front-drift}) for every even $k$.

Specializing to two qubits ($d=2$), every dual-unitary gate ($t_x = t_y = \pi/4$) can be written up to single-qubit unitaries and a global phase as
\begin{align}
    G = e^{i\pi/4}\,\mathrm{SWAP}\,e^{i\varphi ZZ}, \qquad \varphi = t_z - \frac{\pi}{4},
\end{align}
which depends on a single local-scrambling invariant $c \coloneq \cos^2(2t_z) = \sin^2(2\varphi)$~\cite{yx73-dk86}. We now evaluate the single-path maps $E_g^{\times}$ and $E_g^{=}$ of \cref{eq:lc-maps} for this family at arbitrary even $k$.

First, $E_g^{\times}(X) = X$ holds for all twirl-invariant $X \in \mathcal{B}_2^{(k)}$ if and only if $g$ is dual-unitary. Expanding the outgoing first qubit in the computational basis $\{\ket{a} : a \in \{0,1\}^k\}$ gives
\begin{align}
    (G^\dagger)^{\otimes k}(X \otimes I^{\otimes k})G^{\otimes k} = \sum_{a \in \{0,1\}^k} \ketbra{a}{a} \otimes R_a^\dagger X R_a, \qquad
    R_a \coloneq \bigotimes_{r=0}^{k-1} e^{i\varphi (-1)^{a_r} Z}.
\end{align}
Applying $\ell(\ketbra{a}{a}) = \frac{1}{2}\mel{a}{\hat\Omega^\dagger}{a}$ to the first qubit keeps only the two bitstrings invariant under cyclic shift, $a = 0^k$ and $a = 1^k$, each with weight $1/2$. For both terms, $R_a = (e^{\pm i\varphi Z})^{\otimes k}$ is a collective $SU(2)$ rotation that commutes with every $X \in \mathcal{B}_2^{(k)}$, giving $E_g^{\times}(X) = X$. Conversely, acting with $E_g^{\times}$ on $\frac{1}{3}(\vec P_1 \cdot \vec P_2)\otimes I^{\otimes(k-2)} \in \mathcal{B}_2^{(k)}$ reduces to the $k=2$ crossing map of \cref{eq:lc-p}, so $E_g^{\times} = \mathrm{id}$ implies $p = 1 - e_2/3 = 1$, which requires dual unitarity.

Next, to compute the stay map $E_g^{=}$, define the staggered replica magnetization
\begin{align}
    N_z \coloneq \frac{1}{2}\sum_{r=0}^{k-1} (-1)^r Z_r,
\end{align}
whose eigenvalues are integers, together with the Chebyshev integral
\begin{align}
    G_c(q) \coloneq \int_0^1 dx\, T_q\bigl(1 - 2c(1 - x^2)\bigr),
\end{align}
where $T_q(\cos\theta) = \cos(q\theta)$. Substituting $\Phi^{(k)}(Z^{\otimes k}) = \mathbb{E}_{\hat n}[(\hat n\cdot\vec P)^{\otimes k}]$ into $(\mathrm{id}\otimes \ell)[(G^\dagger)^{\otimes k}(\Phi^{(k)}(Z^{\otimes k})\otimes I^{\otimes k})G^{\otimes k}]$ assigns to each $\ketbra{a}{a}$ on the first qubit the trace $\frac{1}{2}\mathbb{E}_{\hat n}\Tr(N_{z_{k-1}}\cdots N_{z_0})$ of reflections $N_\pm = e^{\mp i\varphi Z}(\hat n\cdot\vec P)e^{\pm i\varphi Z}$ indexed by $z_r = (-1)^{a_r}$. Grouping adjacent replicas as $N_{z_{2s+1}}N_{z_{2s}} = Q^{(z_{2s+1}-z_{2s})/2}$ reduces this product to $Q^{-N_z(a)}$, where $Q = N_+ N_-$ is a rotation with $\frac{1}{2}\Tr Q = 1 - 2c(1 - n_z^2)$. Integrating uniformly over $n_z \in [-1,1]$, and applying the same argument to the adjoint action on $\ell_Z$, gives for every $X \in \mathcal{B}_2^{(k)}$
\begin{equation}\label{eq:lc-du-stay}
    E_g^{=}\bigl(\Phi^{(k)}(Z^{\otimes k})\bigr) = \Phi^{(k)}\bigl(G_c(|N_z|)\bigr), \qquad
    \ell_Z\bigl(E_g^{=}(X)\bigr) = \frac{1}{2}\Tr\bigl(\hat\Omega^\dagger\,G_c(|N_z|)\,X\bigr).
\end{equation}

\subsection{Closed-Form Edge $\kotocs$ and Implications for Gate Learning}\label{sec:F_exact_learning}

Inserting $E_g^{\times} = \mathrm{id}$ and \cref{eq:lc-du-stay} into \cref{eq:lc-path} yields the exact $\kotoc$ on all four lightcone-edge sites of a one-dimensional dual-unitary brickwall circuit at any depth and any even $k$:
\begin{equation}\label{eq:lc-du}
    \kotoc = \sum_{p=0}^{k/2} a_{k,p}\, b_p^{\,j+1}\, c^{\,jp}, \qquad
    a_{k,p} = \frac{(-4)^p\,\tfrac{k}{2}\,\bigl(\tfrac{k}{2}+p-1\bigr)!}{\bigl(\tfrac{k}{2}-p\bigr)!\,(2p)!}, \qquad
    b_p = \frac{4^p\,(p!)^2}{(2p+1)!},
\end{equation}
with $a_{k,0}=1$ and $j \in \{0,1,1,2\}$ counting the stays along the path as in \cref{eq:lc-k2} (when the gates vary along the path, $c^{jp}$ is replaced by $\prod_{g\in\text{stays}} c_g^p$). For $j=0$, \cref{eq:lc-du} reduces to the single-qubit limit $-1/(k^2-1)$ of \cref{eq:kotoc_lims}, while for $j=1$ it gives $1 - \frac{8}{9}c$ at $k=2$ and $1 - \frac{32}{9}c + \frac{512}{225}c^2$ at $k=4$, matching the same-site expressions from \cref{eq:lc-one2,eq:lc-one4}.

We can now see directly why the ECS method is exact for all even $k$ on the three edge sites with $j \leq 1$. Since $E_g^{\times} = \mathrm{id}$, any crossing step commutes with projection onto $\mathcal{A}_{\mathrm{ab}}^{(k)}$. Moreover, the source $\Phi^{(k)}(Z^{\otimes k})$ lies in $\mathcal{A}_{\mathrm{ab}}^{(k)}$, and both $\ell$ and $\ell_Z$ are Hilbert-Schmidt inner products with elements of $\mathcal{A}_{\mathrm{ab}}^{(k)}$, namely $\frac{1}{2}\hat\Omega$ and $\frac{1}{2}\hat\Omega\Phi^{(k)}(Z^{\otimes k})$. Whenever a path has zero or one stay ($j \leq 1$), no ECS projection appears between two stays, so restricting intermediate legs to $\mathcal{A}_{\mathrm{ab}}^{(k)}$ is exact at every even $k$. On the fourth edge site ($j=2$), an ECS projection sits between the two stays: this remains exact for $k \leq 4$, while for $k \geq 6$ the state $\Phi^{(k)}(G_c(|N_z|))$ extends outside $\mathcal{A}_{\mathrm{ab}}^{(k)}$ because $|N_z|$ depends on the separate spin magnitudes of the even and odd replicas.

\cref{eq:lc-du} has several immediate consequences for learning dual-unitary gates from edge echoes. First, at every even order $k$, all four edge correlators depend on the gates only through $c_g = \cos^2(2t_{z,g})$, so higher-order echoes on the lightcone edge reveal no extra gate parameter beyond what the averaged $2$-$\otoc$ already determines monotonically on $c_g \in [0,1]$. Second, because crossings act trivially ($p=1$), the edge signal does not decay with depth: in an inhomogeneous dual-unitary circuit of depth $s$, the two single-stay ($j=1$) sites isolate $c_{\text{first}}$ and $c_{\text{last}}$ independently of all $s-1$ intermediate gates, while the zero-stay ($j=0$) site remains fixed at $-1/(k^2-1)$ and provides a parameter-free check on overall experimental damping. Third, although $\kotoc$ becomes non-monotonic in $c$ at intermediate couplings for $k \geq 4$, near the weakly scrambling $\mathrm{SWAP}$ limit ($c \ll 1$, as in the regime probed by Ref.~\cite{Google2025OTOCs}), expanding \cref{eq:lc-du} at $j=1$ gives
\begin{align}
    \kotoc = 1 - \frac{2k^2}{9}\,c + O(c^2),
\end{align}
enhancing the slope $|\partial(\kotoc)/\partial c|$ by a factor of $(k/2)^2$ on the $j=1$ sites where the unmodified ECS model is exact for all even $k$.

\subsection{Bipartite Spin Completion for the Two-Stay Edge Site}\label{sec:F_bipartite}

The remaining $j=2$ edge site can also be made exact at all even $k$ by a natural refinement of the local abelian algebra. Partition the $k$ replicas into the $k/2$ even ($A$) and $k/2$ odd ($B$) contours with total $SU(2)$ spins $\vec S_A$ and $\vec S_B$, so that $N_z = S_{A,z} - S_{B,z}$. The operator $\Phi^{(k)}(G_c(|N_z|))$ is invariant under collective $SU(2)$ rotations, separate permutations within $A$ and $B$, and the cycle $\hat\Omega$ (which swaps $A \leftrightarrow B$). Because coupling two $SU(2)$ spins $j_A \otimes j_B$ is multiplicity-free, adjoining the symmetric sublattice Casimirs $\vec S_A^2 + \vec S_B^2$ and $\vec S_A^2 \vec S_B^2$ to $\mathcal{A}_{\mathrm{ab}}^{(k)}$ (for $k \leq 8$, adjoining $\Phi^{(k)}(N_z^2) = \frac{2}{3}(\vec S_A^2 + \vec S_B^2) - \frac{1}{3}\vec S_{\text{tot}}^2$ alone already suffices) generates a commutative unital ${}^*$-algebra $\mathcal{A}_{\mathrm{bip}}^{(k)}$ of dimension $O(k^4)$, which agrees with CS at $k=2$ and with $\mathcal{A}_{\mathrm{ab}}^{(4)}$ at $k=4$. By the same projector normalization as in \cref{sec:ab_classicality}, its transfer matrix is real, non-negative, and column-stochastic for any two-qubit gate [\cref{eq:ab_tmat_diff_basis}], and because $\Phi^{(k)}(G_c(|N_z|)) \in \mathcal{A}_{\mathrm{bip}}^{(k)}$ for all $c$, it reproduces \cref{eq:lc-du} on all four lightcone-edge sites for every even $k$ and any depth.

\section{The ECS Network in Two Dimensions and on General Graphs}\label{app:ecs-geometry}

\subsection{Boundary Sign Structure and Tensor-Network Basis Choice}\label{sec:G_structure}

Because the ECS transfer matrix $\tilde T^{(k)}$ in \cref{eq:ab_tmat_def} is defined locally on each two-qubit gate, the construction carries over directly to any interaction graph and spatial dimension, with one gate tensor $\tilde T^{(k)}$ per gate and one boundary vector per site. In the normalized projector basis $\{\Pi^{\underline{a}}/d_{\underline{a}}\}$ of \cref{sec:ab_classicality}, $\tilde T^{(k)}$ is non-negative and column-stochastic for every $k$ and every gate, and conserves the product of cycle eigenvalues, i.e. $\tilde T^{(k)}_{\underline{c}\underline{d},\underline{a}\underline{b}} = 0$ unless $\omega^{\underline{c}}\omega^{\underline{d}} = \omega^{\underline{a}}\omega^{\underline{b}}$. In this basis, the initial identity on each qubit has positive components $d_{\underline{a}}$, while all phases sit in the final readout $\ell(\Pi^{\underline{a}}/d_{\underline{a}}) = (\omega^{\underline{a}})^*/2$ (conversely, in the basis $\{\mathcal{O}^{\underline{a}}\}$ of \cref{eq:ecs-obasis}, the readout is uniform and the phases appear in the identity, \cref{eq:ecs-identity}).

For $k=4$ on a causal diamond of $n$ qubits, pulling out the per-site $L^1$ factor $2^{k-1}=8$ from \cref{eq:sampling_error} and using conservation of the global cycle eigenphase expresses the ECS $4$-$\otoc$ as
\begin{equation}\label{eq:geom-twisted}
    4\textrm{-}\otoc = 8^n\,\mathbb{E}\!\left[\,s_{\underline{a}_x}\,s_{\underline{b}_y}\prod_{i=1}^{n}(\omega^{\underline{a}_i})^*\,\right], \qquad
    s_{\underline{a}} = \frac{(-1)^{j_{\underline{a}}}}{2j_{\underline{a}}+1},
\end{equation}
where the expectation is over a Markov chain on the six sectors $\underline{a}=(j_{\underline{a}},l_{\underline{a}})$ of each qubit initialized from the product measure $d_{\underline{a}}/16$, with $\underline{a}_i$ the initial sector on site $i$, $\underline{b}_y$ the final sector at the probe, and $s_{\underline{a}}$ the eigenvalue of $\Phi^{(4)}(Z^{\otimes 4})$ on spin $j_{\underline{a}}$. The $4$-$\otoc$ is therefore the average of a conserved $\mathbb{Z}_4$ phase rescaled by $8^n$, giving naive Markov-chain sampling an exponential variance overhead in $n$ regardless of the gate or graph. Switching to a local operator basis that includes $I^{\otimes 4}$ explicitly as a basis vector removes the $8^n$ factor on untouched sites and replaces it by a modest exponential growth with the number of gates inside the diamond, making sampling viable on small causal cones of a few dozen gates. Even so, none of the local bases or overcomplete frames we tested eliminates the exponential growth at large depth, unlike the $k=2$ and CS networks where non-negative unit-norm weights allow $O(1/\varepsilon^2)$ sampling on arbitrary graphs.

For larger circuits, we instead contract the ECS network with tensor networks. Recent works have shown that random tensor networks whose entries have a positive bias are easier to contract than generic ones~\cite{chen-schuch-sign-tn-contraction,Jiang2025PositiveTN}. Our network has a somewhat different structure: the bulk gate tensors $\tilde T^{(k)}$ are strictly non-negative and all signs and phases sit in the single-site boundary vectors (the additive-error sampling bounds of Ref.~\cite{Jiang2025PositiveTN} apply at unit scale to the $k=2$ and CS networks, but still carry an $O(8^n)$ scale on the ECS network). Whether contracting the ECS network via TEBD in one dimension or via snake-MPS and simple-update PEPS in two dimensions, it is important to perform bond truncation in a local basis where $I^{\otimes k}$ is a basis vector and the cycle readout $\hat\Omega$ is its dual. In that representation, qubits outside the lightcone remain in an exact product state and bond dimension is allocated only to correlations inside the lightcone; truncating directly in the stochastic projector basis $\Pi^{\underline{a}}/d_{\underline{a}}$ mixes $I^{\otimes k}$ across all six sectors and degrades accuracy even at large bond dimension.

\subsection{Loop-Free Regime and Finite-Depth Accuracy Across Geometries}\label{sec:G_accuracy}

By \cref{app:ecs-lightcone}, the $k=4$ ECS network is exact whenever the causal diamond contains no loops. On a general graph, no loop can form during the first round in which each bond is applied at most once ($2D$ layers on a $D$-dimensional hypercubic lattice, three layers on honeycomb, heavy-hex, and $3$-regular graphs, and about $\frac{1}{2}\log_2 n$ layers for random pairings of $n$ qubits), and single-path probes remain exact at any depth.

Beyond the loop-free depth, we benchmarked the $k=4$ ECS method against exact contraction of the full $14$-dimensional twirl-invariant replica network on six graph families and five representative gates ($\mathrm{CZ}$, the Ising gate of \cref{fig:vbtest}, $\mathrm{iSWAP}$, an $\mathrm{fSim}$ gate, and a generic two-qubit gate). \cref{tab:geom-scan} lists the largest pointwise error over all probes in the lightcone and all five gates as a function of depth measured in rounds (one application of each bond). In units of rounds, the error grows similarly across all six geometries and remains much smaller than in the two-state CS approximation on the same probes. On two-dimensional square lattices of up to $6\times 6$ qubits, we also checked that exact causal-diamond contraction, snake-ordered MPS, and simple-update PEPS agree closely with one another at modest bond dimensions, running in minutes on a single workstation and tracking the exact $14$-state average well past the loop-free depth.

\begin{table}[htbp]
\centering
\caption{Largest pointwise error of the $k=4$ ECS $4$-$\otoc$ over all lightcone probes and five two-qubit gates relative to the exact locally-scrambled average, after the indicated number of rounds (one application of every bond). Where a round has three layers, the $1.5$-round column is evaluated after five layers; dashes indicate depths where the exact $14$-state reference was not computed.}\label{tab:geom-scan}
\begin{tabular}{lccccc}
\hline\hline
 & exact & \multicolumn{4}{c}{error after rounds}\\
lattice & through & \ 1.5\  & \ 2\  & \ 3\  & \ 4\ \\
\hline
chain & 2 layers & 0.05 & 0.06 & 0.12 & 0.16\\
honeycomb & 3 layers & 0.05 & 0.06 & 0.16 & --\\
heavy-hex & 3 layers & 0.05 & 0.07 & 0.14 & 0.19\\
square & 4 layers & 0.05 & 0.07 & -- & --\\
cubic & 6 layers & 0.06 & -- & -- & --\\
random 3-regular & 3 layers & 0.05 & 0.06 & 0.14 & --\\
\hline\hline
\end{tabular}
\end{table}

\subsection{Late-Time Behavior and Spectral-Bound Clamping at Large Depth}\label{sec:G_latedepth}

At larger depths, two general facts constrain the $4$-$\otoc$ on any graph. First, from \cref{eq:hyb_moment_bound}, the exact locally-scrambled averages satisfy
\begin{equation}\label{eq:geom-envelope}
    2(\otoc)^2 - 1 \leq 4\textrm{-}\otoc \leq 1,
\end{equation}
where the $2$-$\otoc$ in the lower bound is given efficiently by our exact sampling algorithm (an estimation error $\varepsilon$ in the $2$-$\otoc$ shifts the lower bound by at most $O(\varepsilon)$). Replacing any ECS estimate that falls outside the interval in \cref{eq:geom-envelope} by the nearest endpoint cannot increase its pointwise error relative to the exact average, and bounds the error near the edge of the lightcone by $O(1-\otoc)$. Second, for entangling gates on a connected $n$-qubit graph, both the exact $4$-$\otoc$ and the ECS approximation relax deep inside the lightcone to $O(4^{-n})$ [\cref{eq:kotoc_lims}], so the bulk error is transient (circuits built from non-entangling gates such as product or $\mathrm{SWAP}$ gates do not relax).

On large systems, the error of the uncorrected ECS method sits near the front. On one-dimensional chains extended to $n=128$ qubits (tested for the Ising gate of \cref{fig:vbtest} and several generic OLS gates), the uncorrected ECS front moves slightly faster than the exact $4$-$\otoc$ front, whereas \cref{eq:otoc-kotoc-bound} prevents the exact $4$-$\otoc$ front from outrunning the $2$-$\otoc$ front by more than the front width. Once the two fronts separate at larger depths, the uncorrected ECS curve dips below the lower bound in \cref{eq:geom-envelope} in the region between them; dual-unitary gates, whose fronts move at $v_B=1$, show no such effect. Clamping the ECS output via \cref{eq:geom-envelope} removes these violations and keeps the front error bounded at late times. At large depth, the ECS method should therefore be used together with the bound in \cref{eq:geom-envelope}.

\section{Single-Qubit Gate Ensemble of Ref.~\cite{Google2025OTOCs}}\label{app:google-design-properties}

In \cref{sec:applications}, we noted that although the random single-qubit gates used in Ref.~\cite{Google2025OTOCs} do not form a unitary $1$-design, the averaged $2$-$\otoc$ of their $\mathrm{iSWAP}$-like circuits with a Pauli-$Z$ probe equals the locally-scrambled average obtained with Haar-random single-qubit gates. Here we give the proof and see why the equivalence fails for the $4$-$\otoc$.

The single-qubit gates of Ref.~\cite{Google2025OTOCs} are rotations in the $xy$ plane of the form
\begin{align}
    u(a,\theta) = \exp\left[-i\frac{\theta}{2}(\cos a\,X + \sin a\,Y)\right] = e^{-iaZ/2}\,e^{-i\theta X/2}\,e^{iaZ/2},
\end{align}
with $a \in [0,2\pi)$ drawn uniformly and $\theta$ chosen uniformly from $\{\pi/4, \pi/2, 3\pi/4\}$. This ensemble is not a unitary $1$-design: on the Bloch vector, averaging over $a$ and $\theta$ acts as $\mathrm{diag}(\frac{1}{2},\frac{1}{2},0)$ rather than zero, since $\mathbb{E}_\theta[\cos\theta] = 0$ removes the $Z$ component while leaving half of the $X$ and $Y$ components.

Call an operator $A$ on $r$ replicas of a qubit \textit{$z$-invariant} if it commutes with $(e^{-i\chi Z/2})^{\otimes r}$ for all $\chi \in \mathbb{R}$. Since $u(a,\theta) = e^{-iaZ/2}e^{-i\theta X/2}e^{iaZ/2}$, averaging $u^{\otimes r} A (u^\dagger)^{\otimes r}$ over $a \in [0,2\pi)$ for a $z$-invariant operator $A$ simply projects $(e^{-i\theta X/2})^{\otimes r} A (e^{i\theta X/2})^{\otimes r}$ onto the $z$-invariant subspace. As in \cref{sec:C_PHIK}, under collective $SU(2)$ rotations the $r$-replica operators decompose into total-spin sectors $l \in \{0,1,\dots,r\}$. Any $z$-invariant operator is a linear combination of their $m=0$ components, and conjugation by $(e^{-i\theta X/2})^{\otimes r}$ followed by projection onto $m=0$ multiplies the spin-$l$ component by the Wigner matrix element $d^{l}_{00}(\theta) = P_l(\cos\theta)$, where $P_l$ is the $l$-th Legendre polynomial.

For $\theta \in \{\pi/4, \pi/2, 3\pi/4\}$, we have $\cos\theta \in \{1/\sqrt{2}, 0, -1/\sqrt{2}\}$. Odd-$l$ polynomials average to zero by symmetry under $\theta \leftrightarrow \pi-\theta$, while for $l=2$ and $l=4$ we find
\begin{align}
    \mathbb{E}_\theta\bigl[P_2(\cos\theta)\bigr] &= \frac{1}{3}\left[P_2\!\left(\tfrac{1}{\sqrt{2}}\right) + P_2(0) + P_2\!\left(-\tfrac{1}{\sqrt{2}}\right)\right] = \frac{1}{3}\left(\frac{1}{4} - \frac{1}{2} + \frac{1}{4}\right) = 0, \\
    \mathbb{E}_\theta\bigl[P_4(\cos\theta)\bigr] &= \frac{1}{3}\left[P_4\!\left(\tfrac{1}{\sqrt{2}}\right) + P_4(0) + P_4\!\left(-\tfrac{1}{\sqrt{2}}\right)\right] = -\frac{7}{48}.
\end{align}
Thus $\mathbb{E}_\theta[P_l(\cos\theta)] = 0$ for $l=1,2,3$, leaving only the $SU(2)$-invariant ($l=0$) component whenever $r \leq 3$. On $z$-invariant operators of up to three replicas, averaging over the single-qubit ensemble of Ref.~\cite{Google2025OTOCs} therefore coincides with the Haar twirl $\Phi^{(r)}$.

Now suppose each two-qubit gate in the circuit is a $\mathrm{SWAP}$ gate times a diagonal gate in the computational basis, as is the case for the $\mathrm{iSWAP}$-like entanglers of Ref.~\cite{Google2025OTOCs}. Because a diagonal gate commutes with single-qubit $Z$ rotations and $\mathrm{SWAP}$ permutes the two qubits, such gates preserve sitewise $z$-invariance on every qubit. For a computational-basis initial state $\rho$ (including $\rho = I/2^n$) and a Pauli-$Z$ probe, the $2$-$\otoc$ is linear in $(U\otimes U)(\rho Z_y \otimes Z_y)(U^\dagger \otimes U^\dagger)$, whose input $\rho Z_y \otimes Z_y$ is $z$-invariant on every qubit. Propagating layer by layer, every single-qubit gate layer acts on a sitewise $z$-invariant two-replica operator, where its average equals the Haar twirl $\Phi^{(2)}$. By induction over the layers, the ensemble-averaged $2$-$\otoc$ is identical to that obtained with independent Haar-random $U(2)$ gates in place of the discrete single-qubit gates. The $4$-$\otoc$ involves $r=4$ replicas, where $\mathbb{E}_\theta[P_4(\cos\theta)] = -7/48 \neq 0$, so spin-$4$ components survive and the two averages differ; the equivalence likewise breaks down for two-qubit gates that are not a $\mathrm{SWAP}$ times a diagonal gate. Since the native gate averaging yields the exact $U(2)$-Haar 2-OTOC average at arbitrary depth in any geometry, this means that experimentally, one does not need to recompile circuits into full Haar $SU(2)$ scramblers to use our simulator. $\blacksquare$

\PRLrefsep
\end{document}